\documentclass[%
 reprint, 
 amsmath,amssymb,
 aps, physrev,
floatfix,
prd,superscriptaddress,twocolumn
]{revtex4-2}

\usepackage{graphicx}
\usepackage{dcolumn}
\usepackage{bm}
\usepackage{hyperref}
\usepackage{todonotes}
\usepackage{array}[=2016-10-06]

\usepackage{lipsum}
\usepackage{placeins}
\usepackage{multirow}
\usepackage{booktabs}
\usepackage{subcaption}

\renewcommand{\dbltopfraction}{0.9}   

\renewcommand{\floatpagefraction}{0.8}
\renewcommand{\dblfloatpagefraction}{0.8}

\begin{document}

\preprint{APS/123-QED}

\title{\textbf{GOOP: A Differentiable Optical Simulation for Liquid Argon Time Projection Chambers} }%

\author{Junjie Xia}
\email{junjie@slac.stanford.edu}
\affiliation{SLAC National Accelerator Laboratory, 2575 Sand Hill Road, Menlo Park, CA 94025, USA}

\author{Samuel Young}
\email{youngsam@stanford.edu}
\affiliation{SLAC National Accelerator Laboratory, 2575 Sand Hill Road, Menlo Park, CA 94025, USA}
\affiliation{Department of Physics, Stanford University, 382 Via Pueblo Mall, Stanford, CA 94305-4013}

\author{Carolyn Smith}
\affiliation{Department of Applied Physics, Stanford University, 348 Via Pueblo Mall, Stanford, CA 94305-4090}

\author{Kazuhiro Terao}
\affiliation{SLAC National Accelerator Laboratory, 2575 Sand Hill Road, Menlo Park, CA 94025, USA}

\author{Ka Vang Tsang}
\affiliation{SLAC National Accelerator Laboratory, 2575 Sand Hill Road, Menlo Park, CA 94025, USA}

\date{\today}

\begin{abstract}
The Liquid Argon Time Projection Chamber (LArTPC) records two signal modalities, charge and light. Because the charge readout integrates over a drift window much longer than the beam spill, the prompt scintillation light is needed to determine when each energy deposit occurred, and thus its position along the drift direction. Simulating this light is computationally demanding: LAr yields $\mathcal{O}(10^4)$ photons per MeV of deposited energy, and tracking each photon through a detector of $\mathcal{O}(1\sim10)$~m is prohibitive. The conventional alternative, a precomputed look-up table (LUT), is not differentiable and must be regenerated for every change to the detector. We present GOOP, a differentiable simulator of scintillation light in LArTPCs, from Geant4 energy depositions to detector-level waveforms. We compare two compressions of a LUT generated with \textit{Chroma}: a Principal Component Analysis (PCA) library and SIREN-TV, a neural surrogate with sinusoidal activations. Both reproduce the visibility, first arrival time, and rising edge of the timing response of the LUT within the 1~ns resolution of the readout. SIREN-TV requires 0.57~GB of GPU memory, a factor of 45 less than the PCA library, at a similar sampling time of $\sim3$~ms, more than three orders of magnitude faster than full photon tracking. Because its output is smooth by construction, SIREN-TV approximates a high-statistics reference better than the LUT it was trained on. Using gradients through the full pipeline, we recover the positions of displaced particle tracks to $\sim9$~mm for tracks emitting more than $10^7$ photons. 
\end{abstract}

\maketitle

\section{Introduction}
\label{sec:intro}

Experimental neutrino physics has entered an era of precision measurements. The next flagship long-baseline experiment, DUNE~\cite{DUNE}, aims to determine whether charge-parity (CP) symmetry is violated in the lepton sector. Reaching this goal requires the experimental systematic uncertainties to be understood and reduced.

These systematic uncertainties come mainly from three sources: the neutrino beam flux, the $\nu$-Ar interaction model, and the detector response. This work focuses on the detector response. In a liquid argon time projection chamber (LArTPC) such as those of DUNE, the charged particles produced in $\nu$-Ar interactions ionize the Ar as they traverse it, and the freed electrons drift in a uniform electric field towards the anode, where they are read out. This gives mm-scale resolution in the plane orthogonal to the drift. The coordinate along the drift, however, is inferred from the arrival time of the electrons without the exact knowledge of when the interaction occurred. This method causes uncertainties in the reconstructed interaction vertex position subject to the trigger window length. We explore a differentiable detector simulator as a way to address this problem.

At the nominal drift field of 500~V/cm, electrons drift in LArTPC at $\sim1.6$~mm/$\mu$s~\cite{Walkowiak}, so the meter-scale drift lengths of LArTPCs correspond to a charge collection window of up to a few ms, orders of magnitude longer than the $\sim10$~$\mu$s beam spill~\cite{DUNE}. The order of magnitude difference holds even for DUNE Near Detector (ND), which has a reduced readout window but still~$\mathcal{O}$(100)~$\mu$s~\cite{DUNE-ND}. The drift coordinate is reconstructed from the electron arrival time relative to an assumed interaction time, which by default is the beam spill time. This assumption holds for beam neutrino interactions, but not for activity that is uncorrelated with the beam, such as cosmic rays, which can occur anywhere in the drift window. In the DUNE ND, this out-of-time activity overlaps with severe in-spill pile-up of $\mathcal{O}(50)$ neutrino interactions per spill~\cite{DUNE-ND}. Without the true interaction time of each deposit, neither the drift coordinate nor the visible energy can be reconstructed reliably, since the fraction of drifting electrons that survive to the anode depends on the drift distance~\cite{LArTPC-calib}. Resolving this requires matching each hit charge cluster to its own optical response: the cluster of scintillation photon hits originated from the specific interaction --- ``flash". The challenge is therefore to separate the in-spill interactions from one another and to identify and correctly place the out-of-time background.

Conventional optical simulation in SBND~\cite{sbnd2026-report}, which has a few in-spill pile-ups, has demonstrated a 10$\sim$20 cm spatial resolution on the photon emission coordinates~\cite{SBND_2024}. Meanwhile, GPU-enhanced ray tracing has been explored widely in the field of experimental neutrino physics, i.e. Opticks for JUNO~\cite{opticks}, LUCID~\cite{LUCiD} as the differentiable simulator for water Cherenkov and many other optical detectors. On the other hand, work by LADS~\cite{LADS} shows promising feature of differentiable simulation of the charge modality in LArTPCs.

In this work we investigate the use of the optical modality of LArTPC for gradient-based regression of particle trajectories. Compared with the ``slow" charge drift, the scintillation light is prompt: photons reach the photosensors within tens of ns. Both the intensity and the timing profile of the optical signal at each photosensor vary with the photon emission point. Exploiting this method can therefore significantly improve the spatial resolution from the charge-only readouts, and consequently the energy reconstruction, which is a key input to the flux and $\nu$-Ar interaction systematic uncertainty models as well as to the oscillation analyses.

Simulating this light, however, is computationally demanding. LAr yields $\mathcal{O}(10^4)$ scintillation photons per MeV of deposited energy at zero field~\cite{LAr-yield}, so tracking every photon through the detector with a full Monte Carlo simulation is prohibitive in both computing time and resources. The conventional approach is therefore a look-up table (LUT): the expected photosensor response to photons emitted at each point of a fixed spatial grid is computed once in advance, and the simulation reads it out instead of propagating the photons. A LUT, however, is tied to the detector configuration it was generated for. Any change to the geometry or to the optical properties of the detector cannot be applied to an existing LUT, which must instead be regenerated in full. In this work we therefore explore a differentiable surrogate model of the LUT, following the previous work~\cite{lei2022}, which can in principle be fine-tuned, if provided the calibration parameters, to small changes in the detector environment rather than regenerated.

Sec.~\ref{sec:opt-sim} describes the detector geometry and the simulation pipeline. Sec.~\ref{sec:optim} describes the training of the SIREN-TV surrogate and compares the accuracy of the photon models considered in the simulator, namely the raw LUT, PCA-compressed LUT, and SIREN-TV. Sec.~\ref{sec:diff-ability} demonstrates how differentiability enables positional reconstruction from the optical readout. Sec.~\ref{sec:discussion} compares the computational cost of the photon models and of full photon tracking with the new \textit{Tri-Chroma}, and discusses the extension of this work to flash matching under pile-up and to gradient-based calibration.

\section{Optical Simulation}
\label{sec:opt-sim}

As stated in Sec.~\ref{sec:intro}, a full optical simulation with fine resolution and flexibility for recurring calibration is generally challenging for large LArTPCs. Thus, we seek to boost the computational efficiency while avoiding compromising the accuracy. To do so, besides the raw LUT we investigated two approaches.
\begin{itemize}
    \item Transforming the full LUT into a smaller basis so that the photosensors' response can be modeled with much fewer parameters and thus achieve boosted computational efficiency. Regions in between grid points are interpolated linearly.
    \item Constructing a Neural Network (NN) surrogate model based on the full raw LUT. Regions in between grid points are inferred directly by the surrogate model by continuity in the input and output space.
\end{itemize}
 
Sec.~\ref{sec:geom} and Sec.~\ref{sec:chroma} describe how the conventional non-differentiable simulation is built. Sec.~\ref{sec:pca} presents the first approach, and Sec.~\ref{sec:sirentv} presents the second. Sec.~\ref{sec:waveform} then describes how the PMT response is converted into a detector-level waveform.

\subsection{Detector Geometry}
\label{sec:geom}

We do not use the geometry of an existing experiment but designed a toy detector for this work, while the simulation itself is adaptable to any real LArTPC detector geometry given the correct configuration. The toy geometry contains a cubic active LArTPC volume of 4320 mm on each side, with a 6 mm opaque cathode centered at the $x=0$ plane. The drift is along $\pm{\hat{x}}$ for the positive/negative half TPC. The anode plane has two designs available: wires with 3 mm spacing and pixels. This work focuses on the wire TPC configuration. Details of the TPC detector configuration, charge drifts, and charge collections are documented in the JAXTPC public Github repository~\cite{JAXTPC}. 

\begin{figure}[ht!]
    \centering
    \includegraphics[width=0.5\textwidth]{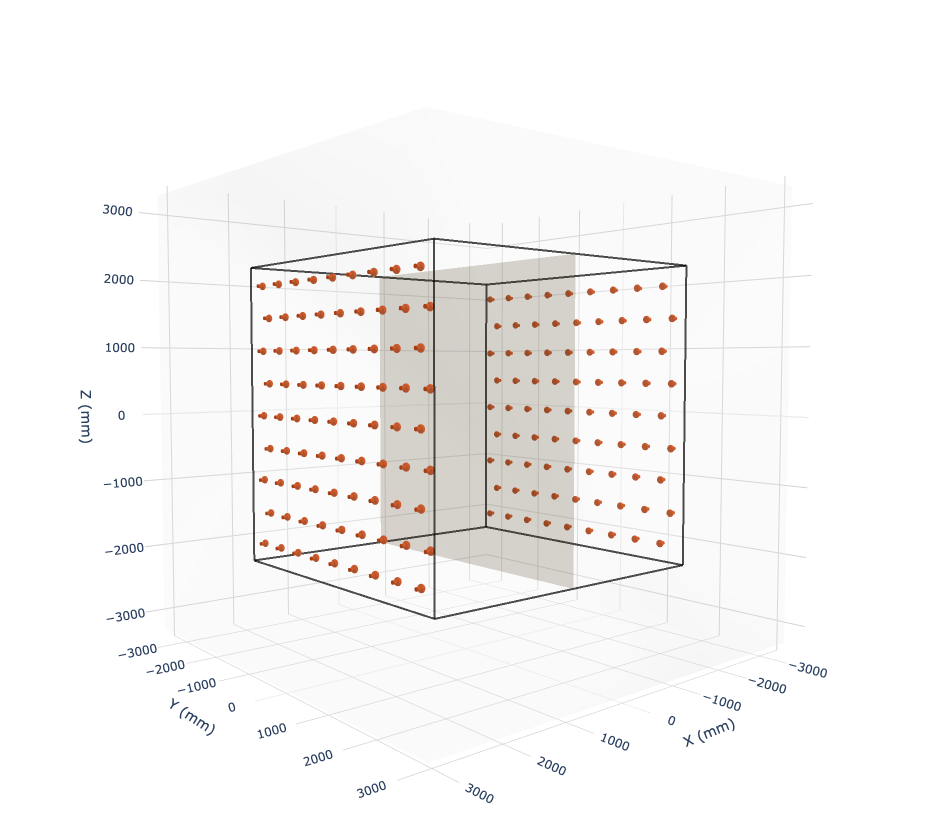}
    \caption{The LArTPC geometry used in this work. PMTs plotted in red are placed at $x=\pm2170$ mm planes behind the anodes. The 6 mm cathode is completely opaque and placed at $x=0$. The detector is symmetric in $\hat{x}$.}
    \label{fig:geom}
\end{figure}

Since photons may be blocked and reflected by the wires, we present an analysis on the wire ``curtain effect" in Sec.~\ref{sec:chroma}. In total $N_d=162$ PMTs are placed evenly at the $x=\pm 2170$ mm planes, 81 per plane on a grid with 50 cm spacing in $\hat{y}$ and $\hat{z}$, such that the tip of each photocathode dome sits 10 mm behind the anode. No PMT supporting structure is included in the simulation, and the LAr volume extends to the end of the PMTs. Each PMT is a re-modeled Hamamatsu 8" R5912-MOD~\cite{KAPTANOGLU201869} with constant collection efficiency (CoEff) of 10\%, resized to a 5~cm photocathode radius. We assumed negligible performance difference in the context of this work between 8" and 5~cm sizes. The CoEff is applied as a scaling factor to the detected photons, after the propagation and detection simulation steps, for all photoelectron collection loss combined. Fig.~\ref{fig:geom} shows the actual geometry used for this work. Since the perfect symmetry exists around $x=0$, in practice we only simulate half of the full detector with 81 PMTs and $x<0$ for the LUT and mirror with the symmetry for the sampling of photon emission from particles.

\subsection{Photon Propagation}
\label{sec:photo-prop}

One solution to the cumbersome tracking on each individual photon in the detector simulation is to create a LUT as described in~\cite{lei2022}. Such a LUT is generated by voxelizing the whole detector and simulating $\mathcal{O}(10^7)$ isotropic photons in every voxel. It is designed to map each PMT's response to a grid of photon emission coordinates. Generating a new LUT still requires full tracking of photons, but it is the price to be paid just once, and the LUT itself will serve as a surrogate for the full simulation. The existing ICARUS LUT used in~\cite{lei2022} has a resolution of 5 cm$^3$ voxel pitch and only registers one scalar per PMT response to the emission in one voxel. Ideally, the voxel resolution should be as fine as possible and the PMT response should be highly detailed. However, pushing for these limits will cause a significant computational cost in both generating and loading the LUT. In Sec.~\ref{sec:chroma} and Sec.~\ref{sec:pca}, we demonstrate the techniques developed in this work to achieve an LUT with $>4\times$ finer spatial resolution in voxel volume than the one in~\cite{lei2022} and include PMT response profiles of 100 ns from the photon emission time per voxel instead of a single scalar. Sec.~\ref{sec:sirentv} demonstrates the other approach in which we transform the discrete and fixed full LUT into a continuous and adjustable NN surrogate model for photon propagation in the detector.     

\subsubsection{Chroma}
\label{sec:chroma}

We generate the LUT with \textit{Chroma}~\cite{chromamc}, a GPU-based optical photon tracker that propagates photons through a triangle mesh detector geometry. \textit{Chroma} handles the boundary processes at each mesh surface, i.e. reflection, refraction, absorption, and detection, together with Rayleigh scattering~\cite{Seidel:2002} and absorption in the medium. \textit{Chroma} configurations used for this work are listed in Appendix.~\ref{app:chroma-configs}. Since every photon is independent, the tracking maps naturally onto the GPU, which is what makes a LUT of the size described below affordable to generate.
 
\begin{figure}[h!]
    \centering
    \includegraphics[width=0.8\linewidth]{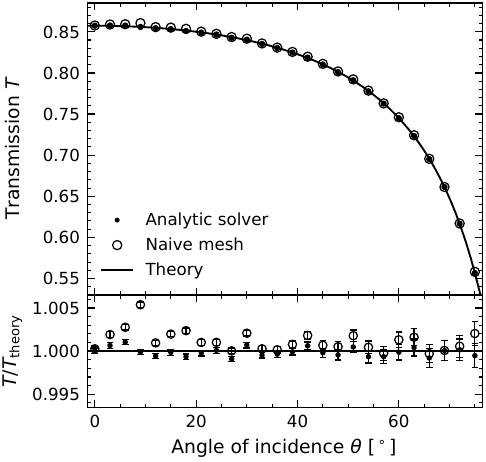}
    \caption{The analytic solver for the wire plane photon traversal compared to a fully transparent plane. Good consistency is achieved between the analytic solver and explicit meshes in \textit{Chroma}. The theory curve stands for pure numerical calculation based on the incident angle.}
    \label{fig:curtain}
\end{figure}

The active volume, cathode, and anode planes described in Sec.~\ref{sec:geom} are all implemented as meshes. All surfaces are stainless steel. Representing every wire of the wire anode as a mesh is not practical: a 3 mm pitch over a 4320 mm plane gives roughly $1.4\times10^{3}$ wires per plane, and the resulting triangle count both inflates the geometry and slows down the ray traversal. We therefore implement an analytical wireplane intersection solver in \textit{Chroma}, which treats the wires as a set of infinite cylinders at a fixed pitch and computes the photon-wire intersection in closed form instead of testing mesh triangles. This keeps the wire curtain effect, i.e. the loss and redirection of light at the anode, without the cost of a meshed wire plane. Fig.~\ref{fig:curtain} compares the PMT visibility obtained with and without the solver, where the latter treats the anode plane as fully transparent and therefore overestimates the visibility.

The PMTs are the R5912-MOD model. Rather than simulating the full chain of Vacuum Ultra-Violet (VUV) scintillation, wavelength shifting, and visible light detection inside \textit{Chroma}, we emulate it with two simplifications. First, we simulate visible light at 450 nm in the LAr, but force the refractive index, Rayleigh scattering length, and attenuation length to their VUV values (128~nm). Photons are therefore propagated through the target medium as VUV photons, and only treated as visible photons during and after transmission through the outer glass layer of the PMT. Second, we set the PMT detection efficiency to 100\% in the propagation steps and apply the scalar correction CoEff afterwards, so that the quantum efficiency and the wavelength shifting response can be applied later at sampling time instead of being baked into the LUT. The wavelength shifter model itself is described in Sec.~\ref{sec:lambda-shift}.
 
For the LUT generation, we voxelize the detector into 3 cm voxels and generate $3\times10^{7}$ photons isotropically and uniformly inside each voxel. Because the cathode is fully opaque and the two halves of the detector are identical, only one half is simulated, which leaves $77\times144\times144=1{,}596{,}672$ voxels for [-2310, 0] mm in $\hat{x}$ and [-2160, 2160] mm in $\hat{y}$ and $\hat{z}$. The PMTs and cathode plane are included in the voxel grid, but excluded from the photon detection as described below. For every PMT-voxel pair we record the visibility, defined as $v=N_{\mathrm{seen}}/N_{\gamma}$ where $N_\gamma$ stands for the number of emitted photons in each voxel and $N_\mathrm{seen}$ for the number of photons from that voxel registered in a PMT, and the distribution of photon hit times.
 
The hit time distributions are not stored as histograms. Despite the $3\times10^{7}$ photons per voxel, the simulated PMT responses $\mathcal{L}_t$ remain extremely noisy for far-field voxels, and reducing this noise by brute force is expensive. The noise is also spatially dependent, which slows down any continuous surrogate model derived from the LUT, since the model has to learn the underlying smooth transformation between the photon emission point and $\mathcal{L}_t$ through a position-dependent noise floor. In addition, the distributions contain structure of wide time span, from the prompt direct light to the late tail produced by Rayleigh scattering and reflections off the walls and wires. We therefore store each distribution as a normalized 512-bin quantile function $Q_t$, i.e. the inverse of the cumulative distribution function (CDF), in which successive quantiles are separated by equal probability mass. Eq.~\eqref{eq:def-quantile} clarifies the terminology of the quantiles used in this work.
\begin{equation}
\label{eq:def-quantile}
t = Q_t(u),\,\text{for probability u and timing tick t}
\end{equation}
thus
\begin{equation*}
    u = Q^{-1}(t)
\end{equation*}

This gives fine bins where the probability mass is concentrated at early times and coarse bins in the sparse late tail, suppresses the far-field noise, and allows the distribution to be sampled by a single evaluation of $Q_t$ at a uniform random number. We additionally record the earliest possible arrival time $t_0$ for each PMT-voxel pair, obtained from the time-of-flight in LAr over the minimum distance between the voxel and the PMT.
 
One artifact of the voxelization and our simulation setup is that any photon generated inside a PMT mesh is counted as detected, whereas in reality this does not happen. The visibilities of the voxels that overlap the PMT meshes therefore need to be corrected. We first test the eight corners of each voxel to flag the voxels that intersect a PMT mesh. Each flagged voxel is then subdivided into $10^{3}$ subvoxels, and the fraction $f$ of its volume inside the invisible region is approximated by the fraction of subvoxel centers that fall inside the mesh. Since the photons generated in that fraction of the voxel are simulated first with unit probability, the raw visibility is $v_{\mathrm{raw}} = f + (1-f)\,v$, and the corrected visibility follows as
\begin{equation}
\label{eq:pmt-vol-correction}
v = \frac{v_{\mathrm{raw}} - f}{1 - f}.
\end{equation}
 
The result is a LUT that contains, for all $N_d/2=81$ PMTs at $1.6\times10^{6}$ positions in the detector, the corrected visibility, the first arrival time $t_0$, and the normalized quantile function of the hit timing distribution. At sampling time, each Geant4~\cite{Agostinelli:2003sc} energy deposit in the LAr, processed by JAXTPC~\cite{JAXTPC}, provides a position, a time, and a number of scintillation photons $N_\gamma$. JAXTPC computes $N_\gamma$ from the deposited energy and $dE/dx$ of the step with the recombination model of Appendix.~\ref{app:yield}. The expected number of detected photons in each channel is
\begin{equation}
\label{eq:exact-ngamma}
\mu = N_\gamma\cdot v \cdot \textrm{CoEff}
\end{equation}
from which the actual number is drawn as 
\begin{equation}
\label{eq:stoch-ngamma}
N_\mathrm{photon}=\mathrm{Poisson}(\mu)
\end{equation}. 

A detection time is then sampled for each of the $N_\mathrm{photon}$ by evaluating $Q_t$ at a uniform random number and offsetting by $t_0$ and the step time. This yields a set of photon detection times per channel.
 
Since no information is aggregated across steps, we can also retain the label of the originating step, which allows several interactions, or even individual particles, to be simulated in parallel and saved separately within the same event.

\subsubsection{PCA Decomposition}
\label{sec:pca}

We find the smaller basis for the variance in PMT-voxel pair response by decomposing each $Q_t(\text{PMT}, \text{voxel})$'s deviation from the mean of all PMT-voxel pairs on a Principal Component Analysis (PCA)~\cite{Hotelling1933} eigenspace. This way, the LUT only consists of individual PCA component coefficients for each position and PMT in the detector. It effectively reduces the size of the LUT from 512 dimension per PMT-voxel pair to $N_{\text{PCA}}$. Empirically, we find $N_{\text{PCA}}=50$ is good enough to fully reconstruct these quantile distributions $Q_t$, with only $\leq10^{-5}\%$ of the total variance in the full LUT uncovered. This brings the float32 LUT from $\sim250$ GB down to $\sim25$ GB per half-TPC, which is small enough to be loaded into Video Random Access Memory (VRAM).

The decomposition is not performed on $Q_t$ directly but on $\log_{10}(Q_t - t_0)$. Subtracting $t_0$ separates the shape of the quantile function from its absolute offset, and the logarithm gives the early and late parts of the distribution comparable weight in the fit, so that the components are not dominated by the late tail. The value of $t_0$ is kept in the LUT and added back at reconstruction time.
 
\begin{figure}[h!]
    \centering
    \includegraphics[width=0.8\linewidth]{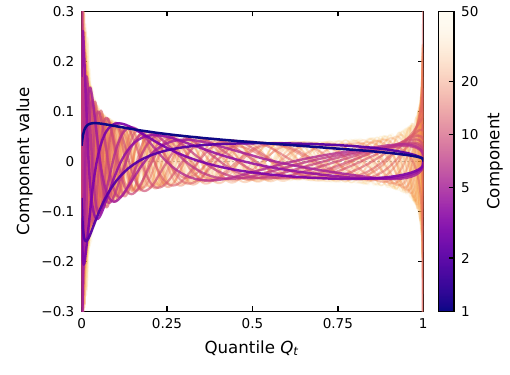}
    \caption{All 50 PCA components across the quantile bins. Color scale represents the component index, in decreasing order of significance of variance.}
    \label{fig:pca-components}
\end{figure}

We attribute the effectiveness of the decomposition to the fact that these quantile functions follow smooth shapes that can be written as weighted sums of a small set of orthogonal shape templates, i.e. the PCA components. The components are continuous and oscillating, with the leading ones carrying the low frequencies and the higher ones progressively finer structure, as shown in Fig.~\ref{fig:pca-components}.
 
To evaluate the quantile function at an arbitrary position rather than at a voxel center, we tri-linearly interpolate the PCA coefficients of the eight surrounding voxels and decode the interpolated coefficients. The reconstructed quantile function is then obtained as a cumulative sum of the decoded values, which guarantees that it is monotonically increasing in time, as a quantile function must be.

\subsubsection{SIREN-TV}
\label{sec:sirentv}

In parallel with the PCA approach on the LUT, we explore the use of a SInusoidal REpresentation Network (SIREN)~\cite{sitzmann2020} as an alternative. The use of a SIREN model in LArTPC was first explored by the SLAC group to replace the grid LUT in the ICARUS detector~\cite{lei2022}, so that the scalar PMT charge response to scintillation light can be modeled as a smooth continuous function. The SIREN model consists of a multilayer perceptron (MLP) network architecture with periodic sinusoidal activation functions. In the previous work~\cite{lei2022}, the SIREN model was implemented as a surrogate for the transformation $\Psi:\mathbb{R}^{3}\rightarrow\mathbb{R}^{N_I}$, in which $N_I=180$ is the number of PMTs in each cryostat of ICARUS~\cite{Rubbia_2011}. The previous SIREN model outputs the spatial dependence of visibility at each PMT given the Cartesian coordinates of photon emission.
 
In this work, we extend the SIREN model to predict PMT responses $\mathcal{L}_t$ with $\Psi_{\mathrm{TV}}:\mathbb{R}^{6}\rightarrow\mathbb{R}^{(m+2)}$, in which the 6-dimensional input consists of the photon emission and the observing PMT positions and $m$ is a divisor of 512, i.e. 512, 256. The extra 2 dimensions are for the scalar visibility $v$ and the first hit timing $t_0$ for each PMT-voxel pair. The SIREN-TV model can therefore be written as
\begin{equation}
\begin{aligned}
\label{eq:sirentv}
\Psi_{\mathrm{SIREN\text{-}TV}} =
& \Psi_{\mathrm{t0}}(\mathbb{R}^6\rightarrow\mathbb{R}^1) \oplus \\
& \Psi_{\mathrm{V}}(\mathbb{R}^6\rightarrow\mathbb{R}^1) \oplus
\Psi_{\mathrm{Q_t}}(\mathbb{R}^6\rightarrow\mathbb{R}^{m}),
\end{aligned}
\end{equation}
where $\oplus$ denotes the concatenation of the branch outputs. The target $t_0$ is based on the photon time-of-flight (ToF) of the minimum distance between the voxel and PMT center, which is analytically computable. We keep the $t_0$ still as part of the network to keep the model a self-contained package that can replace the LUT approach fully. Using analytical $t_0$ is a valid approach, but as shown later in Sec.~\ref{sec:val-t0} and Sec.~\ref{sec:discussion} the SIREN-TV model achieves extremely high accuracy on the $t_0$ with small computational cost, and therefore the two methods are essentially equivalent.

The transformation $\Psi$ for SIREN, regardless of the subscript, can be written as
\begin{equation}
\label{eq:siren-general}
\begin{aligned}
\Psi(\mathbf{x}) &= (\phi_{n}\circ\phi_{n-1}\circ\cdots\circ\phi_{0})(\mathbf{x}), \\[2pt]
\phi_{i}(\mathbf{x}_{i}) &=
\begin{cases}
\sin\!\left[\omega_{0}\left(\mathbf{W}_{i}\mathbf{x}_{i} + \mathbf{b}_{i}\right)\right], & 0 \leq i < n, \\[2pt]
\mathbf{W}_{i}\mathbf{x}_{i} + \mathbf{b}_{i}, & i = n,
\end{cases}
\end{aligned}
\end{equation}
where $0<i<n$ are the hidden layers, $i=n$ is the linear output layer, and the initial values of $\mathbf{W}_i$ are sampled from uniform distributions of different ranges depending on the layer ID $i$ and the input dimension $f_i$:
\begin{equation}
\label{eq:weight_init}
W_i \sim
\begin{cases}
\mathcal{U}\!\left(\pm 1/f_i\right), & i = 0, \\[2pt]
\mathcal{U}\!\left(\pm \sqrt{6}\big/\omega_0\sqrt{f_i}\right), & 0 < i \leq n,
\end{cases}
\end{equation}
It was pointed out by~\cite{YuceINR} that the SIREN model's expressive power largely depends on the hyperparameter $\omega_0$ and the model depth $n$. Hence, we parallelize the training with three independent SIREN model branches as shown by Eq.~\eqref{eq:sirentv}. The details of the ablation work to find the most suitable hyperparameter combinations for each task are described in Sec.~\ref{sec:optim}. The details of training and validation are presented in Sec.~\ref{sec:training}.

\subsection{Detector-level Waveform}
\label{sec:waveform}

The photon propagation and detection in PMTs described in Sec.~\ref{sec:photo-prop} does not include the full process from photon generation to data acquisition (DAQ). The Ar scintillation and photon collection processes other than PMT are discussed in Sec.~\ref{sec:scint} and~\ref{sec:lambda-shift} respectively. Sec.~\ref{sec:electronics} describes the settings of the DAQ electronics in this simulation. All of these add extra systematic uncertainty to the photosensor-level optical waveform output. We model the temporal structure of detected optical signals by sampling a sequence of stochastic processes in addition to simulated PMT response $\mathcal{L}_t$. In practice, we apply Fast Fourier Transform (FFT) kernels~\cite{NVIDIACUFFT} on the PMT $\mathcal{L}_t$ from the raw LUT, the PCA component library, or SIREN-TV output to complete the full differentiable pipeline. 

\subsubsection{Ar Scintillation}
\label{sec:scint}
\begin{figure}
    \centering
    \includegraphics[clip, trim=1cm 0 0 0, width=0.4\textwidth]{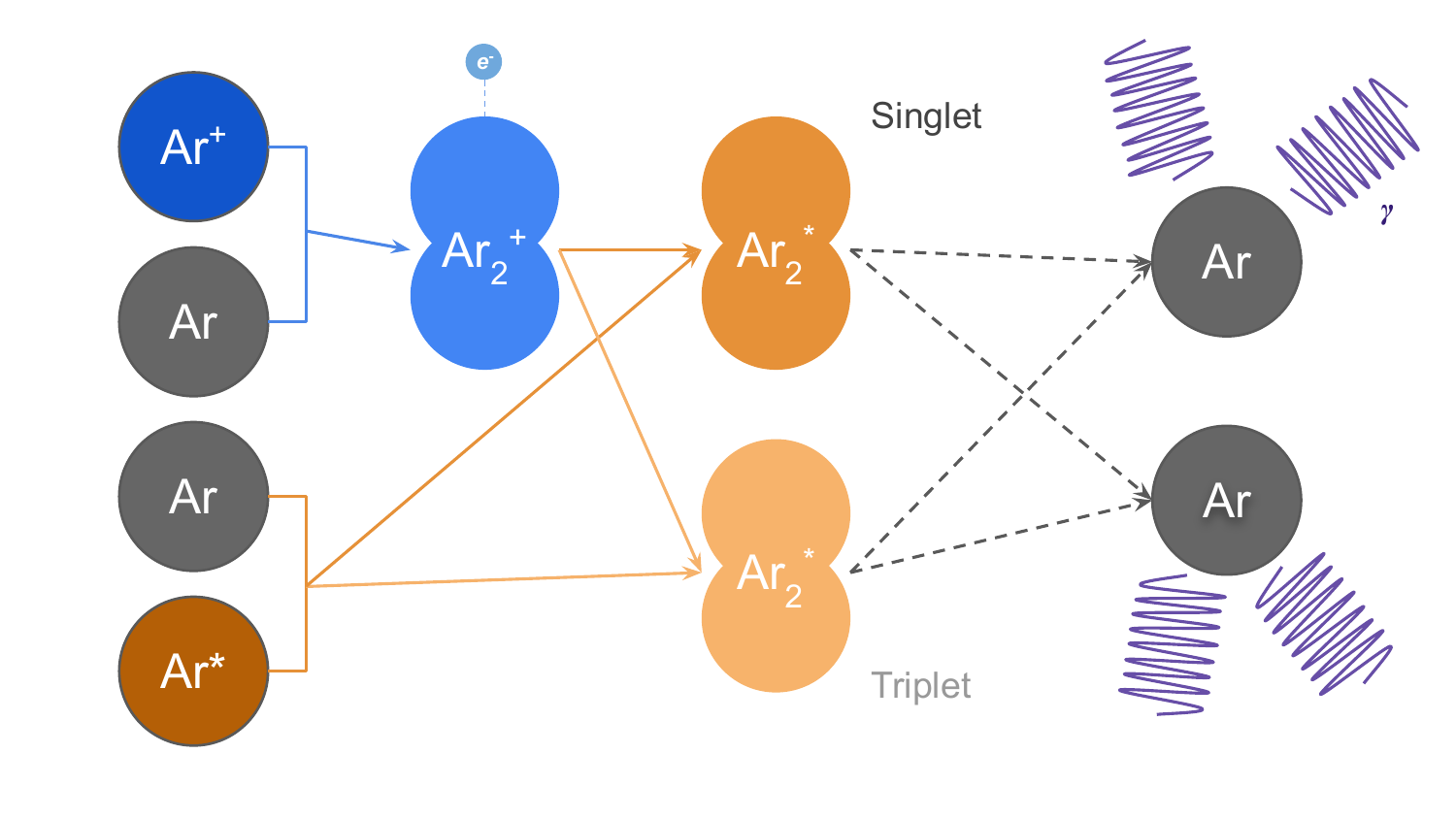}
    \caption{The singlet and triplet Ar scintillation paths.}
    \label{fig:lar-scint}
\end{figure}

As charged particles deposit energy along the trajectories in the LAr detector, the surrounding Ar can either be energized or ionized, depending on the amount of energy deposition. These two processes form two paths for the Ar scintillation as shown by Fig.~\ref{fig:lar-scint}. The ionization and excitation paths to form the Ar scintillation dimers are shown by Eq.~\eqref{eq:ar-scint}.

\begin{align}
\label{eq:ar-scint}
& \mathrm{Ar}^+ + \mathrm{Ar} \rightarrow \mathrm{Ar}_2^+ \nonumber\\
& \quad\quad\quad\quad\quad\quad + \nonumber\\
& \quad\quad\quad\quad\quad\quad e^- \rightarrow \mathrm{Ar}_2^*\quad\text{(ionization)} \\
& \mathrm{Ar}^* + \mathrm{Ar} \rightarrow \mathrm{Ar}_2^*\quad\text{(excitation)}
\end{align}
In this simulation, the photons emitted per particle deposition step is simulated in the upstream charge-mode simulator, and we sample the photon emission time from a bi-exponential delay likelihood function for Ar scintillation, as shown by Eq.~\eqref{eq:ar-scint-pdf}.
The Ar dimers will then decay from either the lowest excited electron spin singlet or triplet state to the singlet ground state, in which process the 128~nm scintillation photons are emitted. Due to the extra spin-orbit coupling operator $\hat{H}_{SO}$~\cite{Hitachi:1983zz} that is only needed for the triplet state decay, the time scales of these two decay channels are vastly different. For the singlet state origin it is $\mathcal{O}(1)$ ns, whereas for the triplet $\mathcal{O}(1)$ $\mu$s~\cite{PhysRevD.103.043001}. 

\begin{equation}
\label{eq:ar-scint-pdf}
p(t) = f_s\,\frac{1}{\tau_s}e^{-t/\tau_s} + (1-f_s)\,\frac{1}{\tau_t}e^{-t/\tau_t},\, (0 \leq t \leq 13\,\mu{s})
\end{equation}
with $\displaystyle\int_0^{\infty} p(t)\,dt = 1$. $f_s$ stands for the fraction of singlet decay. $\tau_s$ and $\tau_t$ are the scintillation time for the singlet and triplet state respectively. The value of these parameters used in this simulation are listed in Table.~\ref{tab:scint-const}. The FFT kernel is then applied as a binned-version of Eq.~\eqref{eq:ar-scint-pdf} with a 1 ns bin width in a window of 13 $\mu$s.

\begin{table}[h!]
\centering
\caption{The constant values for Eq.~\eqref{eq:ar-scint-pdf}.}
\label{tab:scint-const}
\begin{ruledtabular}
\begin{tabular}{ccc}
$f_s=0.3$ & $\tau_s=6$ ns & $\tau_t=1300$ ns \\
\end{tabular}
\end{ruledtabular}
\end{table}

\subsubsection{Wavelength Shifter}
\label{sec:lambda-shift}
The 128 nm VUV Ar scintillation light is out of PMT's typical sensitive range of wavelength. Thus, wavelength shifters are usually coated on top of the PMT glass dome to absorb and re-emit the Ar scintillation light at a more sensitive wavelength. In our simulation, we implement a model of Tetraphenyl-butadiene (TPB) coating~\cite{C.S.Chiu_2012} on the surface of the PMT glass. The re-emitted light is peaked at 425 nm. It is implemented as a perfectly uniform coating with 0 thickness, and the only effect is on the time smearing from the absorption-and-re-emission process characterized as an exponential likelihood function as shown by Eq.~\eqref{eq:tpb-single}. Similarly, it is implemented as a 1-ns-binned kernel over 200 ns. 

\begin{equation}
\label{eq:tpb-single}
p(t) = \frac{1}{\tau}e^{-t/\tau},\,\, 0 \leq t \leq 200\,\, \text{ns},
\end{equation}
where we summed the 4-component formula from~\cite{Segreto:2014aia, SBND_2024} to a single factor of $\tau=20$ ns.

\subsubsection{Other Time Smearing}
\label{sec:electronics}

Besides the scintillation and TPB effects, other time smearing effects from PMT and the readout electronics exist and are implemented in this simulation as well.
\begin{itemize}
    \item \textbf{AC-coupled Single Electron Response (SER)}
    An SPE-induced waveform is not a simple ``Gaussian-like" pulse in reality. Overshoot typically happens during the discharge in the circuit after the main signal has risen and decayed. We discretize Eq.~\eqref{eq:ser-kernel} following the published SBND model~\cite{SBND_2024} into 1 ns bins within 6 $\mu$s window for this work. The coefficient values are listed in Table.~\ref{tab:ser-const}. 

    \begin{align}
    \label{eq:ser-kernel}
    h(t) = & \left(e^{-t/\tau_f} - e^{-t/\tau_r}\right) \nonumber\\
    & + B\left(e^{-t/\tau_o} - e^{-t/\tau_r}\right),\,\, 0 \leq t \leq 6\,\mu{\text{s}}
    \end{align}
    with
    \begin{equation}
    \label{eq:ser-B}
    B = -\frac{\tau_f - \tau_r}{\tau_o - \tau_r}\,\,\&\,\, \int_0^{\infty} h(t)\,dt = 0
    \end{equation}
    The discretized kernel is obtained by bin-averaging $h(t)$ over each $\Delta{t}=1$ ns tick, i.e. for bin $n$
    \begin{align}
    \label{eq:ser-discretized}
    \bar{h}[n] = & \frac{1}{\Delta t}\int_{a_n}^{b_n} h(t)\,dt \nonumber \\
    = & \frac{1}{\Delta t}\Big[\big(F_f - F_r\big) + B\big(F_o - F_r\big)\Big],
    \end{align}
    where $a_n = n\,\Delta t$, $b_n = (n+1)\Delta t$, and $F_\tau \equiv \tau\cdot(e^{-a_n/\tau} - e^{-b_n/\tau})$. The final kernel is normalized to a fixed peak amplitude,
    \begin{equation}
    \label{eq:ser-normalized}
    K[n] = A_{\mathrm{peak}}\,\frac{\bar{h}[n]}{\max_n \left|\bar{h}[n]\right|},
    \end{equation}
    where $A_{\mathrm{peak}}$ is the target peak ADC value.
    \FloatBarrier
    \begin{table}[h!]
    \centering
    \caption{The constant values for Eq.~\eqref{eq:ser-kernel}.}
    \label{tab:ser-const}
    \begin{ruledtabular}
    \begin{tabular}{llll}
    $\tau_r=0.796$ ns & $\tau_f=10.951$ ns & $\tau_o=651.44$ ns & $A_{peak}=-45$
    \end{tabular}
    \end{ruledtabular}
    \end{table}

    \item \textbf{PMT Transit Time Spread (TTS)}
    The PEs drift inside each PMT along the applied electric field, multiplied at each photo-dynode. However, due to the complex geometry of PMT interior and non-uniform electric field near the dynode surface, the individual PEs undergo slightly different trajectories that result in a spread of arrival time at the anode. This is the PMT TTS that is an intrinsic irreducible smearing effect to the PMT $\mathcal{L}_t$. We discretize a Gaussian function to form the TTS kernel in this simulation, as shown by Eq.~\eqref{eq:tts-gauss}. The coefficient values in Eq.~\eqref{eq:tts-gauss} are listed in Table.~\ref{tab:tts-const}.
    \FloatBarrier
    
    \begin{equation}
    \label{eq:tts-gauss}
    g(t) = \frac{1}{\sqrt{2\pi}\,\sigma}\exp\!\left[-\frac{(t-t')^2}{2\sigma^2}\right]
    \end{equation}
    where $t'$ is the mean transit time, and
    \begin{equation*}
    \sigma = \frac{\mathrm{FWHM}}{2\sqrt{2\ln 2}}
    \end{equation*}   
    \FloatBarrier

    \begin{table}[h!]
    \centering
    \caption{The constant values for Eq.~\eqref{eq:tts-gauss}.}
    \label{tab:tts-const}
    \begin{ruledtabular}
    \begin{tabular}{lr}
    $t'=55$ ns & $\text{FWHM}=2.4$ ns \\
    \end{tabular}
    \end{ruledtabular}
    \end{table}
\end{itemize}
\FloatBarrier

\subsubsection{Convolved Waveform}
\label{sec:conv-fft}

\begin{figure}[h!]
\centering
\includegraphics[width=0.45\textwidth]{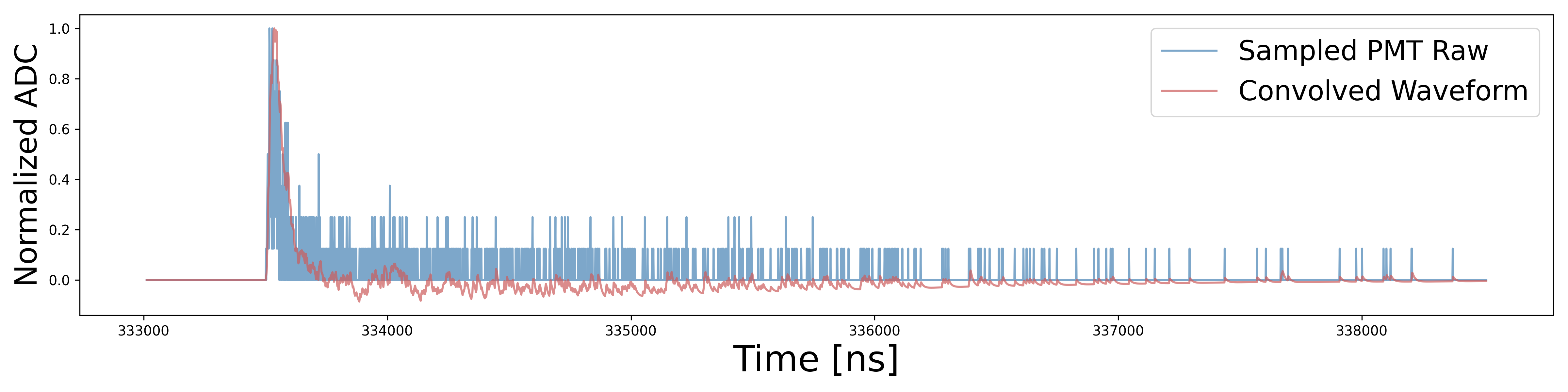}
\caption{Comparison between the pre- and post-convolution 1-ns-bin histograms for 8796 photons sampled from a raw PMT $\mathcal{L}_t$. The $y$-axis shows the normalized ADC counts. PMT \#76 is chosen for the demonstration.}
\label{fig:conv-compare}
\end{figure}

The sequence of stochastic delay modeling and kernel convolution aforementioned produces optical waveforms that retain the timing and amplitude characteristics needed for downstream reconstruction and analysis. Fig.~\ref{fig:conv-compare} demonstrates the convolved effect of all the kernels mentioned above---Ar Scintillation, TPB, SER, and TTS---on a raw PMT $\mathcal{L}_t$. The result represents the simulated detector-level analog waveform for optical responses.

However, a single event can span a few ms, so storing every 1 ns tick would greatly increase the amount of data to be handled, most of which is dead space that carries no information about the signal. We therefore run the simulation without ever materializing the full waveform array, and only deposit into and operate on the ticks that contain actual signal. The waveforms are stored in a compressed sparse row (CSR) format, in which all ticks signal-free are dropped and what remains is (1) contiguous chunks of active tick values, (2) the starting tick of each chunk in the waveform, (3) the associated channel ID, and (4) the associated label, i.e. the interaction ID or particle ID. To make sure that no signal is discarded, a new chunk starts only where two consecutive detection times on a channel are more than $L$ ticks apart, where $L$ is the length of the SER kernel, and each chunk is kept up to $L$ ticks after its last photoelectron. Since a photoelectron at tick $b$ contributes only to ticks $b,\dots,b+L-1$, the chunks never overlap and every dropped tick is exactly zero, so the compressed waveform is identical, tick by tick, to the fully materialized one. The scintillation, TPB and TTS delays are sampled per photon before the chunking, so their tails are not truncated: a late photon simply starts a new chunk. The only approximation is the finite SER kernel $L = 6\,\mu$s: at this level its overshoot mainly decays as $e^{-t/\tau_o}$ as per Table.~\ref{tab:ser-const}, so the discarded tail carries $\sim1\times10^{-4}$ of the main-pulse area, which is truncated and the remaining part is not re-normalized.
 
Because the chunks are defined by the absence of signal, we do not recommend adding the baseline ADC jitter or a dark rate at this stage, as both would considerably reduce the compressibility of the waveforms and inflate the memory usage and file size. Both are better applied post hoc by the user. For a typical event with $\sim1.8\times{10^5}$ energy deposition steps and $\sim1.3\times{10^6}$ detected photons, the full simulation with raw PCA-compressed LUT takes 2.4 s on a NVIDIA A100 40-GB~\cite{nvidia_a100}, and the compressed output is $\sim6$ MB.

The full pipeline from photon emission to detector-level waveform output is named GOOP, short for "GPU-Optimized Optical Propagation". It also provides an optional and differentiable ADC digitization stage (pedestal, rounding, and n-bit clamping). It is not used in this work, and all waveforms are kept as floating-point ADC values.

\section{Training and Validation}
\label{sec:optim}

\subsection{Features of ground truth LUT}
\label{sec:true_lut}

\begin{figure*}[t!]
    \centering
    \begin{subfigure}[b]{0.32\textwidth}
        \includegraphics[width=\linewidth]{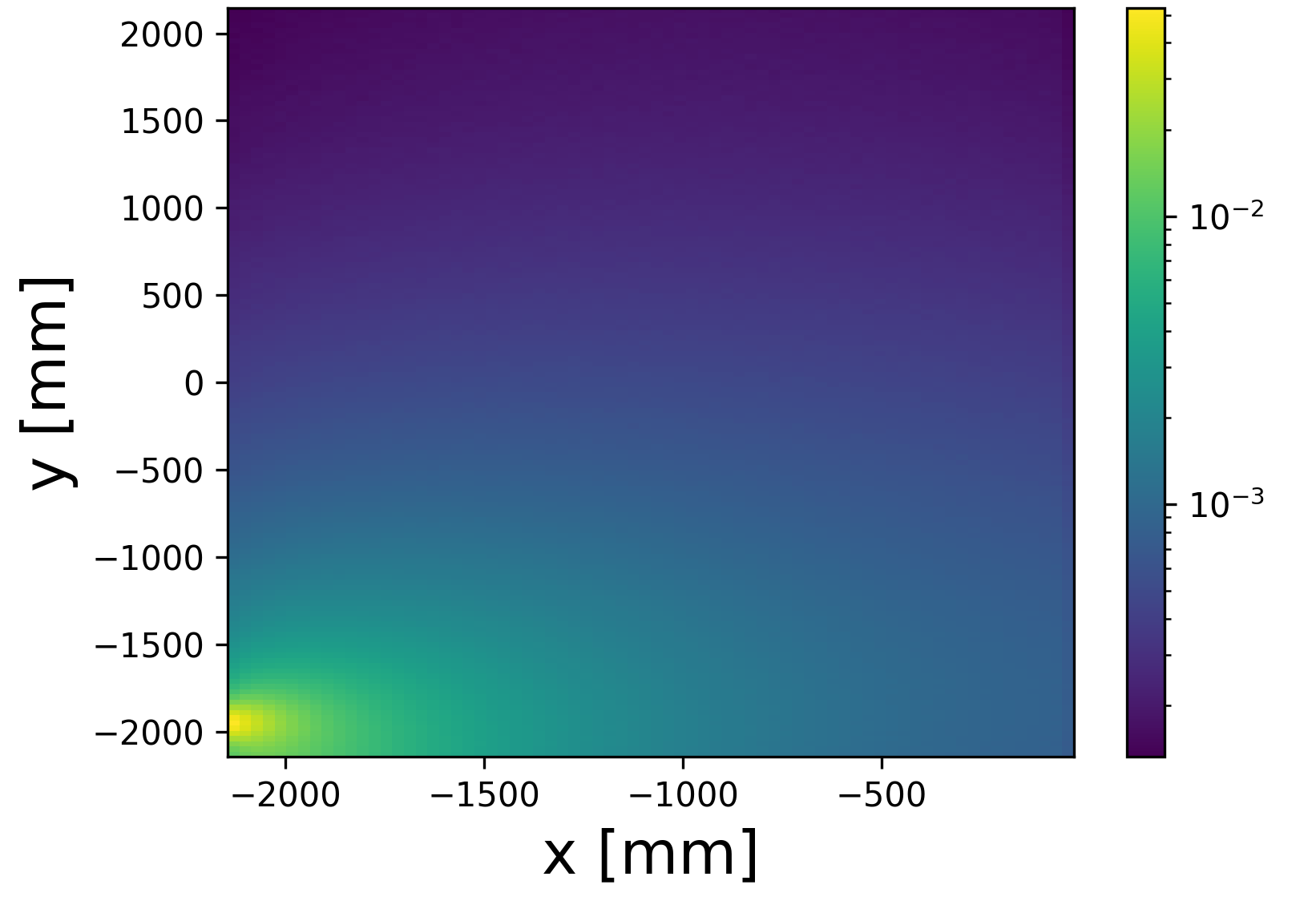}
        \caption{PMT \#0 \@ $z=-1965$ mm}
        \label{fig:pmt0-lut-slice-z--1965}
    \end{subfigure}
    \hfill
    \begin{subfigure}[b]{0.32\textwidth}
        \includegraphics[width=\linewidth]{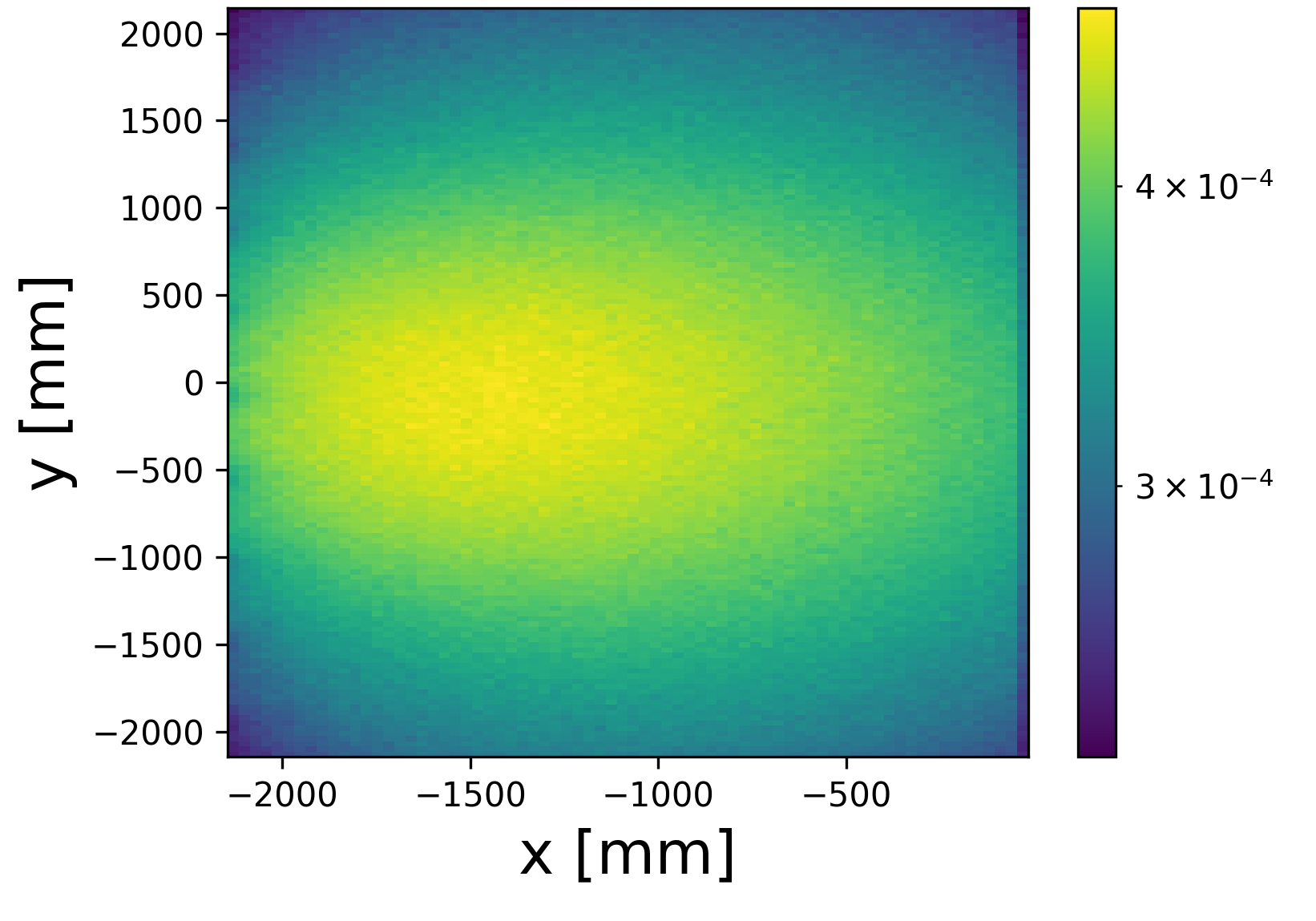}
        \caption{PMT \#40 \@ $z=-1965$ mm}
        \label{fig:pmt40-lut-slice-z-1965}
    \end{subfigure}
    \hfill
    \begin{subfigure}[b]{0.32\textwidth}
        \includegraphics[width=\linewidth]{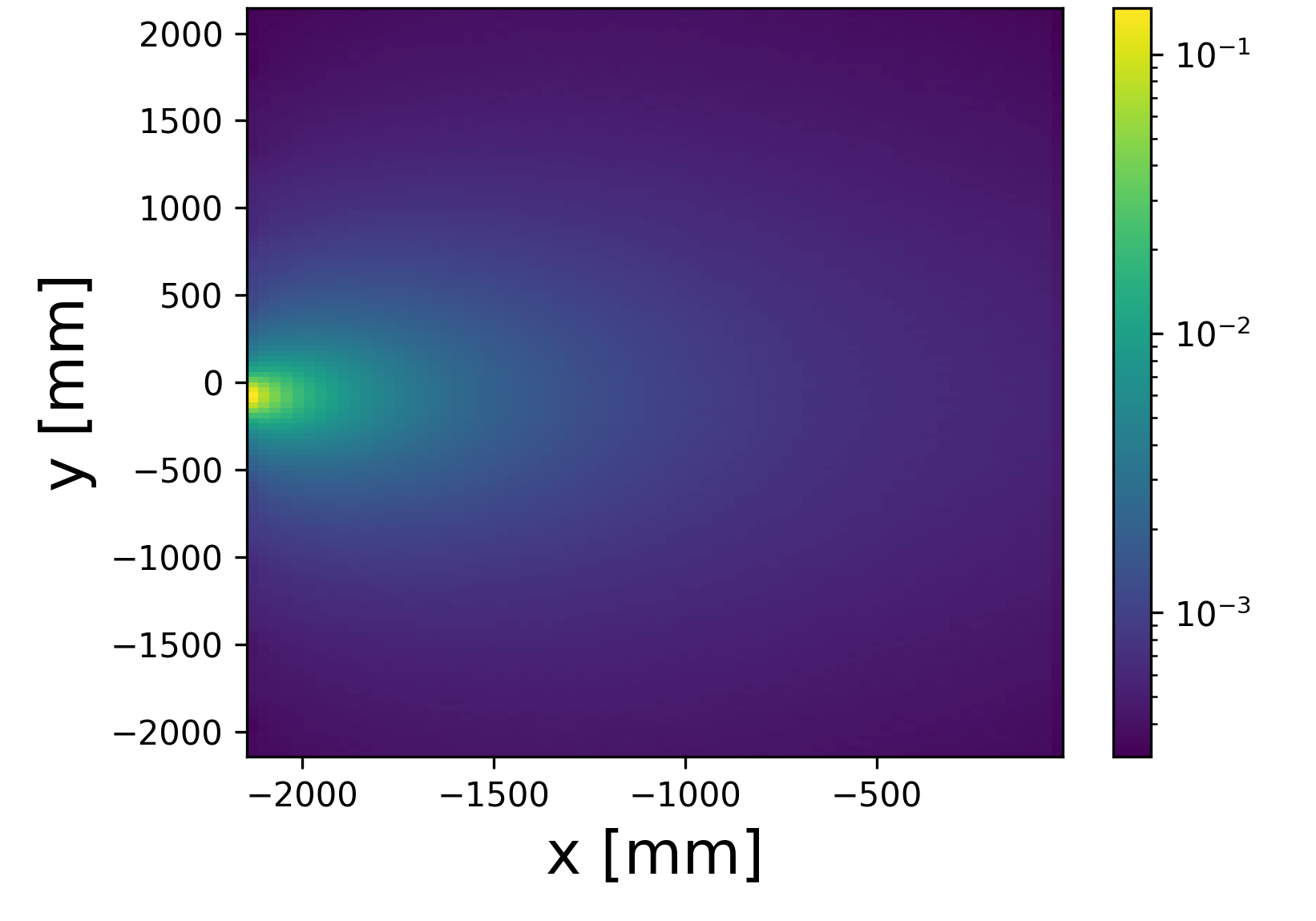}
        \caption{PMT \#40 \@ $z=-15$ mm}
        \label{fig:pmt40-lut-slice-z--15}
    \end{subfigure}
    \caption{The $xy$ 2D slice of ground true visibility map for PMT \#0 and \#40, sliced at $z=-1965$ and $z=-15$ mm.}
    \label{fig:target_2D_sliced_LUT}
\end{figure*}

Although the propagation physics is the same everywhere in the detector, the observed response depends strongly on the emission position in the detector that PMTs response significantly differently to photons emitted at various locations, in which such geometric-dependent processes as reflection and absorption complicate the continuous mapping from spatial coordinates to PMT responses. Fig.~\ref{fig:target_2D_sliced_LUT} shows one example of difference in ground truth LUT for 2 different PMTs and sliced at fixed 2D planes documented in Table.~\ref{tab:truth-check-points}. More plots are presented in Appendix~\ref{app:target-truth}.

\begin{table}[h!]
\begin{center}
    \begin{tabular}{llll}
    \toprule
    & $x$ (mm) & $y$ (mm) & $z$ (mm) \\
    \midrule
    PMT \#0  & -2170.0 & -1963.9 & -1884.0 \\
    PMT \#40 & -2170.0 & -79.9   & 0.0     \\    
    \midrule
    \multirow{3}{*}{$yz$-planes} & -2145.0 & - & - \\
                                 & -1005.0 & - & - \\
                                 & -15.0   & - & - \\
    \hline
    \multirow{3}{*}{$xz$-planes} & - & -1965.0 & -\\
                                 & - & -15.0   & -\\
                                 & - & 1965.0  & -\\
    \hline
    \multirow{3}{*}{$xy$-planes} & - & - & -1965.0 \\
                                 & - & - & -15.0 \\
                                 & - & - & 1965.0 \\
    \bottomrule
    \end{tabular}
\end{center}
\caption{The coordinates of the 2 PMTs used to check the LUT 2D slices. The fixed $x/y/z$ coordinates (voxel centers) of the 2D slices are listed in the lower block of the table. In total 12 slices, 6 for each PMT.}
\label{tab:truth-check-points}
\end{table}

The relative spatial location between each PMT and voxel is one of the dominant contributions to the variance in visibility map, as shown by the pair comparison between Fig.~\ref{fig:pmt0-lut-slice-z--1965}\&~\ref{fig:pmt40-lut-slice-z-1965} and Fig.~\ref{fig:pmt40-lut-slice-z-1965}\&~\ref{fig:pmt40-lut-slice-z--15}. In addition, Fig.~\ref{fig:pmt40-lut-slice-z-1965} show PMT shadowing effect in $x\geq-2160$ mm active volume. Last but not least, the visibility spans $3\sim4$ orders of magnitudes. All of these combined results in a complex $\mathbb{R}^{6}$ mapping with a wide range of discrepant features. 

\begin{figure*}[t!]
    \centering
    \begin{subfigure}[b]{0.3\textwidth}
        \includegraphics[width=\linewidth]{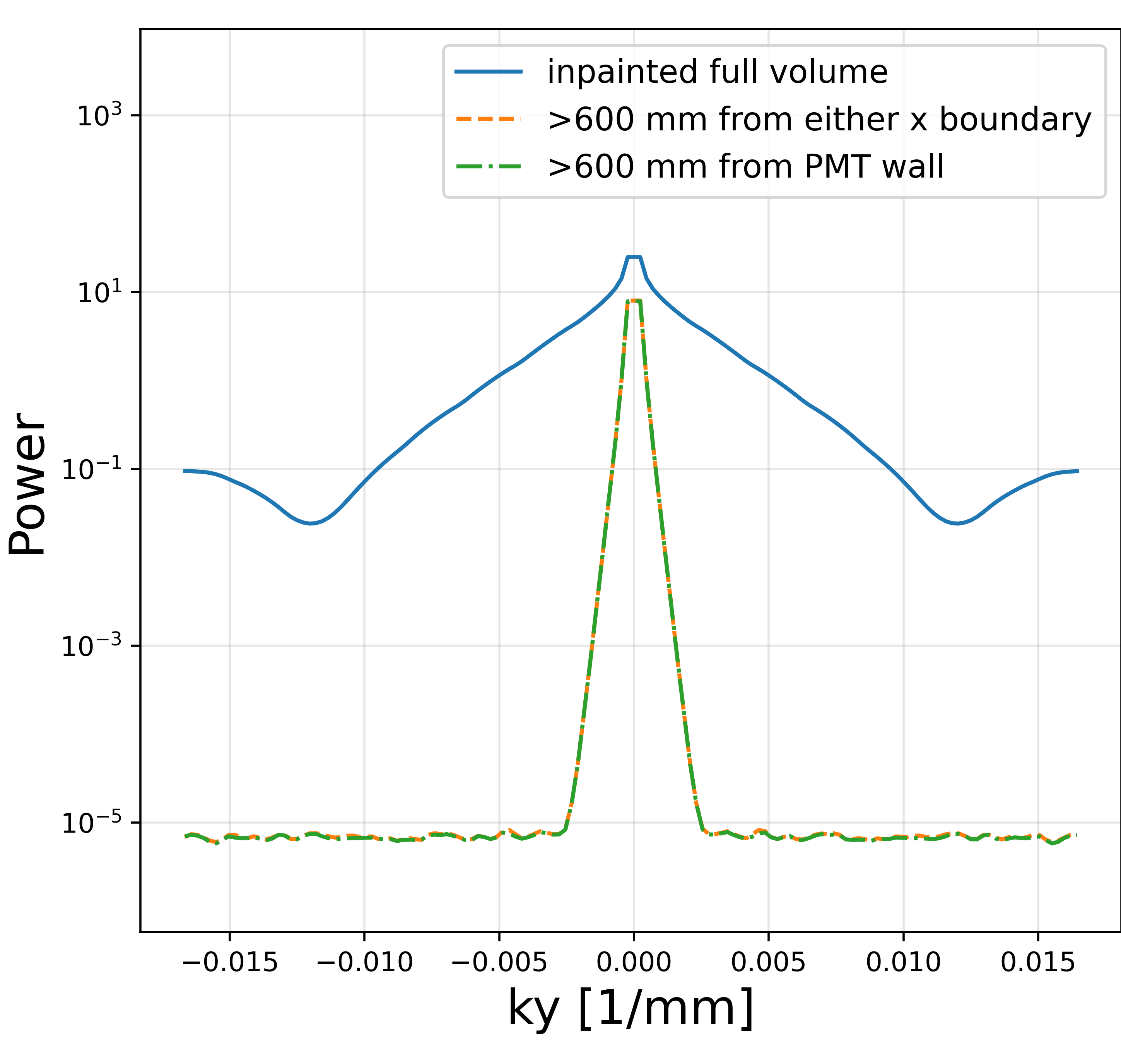}
        \caption{PMT \#40 $v$}
        \label{fig:power-spectra-v}
    \end{subfigure}
    \hfill
    \begin{subfigure}[b]{0.3\textwidth}
        \includegraphics[width=\linewidth]{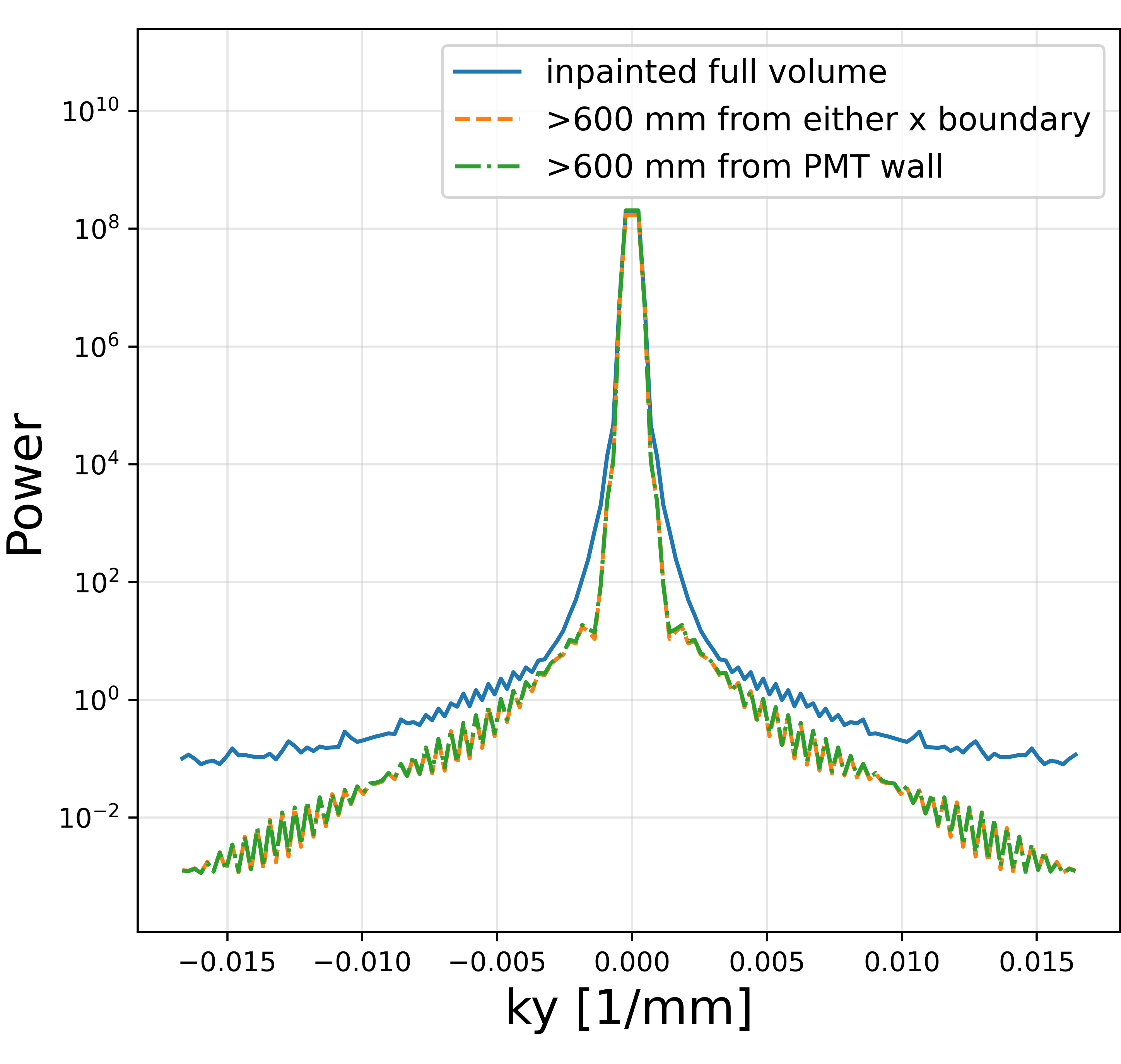}
        \caption{PMT \#40 $t_0$}
        \label{fig:power-spectra-t0}
    \end{subfigure}
    \hfill
    \begin{subfigure}[b]{0.3\textwidth}
        \includegraphics[width=\linewidth]{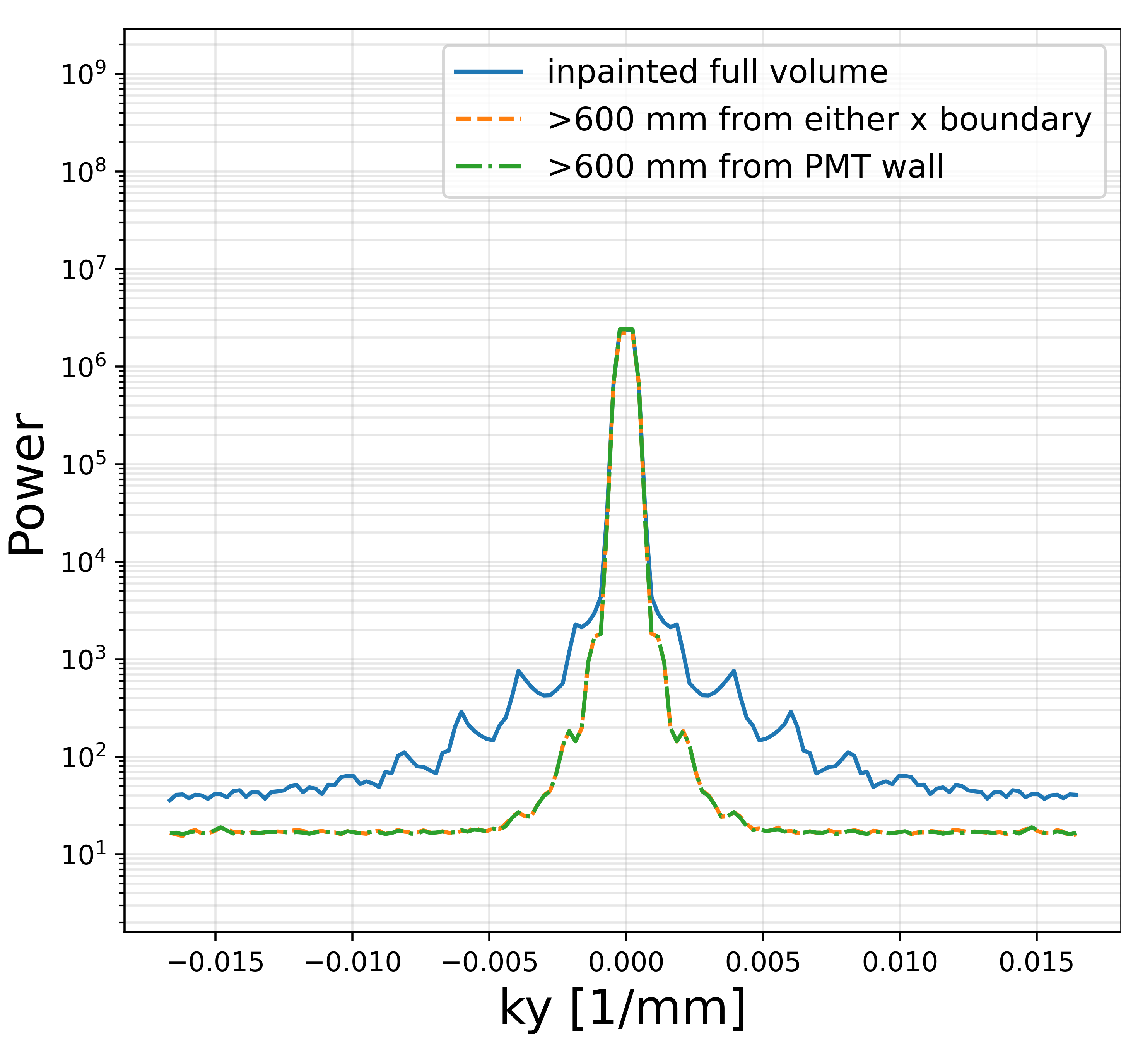}
        \caption{PMT \#40 25\% quantile}
        \label{fig:power-spectra-qt}
    \end{subfigure}
    \caption{Frequency power spectra along $\hat{y}$ of the three SIREN-TV training targets at PMT 40. From left to right: visibility $v$, first arrival time $t_0$, and the quantile $u$-bin at 25\% probability. The blue curve represent the full volume of our detector, the orange with 20 voxels along $\hat{x}$ excluded from either boundary, and green with 20 voxels excluded only from the PMT wall.}
    \label{fig:pmt_40_target_power_spectra}
\end{figure*}

We demonstrate the complexity of LUT by power of frequency modes as shown in Fig.~\ref{fig:pmt_40_target_power_spectra}. Here we observe that $v$, $t_0$, and $Q_t$ have significantly different frequency contents. Fig.~\ref{fig:pmt_40_target_power_spectra} shows the power spectra along $\hat{y}$ of the three target fields: $v$, $t_0$, and the 25\% quantile of $Q_t$, for PMT \#40, located at $y = -80$~mm, $z = 0$ on the PMT wall. Each field is read from the voxel grid along $\hat{y}$, Fourier transformed and averaged over $(\hat{x}, \hat{z})$. For $N$ voxels of edge length $d = 30$~mm, the resulting spatial frequencies are $k_m = m/(Nd)$, $m = 0, 1, \dots, N/2 $~\cite{Nyquist1928, Shannon1949}. The highest frequency the LUT can represent is therefore $k_{\max} = 1/(2d) = 1/60~\mathrm{mm}^{-1}$, which corresponds to a field alternating between adjacent voxels. 

Hann-window~\cite{blackmantukey1958} is applied along $\hat{y}$ and $\hat{z}$, while $\hat{x}$ left untapered since the PMTs sit on a single $x$-wall, so the near-PMT region of interest lies at one detector edge in $\hat{x}$ and a symmetric taper would suppress precisely the region under study. The power (Fourier term's magnitude squared) is then marginalized over the two axes orthogonal to each of $k_x$, $k_y$, $k_z$ to give 1D spectra per field. 
PMT-voxel pairs with zero visibility are filled in by inpainting from their nearest valid neighbor rather than left as zero, since a hard zero at a scattered location would otherwise show up as spurious high-frequency power unrelated to the field's real structure. Because the transform is not normalized, absolute power is not comparable between fields of different physical units, so each spectrum should be read in relative terms to its own low-$k$ peak and only the rate of falloff is compared. 

Visibility retains substantial power out to the highest resolvable $k$, $Q_t$ falls off faster, and $t_0$ falls off the fastest of the three. Meanwhile, $Q_t$ shows more local spiky structure in $k$ whereas $v$ has a smooth distribution. Fig.~\ref{fig:pmt_40_target_power_spectra} shows that excluding 600~mm closest to the PMT wall lowers the high-$k$ power of visibility along $\hat{y}$ by about four orders of magnitude, down to a flat floor. Excluding 600~mm from the cathode side as well does not introduce significant change: the orange and green curves coincide. For $Q_t$, the same cut removes the spiky structure and lowers the floor by about a factor of two. Away from the PMT wall the LUT is therefore smooth up to its statistical noise, and the features that are hard for a smooth representation to learn are concentrated within $\sim$600 mm of the wall. This is consistent with the larger SIREN-TV visibility bias at small $D_{wall}$ in Fig.~\ref{fig:vis-bias-dwall}. The ripples in $t_0$ are aliasing artifact due to the fact that we computed one $t_0$ per voxel, as described by Fig.~\ref{fig:t0-aliasing} in Appendix~\ref{app:target-truth}. This ordering, from most to least high-frequency content, is what motivates giving $Q_t$ the largest $\omega_0$ and $t_0$ the smallest. A single choice of $\omega_0$ and depth $D=n-1$ can therefore not be optimal for all three targets at once.

\subsection{Training of SIREN-TV}
\label{sec:training}

SIREN-TV is trained on the full LUT, using 81 (half of the total $N_{d}=162$) PMTs since the detector is symmetric about the opaque cathode plane, and every voxel of the $N_g=77\times144\times144$ grid described in Sec.~\ref{sec:photo-prop}. A sinusoidal activation is bounded to $[-1,1]$, but the raw visibility across PMT-voxel pairs spans $\sim{4}$ orders of magnitude because of the $1/r^2$ falloff. We therefore regularize $v$ with the log transform of Eq.~\eqref{eq:xform-vis},
\begin{equation}
  y = \frac{\log_{10}(v+\varepsilon) - \log_{10}\varepsilon}
           {\log_{10}(v_{\max}+\varepsilon) - \log_{10}\varepsilon},
  \qquad \varepsilon = 10^{-8},
  \label{eq:xform-vis}
\end{equation}
which stays smooth and differentiable at $v=0$. $t_0$ follows the milder linear dependence of $r$ and spans a much narrower numerical range, so no such transform is needed. $Q_t$ lies in $[0,1]$ by construction.

\subsubsection{Loss functions and ablations}
\label{sec:loss_func}

As described in Sec.~\ref{sec:sirentv}, $v$, $t_0$, and $Q_t$ are each predicted by an independent SIREN branch and trained with its own loss function, described below.

\textbf{L2 loss for $Q_t$}. We apply a per-bin, equally-weighted L2 loss on the predicted $Q_t$. As noted in Sec.~\ref{sec:chroma}, the quantile levels are stored on a log time scale, which compresses the late tail of the distribution relative to the early, high-mass region. An equal per-bin weight in this compressed space therefore emphasizes accuracy in the early bins, i.e. the prompt photon hits, where most of the probability mass and the physically relevant timing information sit.
\begin{equation}
\label{eq:l2loss}
L_{Q_t} = \mathbb{E}_{ijk}\left[(p^{ijk} - t^{ijk})^2\right]
\end{equation}
where $p^{ijk}$ and $t^{ijk}$ are the predicted and target values at quantile bin $i$, PMT $j$, and voxel $k$.

\textbf{Huber loss on $t_0$}. The target $t_0$ is stored on a linear scale. In a real physics analysis, the achievable time resolution is set by the electronics sampling rate, which is 1 ns in this simulation (the common bin width of the smearing kernels in Sec.~\ref{sec:conv-fft}). We therefore use a Huber loss with a 1 ns transition: errors below 1 ns are penalized quadratically, since no downstream analysis can resolve differences finer than 1 ns anyway, while errors above 1 ns are penalized linearly, pushing the model toward sub-ns agreement where it matters.
\begin{equation}
\label{eq:huberloss}
L_{t_0} = \left\{
\begin{array}{ll}
& 0.5\cdot\mathbb{E}_{jk}\big[(p^{jk} - t^{jk})^2\big],\,|p^{jk} - t^{jk}| < 1 \\
& \mathbb{E}_{jk}\big[|p^{jk} - t^{jk}|\big] - 0.5,\, \text{otherwise}\\
\end{array}
\right.
\end{equation}
where $p^{jk}$ and $t^{jk}$ are the predicted and target $t_0$ for PMT $j$ and voxel $k$.

\textbf{Poisson negative log-likelihood ratio (NLLR) for $v$}. Because $v$ is fundamentally a photon-count statistic, a distant voxel has a lower visibility and therefore a smaller expected photon count than a nearby voxel, and so is subject to larger relative statistical fluctuations. Weighting every voxel equally, as an L2 loss would, does not account for this varying intrinsic uncertainty. We therefore use the Poisson NLLR between the predicted and target $v$ as the loss,
\begin{equation}
  D(v_p,v_t) = N_\gamma\cdot\mathbb{E}_{jk}\left[(v^{jk}_p-v^{jk}_t) + v_t^{jk}\log \frac{v^{jk}_t}{v^{jk}_p}\right],
  \label{eq:poisson-nllr}
\end{equation}
where $v_p^{jk}$ and $v_t^{jk}$ are the predicted and target visibility for PMT $j$ and voxel $k$.

\textbf{Ablations for hyper-parameters}. 
Because the three SIREN branches of Eq.~\eqref{eq:sirentv} are independent sub-networks with no shared weights, each loss term is keyed to a single output, and gradient-norm clipping is applied per branch rather than globally, the gradients reaching one branch are unaffected by the presence of the others: training one branch on its own is therefore equivalent to training it as part of the full model up to the random seed. This lets us ablate each branch on its own instead of sweeping the full joint configuration. We ablate in two stages: Stage 0 sweeps $\omega_0$ at a fixed depth to find a good spatial bandwidth for each target, and Stage 1 then sweeps depth at the $\omega_0$ chosen in Stage 0. Each candidate is trained for the same fixed budget of 1000 epochs and evaluated at that checkpoint, so candidates are ranked by how quickly they converge to a good representation rather than by their fully-trained accuracy; a configuration that needs many more epochs to reach the same quality is disfavored even if it would eventually catch up. We finalize on the hyperparameters summarized in Table.~\ref{tab:sirentv-hyperparam}; the full ablation results, including the prediction-vs-target comparison used to rank candidates, are in Appendix~\ref{app:sirentv-ablation}.

\begin{table}[h!]
    \centering
    \begin{tabular}{p{4.2cm}|p{1cm}|p{1cm}|p{1cm}}
    \hline
    Ablation stages & $t_0$ & $v$ & $Q_t$ \\
    \hline
    Stage 0: $\omega_0$ & 15 & 30 & 120 \\
    \hline
    Stage 1: Hidden layer depth & \multicolumn{2}{p{2cm}|}{9} & 6 \\
    \hline
    \end{tabular}
    \caption{Two-stage ablation results for the SIREN-TV hyperparameters $\omega_0$ and hidden layer depth ($D=n-1$, where $n$ includes the input layer). Stage 0 sweeps $\omega_0$ for each target at a fixed depth of 6 hidden layers; Stage 1 then sweeps depth using the $\omega_0$ chosen in Stage 0. See Appendix~\ref{app:sirentv-ablation} for details.}
    \label{tab:sirentv-hyperparam}
\end{table}

All configurations use AdamW~\cite{LoshchilovH19} (\texttt{lr}$=10^{-5}$) with a \texttt{CosineAnnealingLR}~\cite{loshchilov2017sgdr} schedule ($T_{\max}=2000$, $\eta_{\min}=10^{-7}$), gradient-norm clipping at 1.0, sum reduction over the batch, and a batch size of 512 over 6000 epochs.

\subsection{SIREN-TV Performance}
\label{sec:validation}

In the PCA approach, only the quantile distribution $Q_t$ is compressed; $v$ and $t_0$ are kept at their exact full-LUT values. We therefore compare SIREN-TV's predicted $v$ and $t_0$ against the full-LUT truth directly, and compare $Q_t$ across three versions: the full-LUT truth, the PCA reconstruction, and the SIREN-TV prediction.

\subsubsection{Statistical validation of the $v$ estimation}
\label{sec:val-stats}

Because $v$ is a photon count subject to irreducible Poisson fluctuations, the natural performance question is not ``how small is the residual" but ``how small is the residual \emph{relative to the statistical floor set by counting statistics}." We quantify the residual with the symmetric bias
\begin{equation}
  b(p,t) = \frac{2\,|p-t|}{|p+t|},
  \label{eq:sym-bias}
\end{equation}
Eq.~\eqref{eq:sym-bias} is well-defined as target $t\to0$ as long as $(p+t)\neq0$, whereas $|p-t|/t$ diverges around $t\to0$. PMT-voxel pairs with $v_\mathrm{true} < 10^{-6}$ are excluded since it is highly unlikely for real scenario experiment to register at least 1 photon hit in PMT below this visibility level. We assess $b$ against the Poisson floor in 2 complementary ways.

\begin{figure}[h!]
    \centering
    \begin{subfigure}[b]{0.75\linewidth}
        \includegraphics[width=\linewidth]{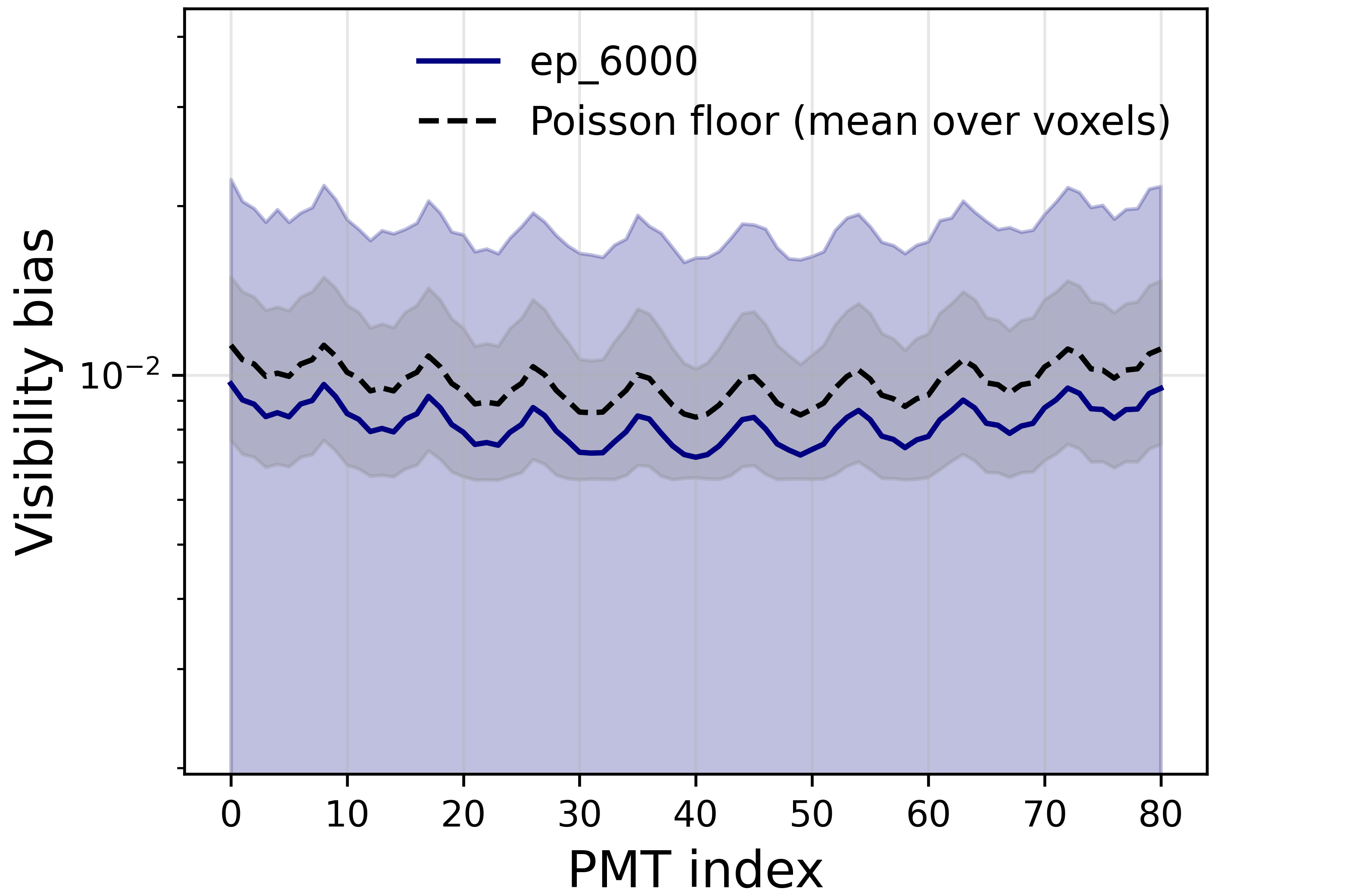}
        \caption{Per-PMT mean biases}
        \label{fig:vis-perPMT-bias}
    \end{subfigure}
    \hspace{1pt}
    \begin{subfigure}[b]{0.8\linewidth}
        \includegraphics[width=\linewidth]{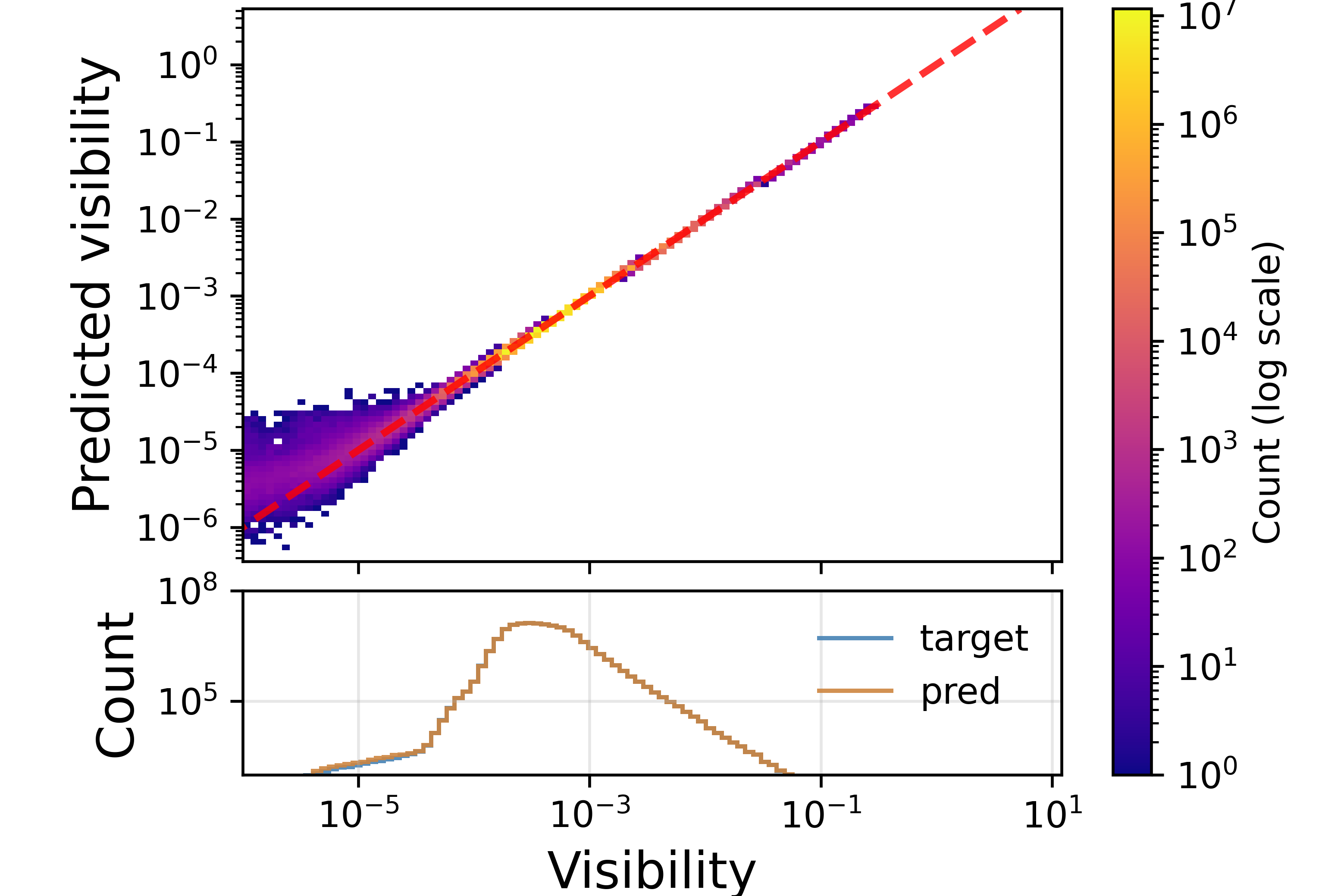}
        \caption{Prediction vs. Truth}
        \label{fig:vis-bias-2D}
    \end{subfigure}
    \caption{PMT visibility prediction bias. (a) Per-PMT biases. The blue curve represents the mean-over-voxels SIREN-TV prediction bias calculated by Eq.~\eqref{eq:sym-bias}, and the dashed black curve the mean of Poisson uncertainties. The standard deviation in each group is shown with the colored band. The parabolic shape with increasing uncertainties in edge PMTs is due to the fact that those PMTs receive less light compared to the central ones. The $y$-axis is truncated at 0.001. (b) Predicted vs. target truth for every voxel in the detector. The bottom panel shows the true visibility profile. Good convergence to $y=x$ is achieved across a wide span of truth value, with low true visibility voxels more challenging to learn by SIREN-TV, as a result of the use of Poisson likelihood ratio loss from Eq.~\eqref{eq:poisson-nllr}.}
    \label{fig:vis-bias}
\end{figure}

\paragraph{Visibility bias band vs. the Poisson floor.} For each of the $81$ PMTs $j$, we form two populations over its visible voxels $i$: the observed bias values $\{b_i = b(v_{\mathrm{pred},i}, v_{\mathrm{true},i})\}$, and the per-pair theoretical Poisson floor values $\{\sigma_{\mathrm{floor},i} = 1/\sqrt{n_i}\}$, where $n_i = N_{\gamma}\cdot v_{\mathrm{true},i}$ is that \emph{specific} PMT-voxel pair's own expected observed photon count. The two populations are compared per PMT. Because a single PMT's field of view spans both near and far voxels, the Poisson floor population is intrinsically wide. This width reflects genuine physical
heterogeneity in photon counts across pairs, not a sampling uncertainty. The relevant check is therefore whether the bias band sits within the floor band across PMTs, not whether either band vanishes. Fig.~\ref{fig:vis-perPMT-bias} shows that after 6000 epochs training, SIREN-TV does a decent job in predicting the visibility for any PMT-voxel pair, with the mean bias residing below the Poisson floor and voxel-by-voxel variance slightly above. We show in Appendix~\ref{app:close-test} that the predicted visibility bias does not contribute to error in reconstructing photon emission point in the detector.

\begin{figure}[h!]
    \centering
    \begin{subfigure}[b]{0.8\linewidth}
        \includegraphics[width=\linewidth]{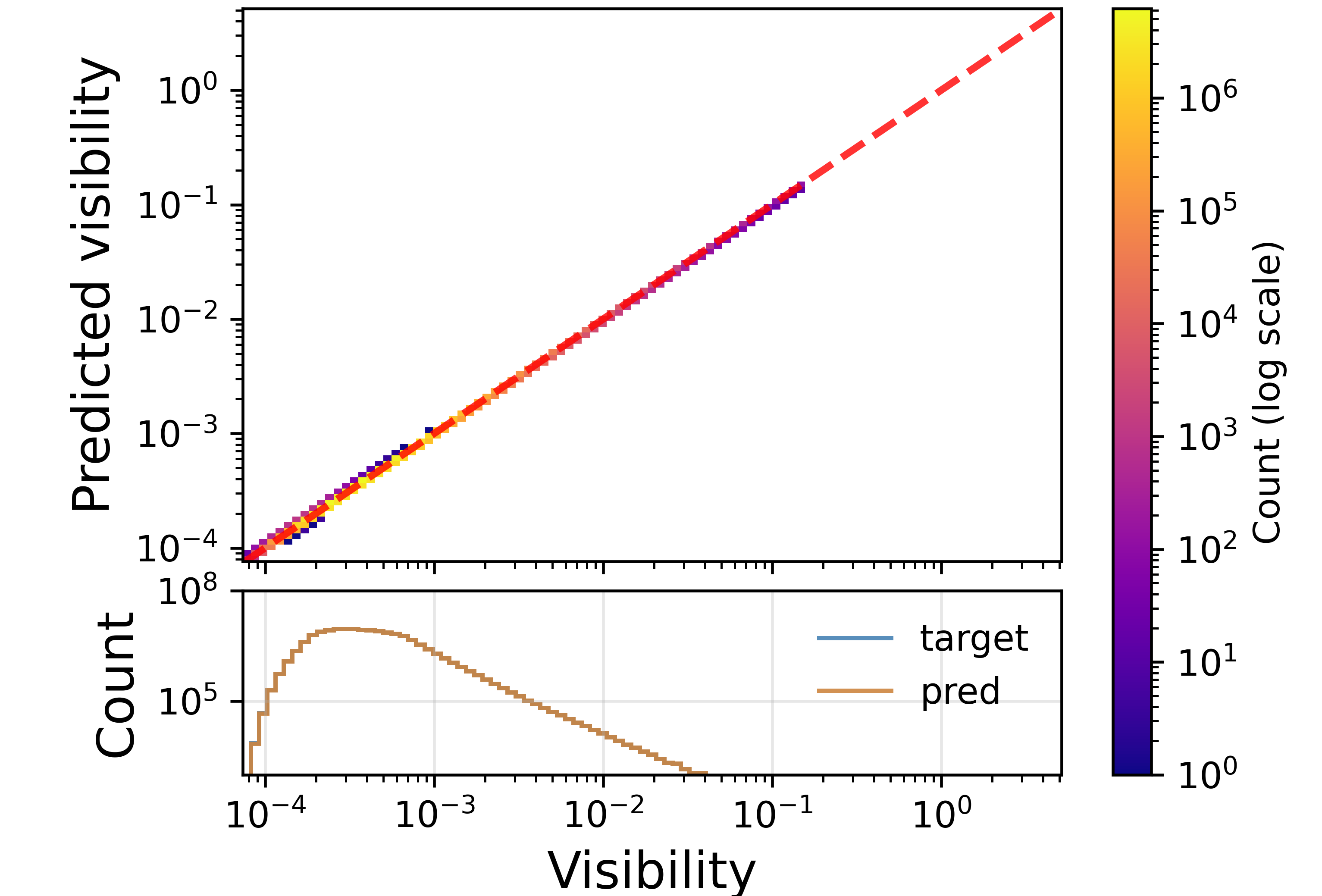}
        \caption{Predicted vs. true visibility for $|x| \leq 2160$ mm.}
        \label{fig:vis-bias-2D-actv} 
    \end{subfigure}
    \hspace{1pt}
    \begin{subfigure}[b]{0.7\linewidth}
        \includegraphics[width=\linewidth]{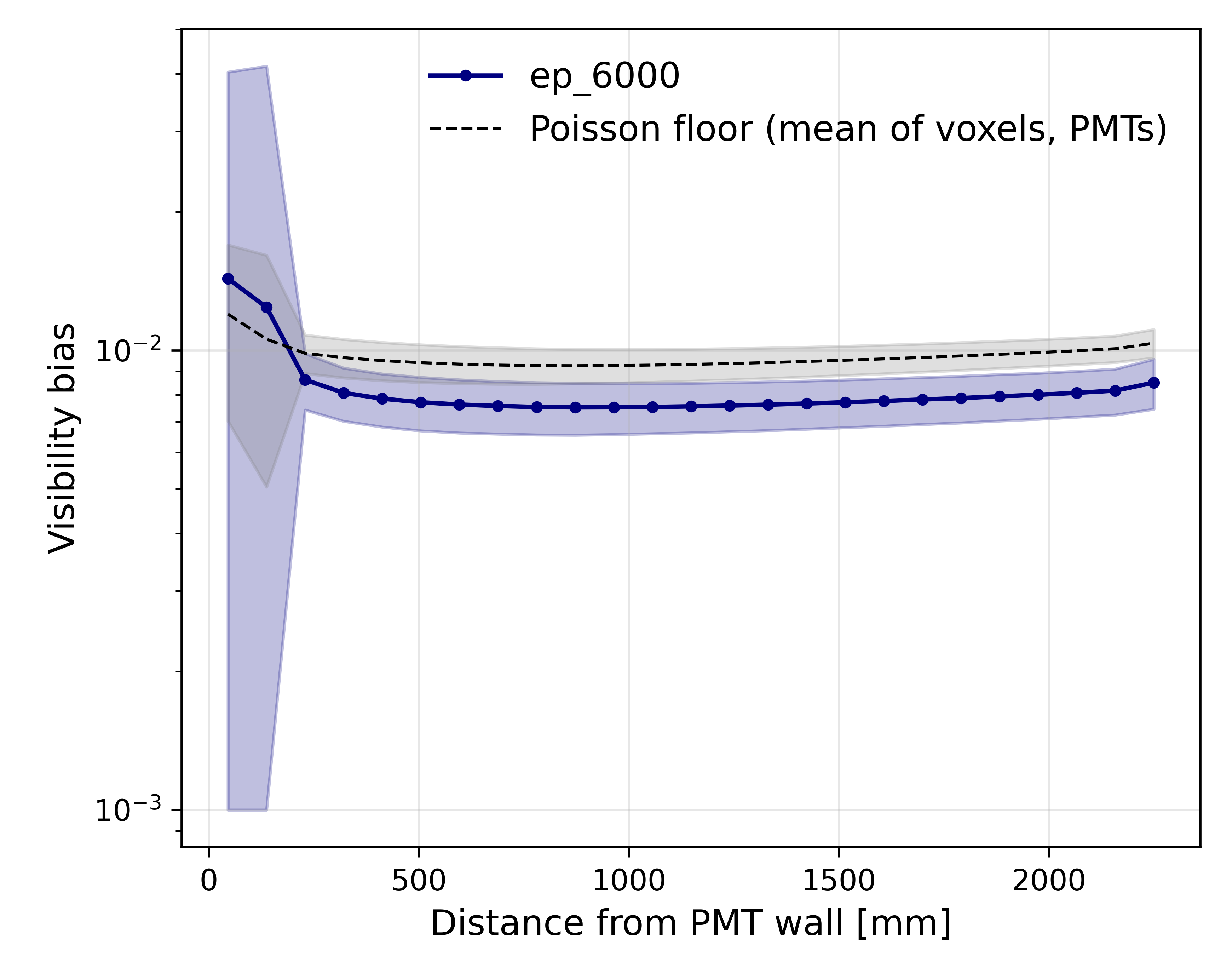}
        \caption{Visibility bias per $D_{wall}$ with the prediction bias and Poisson floor as described in Fig.~\ref{fig:vis-bias}. The $y$-axis is truncated at $10^{-3}$.}
        \label{fig:vis-bias-dwall} 
    \end{subfigure}
    \caption{SIREN-TV visibility prediction is dependent on the distance between the photon emission positions and PMTs.}
\end{figure}

\paragraph{Voxel distance to PMT wall.} We noticed that the dispersed predicted visibility towards the low true visibility tail in Fig.~\ref{fig:vis-bias-2D} was from the photons emitted out of the active volume, e.g. between the wire planes and the PMT wall. Fig.~\ref{fig:vis-bias-2D-actv} shows the same plot but excluding the area of $|x| > 2160$ mm. We repeat the same band-vs-band comparison binned by voxel distances to the PMT wall in $\hat{x}$ direction: $D_{wall}$. Within each distance bin, we collect the per-pair bias values $\{b_i\}$ and per-pair Poisson floor values $\{\sigma_{\mathrm{floor},i} = 1/\sqrt{n_i}\}$ over all pairs falling in that bin. Because visibility $v$, and hence $n_i$, varies across pairs at fixed distance in $\hat{x}$, the floor band retains real width at every bin. As shown by Fig.~\ref{fig:vis-bias-dwall}, only the voxels near the PMT wall show a larger mean bias than the Poisson floor. This is consistent with Fig.~\ref{fig:power-spectra-v} that most of the high frequency features difficult for SIREN-TV to learn lie within 600 mm from the PMT wall. For voxels far from the PMT wall, SIREN-TV has achieved a prediction better than the statistical fluctuation indicated by the Poisson floor band.

\subsubsection{Time-offset ($t_0$) bias}
\label{sec:val-t0}

\begin{figure}[h!]
    \centering
    \includegraphics[width=0.8\linewidth]{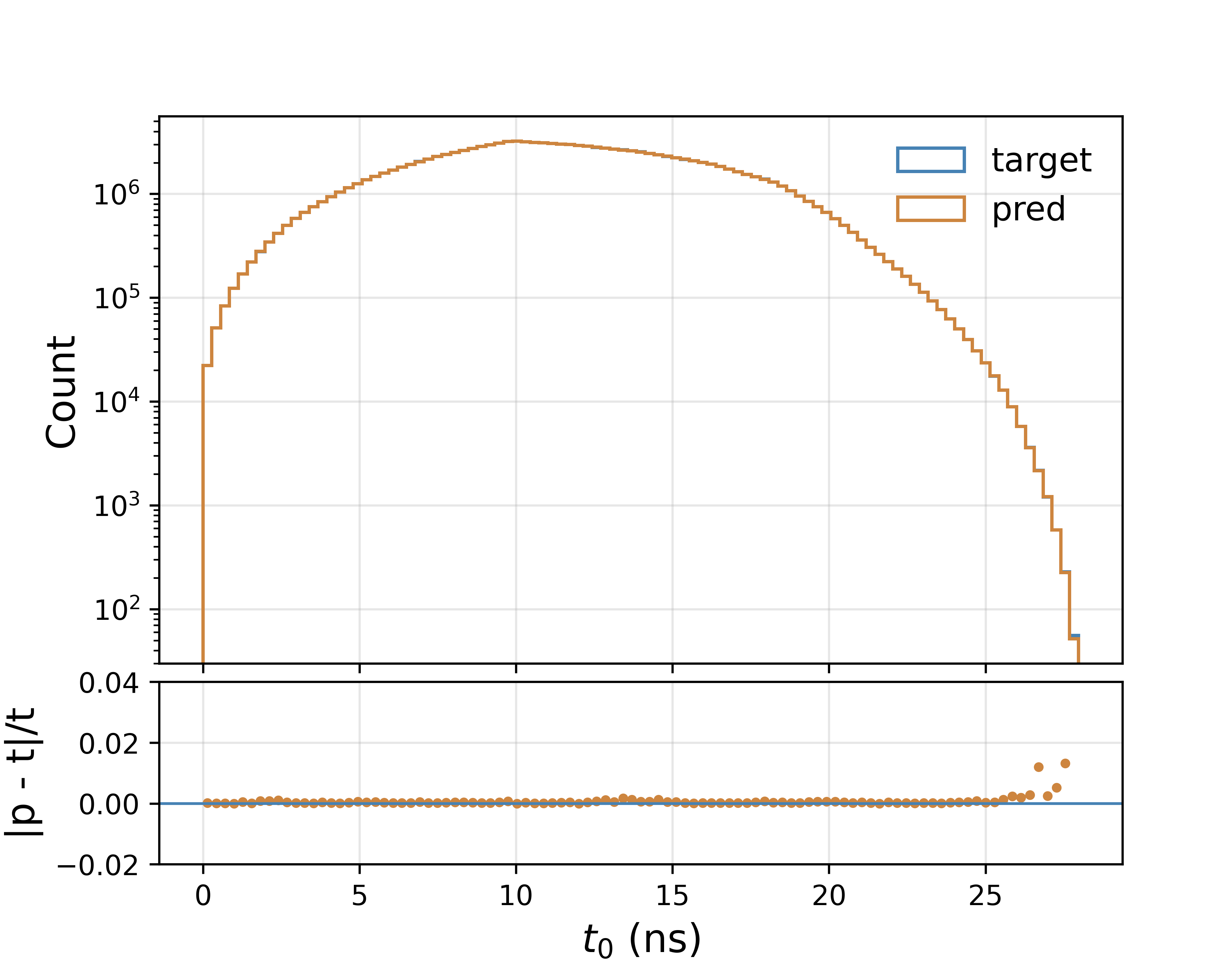}
    \caption{Predicted and target truth $t_0$ distributions, with per-bin residual plotted in the bottom panel. All bins agreed within 1\% except for 2 towards the larger $t_0$ tail with less statistics, which is bounded within 2\% difference.}
    \label{fig:t0-bias}
\end{figure}

We separately validate the predicted photon arrival time offset $t_0$ against the target value. $t_0$ is the geometric time of flight between a voxel and a PMT, so unlike $v$ and $Q_t$ it is meaningful even when visibility is zero, and we do not restrict this check to visible PMT-voxel pairs. The mean value of signed bias $t_{0,\mathrm{pred}} - t_{0,\mathrm{true}}$ after 6000 epochs is $7.45(\pm6.44)\times10^{-4}$ ns. Fig.~\ref{fig:t0-bias} shows the overall $t_0$ distribution for all PMT-voxel pairs. A good consistency between the target truth and prediction is observed at all $t_0$ values.

\subsubsection{Quantile ($Q_t$) bias}
\label{sec:val-qt}

\begin{figure}[h!]
    \centering
    \begin{subfigure}[b]{0.8\linewidth}
        \includegraphics[width=\linewidth]{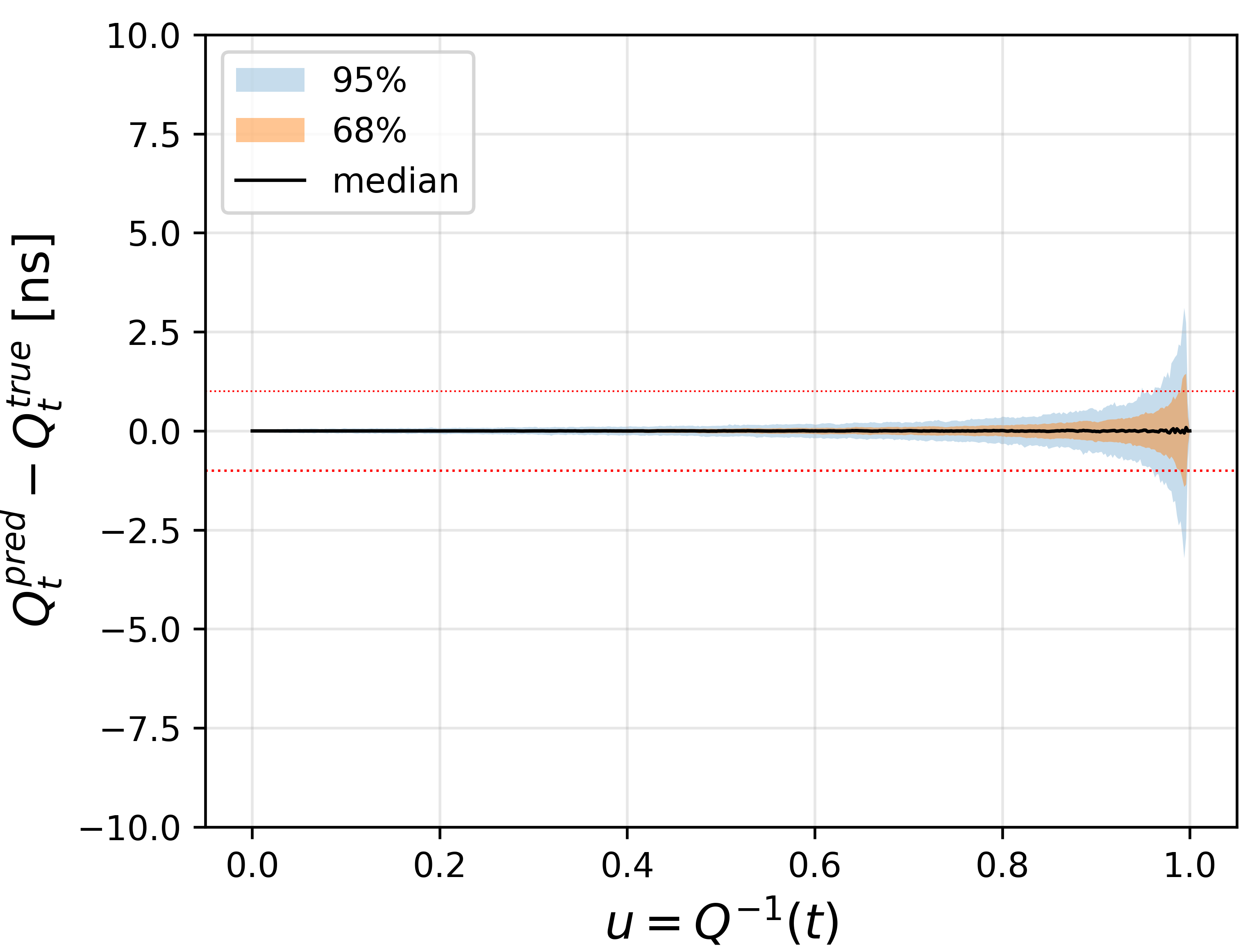}
        \caption{PCA $\delta{Q_t}$}
        \label{fig:quantile-tick-diff-pca}
    \end{subfigure}
    \vspace{2pt}
    \begin{subfigure}[b]{0.8\linewidth}
        \includegraphics[width=\linewidth]{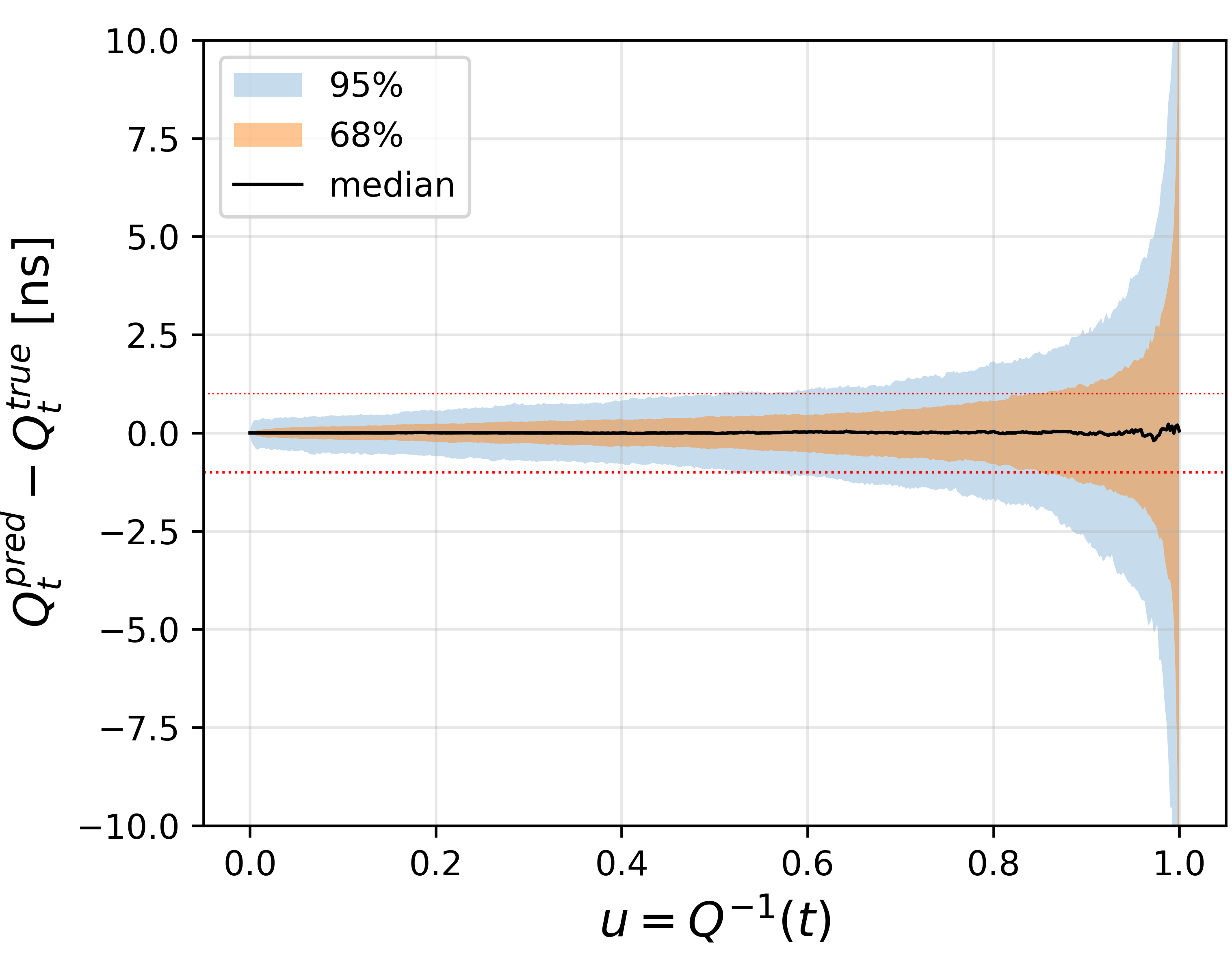}
        \caption{SIREN-TV $\delta{Q_t}$}
        \label{fig:quantile-tick-diff-siren}
    \end{subfigure}
    \caption{The difference in the expected timing of a given probability mass, compared between the PCA vs. raw target LUT in panel (a) and the SIREN-TV vs. raw target LUT in panel (b). The median, 68\% and 95\% quantile for the full selected PMT-voxel pairs' distribution are shown in each panel. Red dashed horizontal lines represent the 1 ns resolution limit decided by the downstream convolution kernels.}
    \label{fig:qt-tick-bias}
\end{figure}

We apply a mask to threshold the number of detected photons per PMT $N_\text{seen}\geq100$ for the quality check on the predicted PMT response, as lower $N_\text{seen}$ corresponds to noisier quantiles. Out of all voxels in the detector, 10000 voxels are selected at random for the checks in this section. Figs.~\ref{fig:quantile-tick-diff-pca} and~\ref{fig:quantile-tick-diff-siren} show the comparison with the target raw quantile from LUT for the PCA and SIREN-TV approaches, respectively. The check is done on the quantity:
\begin{equation}
    \delta{Q_t}(u) = \left(Q_t^{pred} - Q_t^{true}\right)|_u
    \label{eq:dq}
\end{equation}
where the timing tick $Q_t$ corresponding to the probability $u$ are being compared. In both cases, the bias in prediction for timing ticks increases as the probability increases. In other words, larger error appears where the CDF is approaching unity, exactly in the tail of the PMT timing PDF. This is expected given how the quantile $Q_t$ is constructed. Since $Q_t$ is of equal probability mass bins, the later bins will therefore have much wider time spans due to the flatness in that region of the PDFs. Those late bins are of the worse timing resolution, and therefore suffer from larger error in timing due to the binned comparison. However, since just the rising edge of the PMT response PDF is essential to reconstruct the photon emission point, which is $u\leq0.5$ in the CDF, and for both cases the $u\leq0.5$ region has $\sim$1 ns accuracy for over 99\% of the PMT-voxel pairs as shown in Table.~\ref{tab:dq-summary}, in which the 1 ns limit is defined by the downstream smearing kernels described in Sec.~\ref{sec:conv-fft}), we consider this increasing bias in the falling tail as a benign feature, which is also demonstrated in Appendix~\ref{app:close-test}.

\begin{table}[h!]
    \centering
    \begin{tabular}{p{3cm}|p{2cm}|p{2cm}}
    \toprule
     & $\mathbb{E}\left(|\delta{Q_t}|\right)$ [ns] & $p_{99}$ $|\delta{Q_t}|$ [ns]\\
    \hline
    PCA $\forall{u}$ & 0.09 & 0.92 \\
    PCA $(u\leq0.5)$ & 0.03 & 0.14 \\
    \hline
    SIREN-TV $\forall{u}$ & 0.56 & 4.44 \\
    SIREN-TV $(u\leq0.5)$ & 0.21 & 1.03 \\
    \bottomrule
    \end{tabular}
    \caption{The mean and 99\% quantile ($p_{99}$) of $|\delta{Q_t}|$ for PCA and SIREN-TV. In each case, two populations are considered: across all probability mass $\forall{u}$ and the first 50\% $u\leq0.5$ focusing on the PMT timing response rising edge.}
    \label{tab:dq-summary}
\end{table}

\begin{figure}[h!]
\centering
    \includegraphics[width=0.9\linewidth]{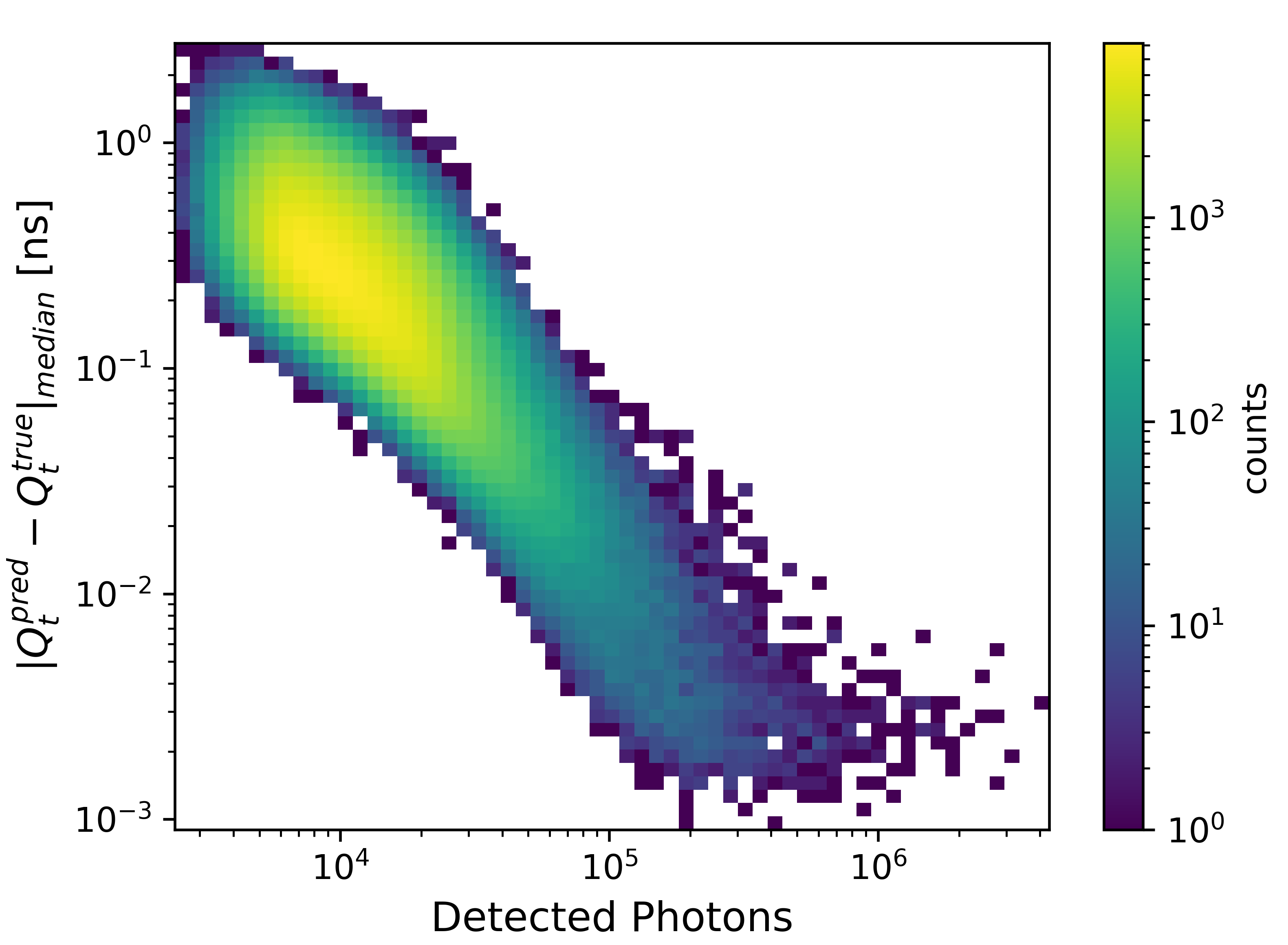}
    \caption{Median $\delta Q_t$ between the SIREN-TV prediction and the target truth as a function of $N_\text{seen}$.}
    \label{fig:dq-ndet-siren}
\end{figure}

On the other hand, a closer look at the predicted and target CDFs reveals the underlying cause of the apparently ``worse'' performance of SIREN-TV relative to PCA. As shown in Fig.~\ref{fig:dq-ndet-siren}, the bias $\delta Q_t$ increases as $N_{\text{seen}}$ decreases.

\begin{figure}[t!]
    \centering
    \includegraphics[width=0.85\linewidth]{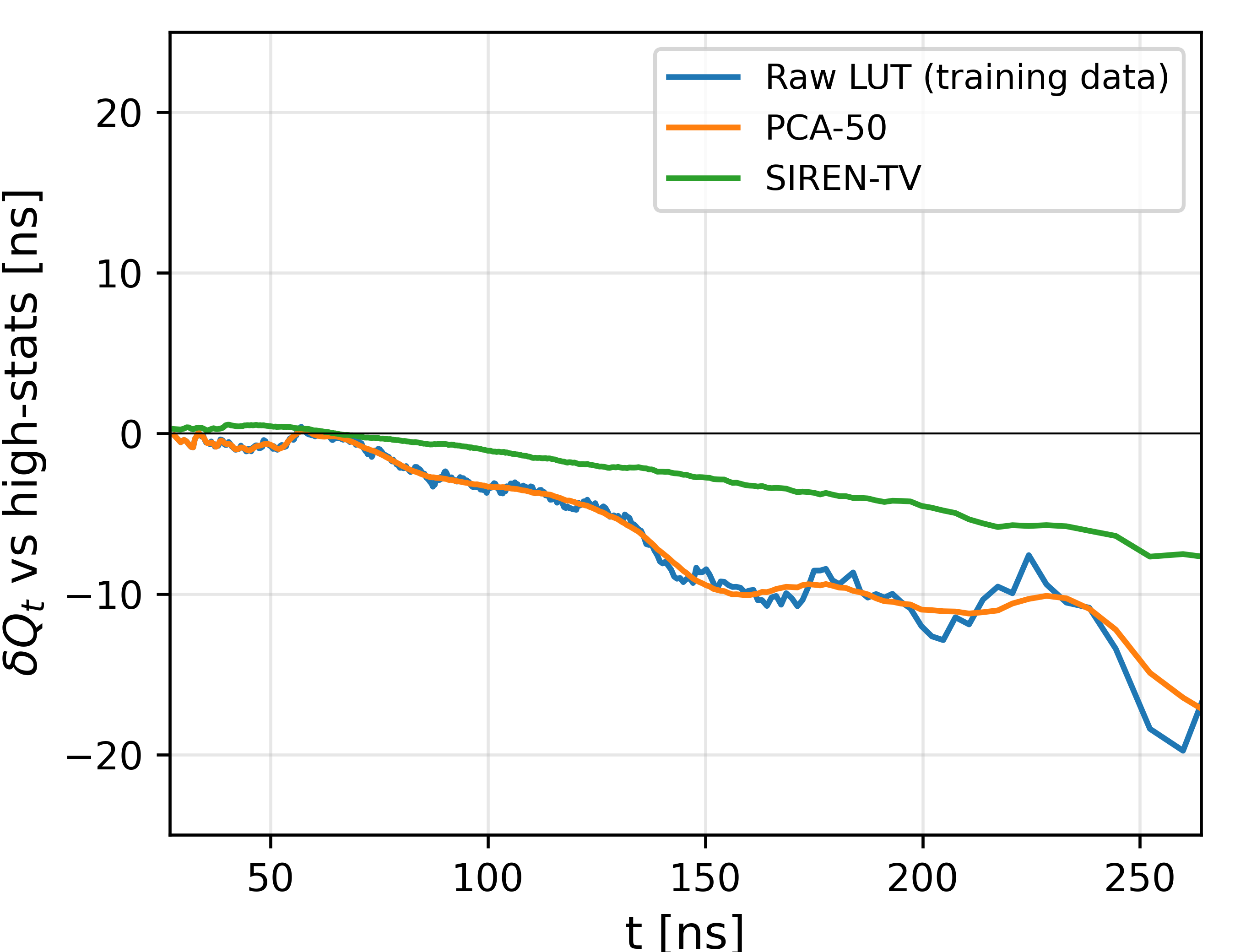}
    \caption{Predicted and target CDFs for the PMT-voxel pair with the lowest $N_\text{seen}$, compared with the high-statistics CDF.}
    \label{fig:cdf-compare-low-stats}
\end{figure}

This trend arises because the target CDF of a PMT-voxel pair with low $N_\text{seen}$ carries large statistical fluctuations. These fluctuations are not physical, since the expected PMT timing response is a smooth PDF. The PCA approach cannot distinguish physical variance from statistical fluctuation, so it reproduces both, which yields a smaller KS distance~\cite{Massey01031951} to the noisy target. In contrast, SIREN-TV, like MLPs in general, represents a smooth mapping between continuous domains~\cite{YuceINR}, so its output is smooth by construction. To test this, we selected the 1000 PMT-voxel pairs with the lowest $N_\text{seen}$ in the active volume and generated high-statistics CDFs for them with $1000\times$ more photons emitted per voxel. We then compared these high-statistics CDFs with the SIREN-TV prediction trained on the original low-statistics LUT. As shown in Fig.~\ref{fig:cdf-compare-low-stats}, the low-statistics CDF deviates from the high-statistics one with a large and noisy $\delta Q_t$, and the PCA decomposition does not reduce this deviation. The SIREN-TV prediction, although trained on the low-statistics LUT, agrees better with the high-statistics CDF in $\delta Q_t$.

\begin{figure}[t!]
    \centering
    \includegraphics[width=\linewidth]{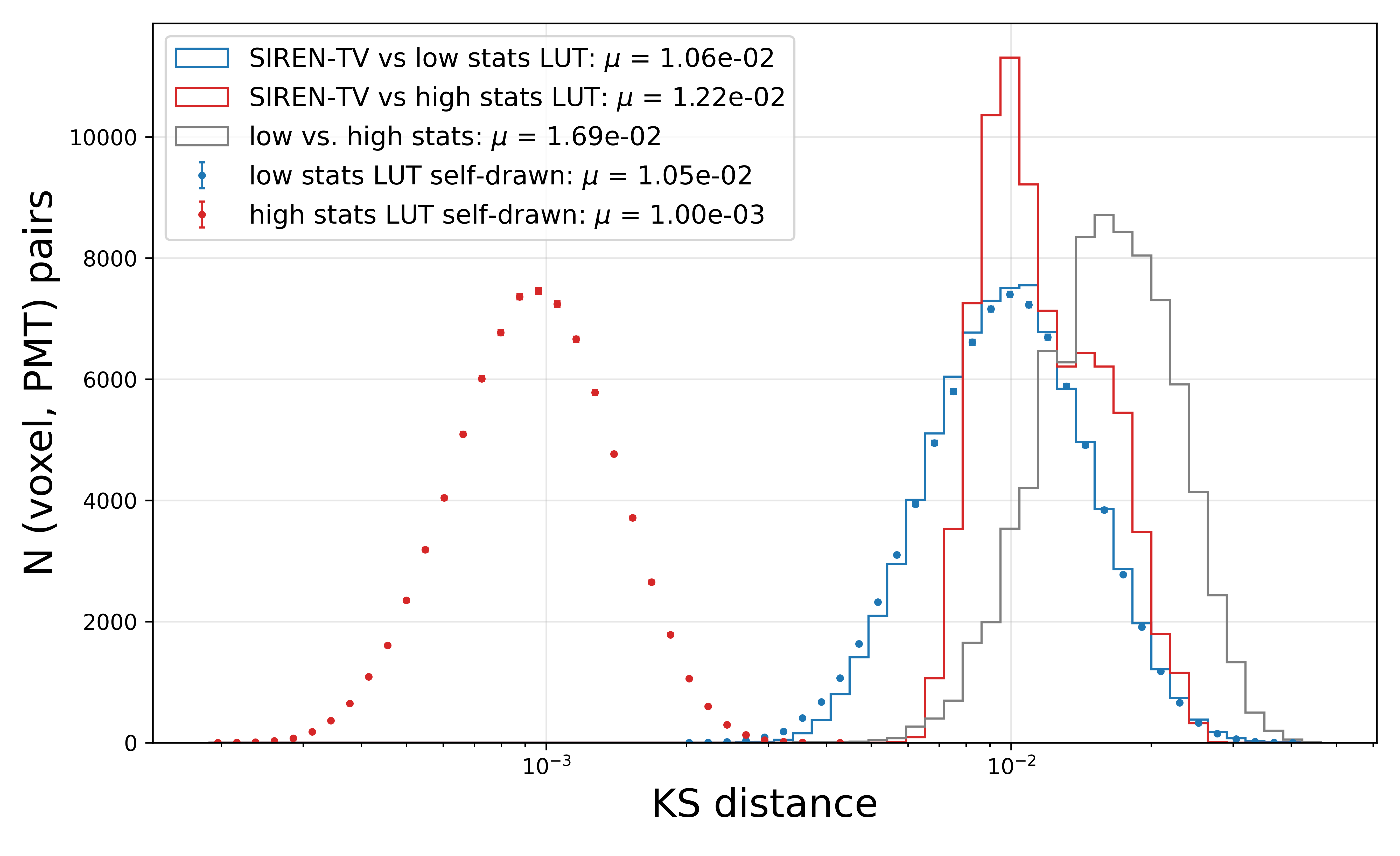}
    \caption{Distributions of KS distances for the comparisons listed in Table.~\ref{tab:KS-compare}.}
    \label{fig:KS-compare}
\end{figure}

To quantify this, we compared the following KS distance distributions:
\begin{itemize}
    \item the low-statistics LUT against the high-statistics LUT
    \item each LUT against random redraws of itself, which measures its intrinsic statistical fluctuation
    \item the SIREN-TV prediction, trained on the low-statistics LUT, against both the low- and high-statistics LUTs
\end{itemize}
For each redraw, we sample each PMT-voxel CDF four times with the expected $N_\text{seen}$ of respective LUT and compute the mean KS distance to the baseline LUT. The results are summarized in Fig.~\ref{fig:KS-compare} and Table.~\ref{tab:KS-compare}. The KS distance between SIREN-TV and the low-statistics LUT ($1.06\times10^{-2}$) matches that of the low-statistics self-redraw ($1.05\times10^{-2}$), so SIREN-TV agrees with its training data to within that data's own statistical fluctuation. Furthermore, SIREN-TV is closer to the high-statistics LUT ($1.22\times10^{-2}$) than the low-statistics LUT itself is ($1.69\times10^{-2}$). \textbf{SIREN-TV is therefore a better approximation of the underlying truth than the LUT it was trained on}.

\begin{table}[h!]
    \centering
    \begin{tabular}{lc}
    \toprule
     & $\mathbb{E}(\mathrm{KS})$ \\
    \midrule
    Low vs.\ high stats LUT & $1.69\times10^{-2}$ \\
    Low stats LUT self-redraw & $1.05\times10^{-2}$ \\
    High stats LUT self-redraw & $1.00\times10^{-3}$ \\
    \midrule
    SIREN-TV vs.\ low stats LUT & $1.06\times10^{-2}$ \\
    SIREN-TV vs.\ high stats LUT & $1.22\times10^{-2}$ \\
    \bottomrule
    \end{tabular}
    \caption{Mean KS distance for each comparison.}
    \label{tab:KS-compare}
\end{table}

\section{Position Regression by Gradients}
\label{sec:diff-ability}

To verify that the full GOOP pipeline is differentiable end to end, we displace particle tracks
from their true positions and recover those positions using only the gradient of a loss on the optical response. Since the positional resolution in $\hat{y}$--$\hat{z}$ in a LArTPC is generally as good as $\mathcal{O}(1)$\,mm, we only shift the particle tracks along the drift direction $\hat{x}$ for this check. The gradient flows from the detector-level waveforms back through the convolution with the SER kernel, the scintillation, TPB and TTS delay kernels, and the PMT visibility and timing responses, to the position of every energy deposition. We compare three photon models: the raw quantile LUT, its 50-component PCA compression (PCA-50), and SIREN-TV.

\subsection{Tracks}
\label{sec:diff-tracks}

Only
particle groups (parent and decays) whose depositions all lie on one side of the cathode are kept, within the range $150 \le |x| \le 2000$\,mm. This keeps a shift of up to $\pm100$\,mm clear of both the cathode surfaces ($x=\pm3$\,mm) and the anode ($|x| = 2160$\,mm). Particle groups at $x>0$ are mirrored to $x<0$. Particle energy depositions are voxelized on the LUT's 30\,mm pitch. Finally, the group must emit $10^3 \le N_\gamma < 10^8$ scintillation photons. We select 10000 groups passing these cuts, spaced evenly in $\log N_\gamma$ and spanning $2.4\times10^3$--$3.3\times10^7$ photons.

\subsection{Loss}
\label{sec:diff-loss}

For each track, the target waveform $\hat w$ is generated with the raw LUT at the true position, in two variants:
\begin{itemize}
  \item \emph{exact}: the noise-free expected waveform of the differentiable simulator, with the delays applied as convolution kernels;
  \item \emph{stochastic}: a single flash of the stochastic simulator, seeded per track, in which the photon counts are drawn by Eq.~\eqref{eq:stoch-ngamma}, the arrival times are sampled from the LUT, and the scintillation, TPB and TTS delays are sampled per photon before the SER convolution.
\end{itemize}

The model waveform $w(d_x)$ is the output of the differentiable simulator driven by the photon model under test, with every voxel of the track shifted rigidly by $d_x$ along $\hat{x}$. Both waveforms are in absolute time from the interaction, and the model waveform is evaluated on the target's readout window of $N_t$ ticks of 1\,ns, so the loss is sensitive both to how much light each PMT receives and when it arrives. We useda simple loss by the per-tick mean squared error (MSE) over all channels and ticks,
\begin{equation}
  L(d_x) = \frac{1}{N_\mathrm{det} N_t} \sum_{c=1}^{N_\mathrm{det}} \sum_{t=1}^{N_t}
  \left[ w_{c,t}(d_x) - \hat w_{c,t} \right]^2 ,
  \label{eq:diff-loss}
\end{equation}
where $N_\mathrm{det} = 162$ (81 PMTs on each side of the cathode). Eq.~\eqref{eq:diff-loss} is the loss of the loss-scan closure test of Sec.~\ref{app:close-test}, where the response is the SER alone and the waveform is a few $\mu$s long.

With the full delay chain, the slow scintillation component and the $6\,\mu$s SER stretch the readout window to up to $\sim$20\,$\mu$s, and more than 99\% of the ticks lie in the tail. Eq.~\eqref{eq:diff-loss} is then dominated by the tail. For the regression we therefore average both target and shifted waveforms over $K$ logarithmically spaced time bins before taking the difference,
\begin{align}
  \bar w_{c,k} & = \frac{1}{e_k - e_{k-1}} \sum_{t=e_{k-1}+1}^{e_k} w_{c,t}, \\
  L_{\log}(d_x) & = \frac{1}{N_\mathrm{det} K} \sum_{c=1}^{N_\mathrm{det}} \sum_{k=1}^{K}
  \left[ \bar w_{c,k}(d_x) - \bar{\hat w}_{c,k} \right]^2 ,
  \label{eq:diff-loss-log}
\end{align}
where $e_0 = 0$ and $e_1 < \dots < e_K = N_t$ are 256 log-spaced values between 1 and $N_t$, rounded to whole ticks with duplicates merged. This leaves $K \approx 170$--200 bins. The first 30$\sim$40\,ns, which hold the prompt light and the TTS and TPB structure, keep their 1\,ns resolution. The bins then widen geometrically, to several hundred ns at the end of the window, and averaging over them suppresses the single-photoelectron fluctuations of the tail.

\subsection{Optimizer}
\label{sec:diff-adam}

We minimize Eq.~\eqref{eq:diff-loss-log} with Adam~\cite{kingma2014adam} on $d_x$ for 250 steps. The learning rate starts at 10\,mm and follows a cosine decay to $10^{-2}$\,mm. After every step, $d_x$ is clamped to $\pm100$\,mm. Each track starts from a random shift $d_{x,0}$ drawn uniformly in $[-99, 99]$\,mm, giving a mean starting distance $\langle|d_{x,0}|\rangle = 49.8$\,mm. The same start is used for all three photon models and both targets.

Adam does not use the loss value to choose its step; it moves on running moments of the gradient alone. Recovering the true position therefore shows that the gradient itself carries the position information. The performance metric is the final distance $|d_x|$ to the true position.

\begin{figure}[h!]
    \centering
    \includegraphics[clip, trim=0cm 0cm 0cm 0cm, width=0.9\linewidth]{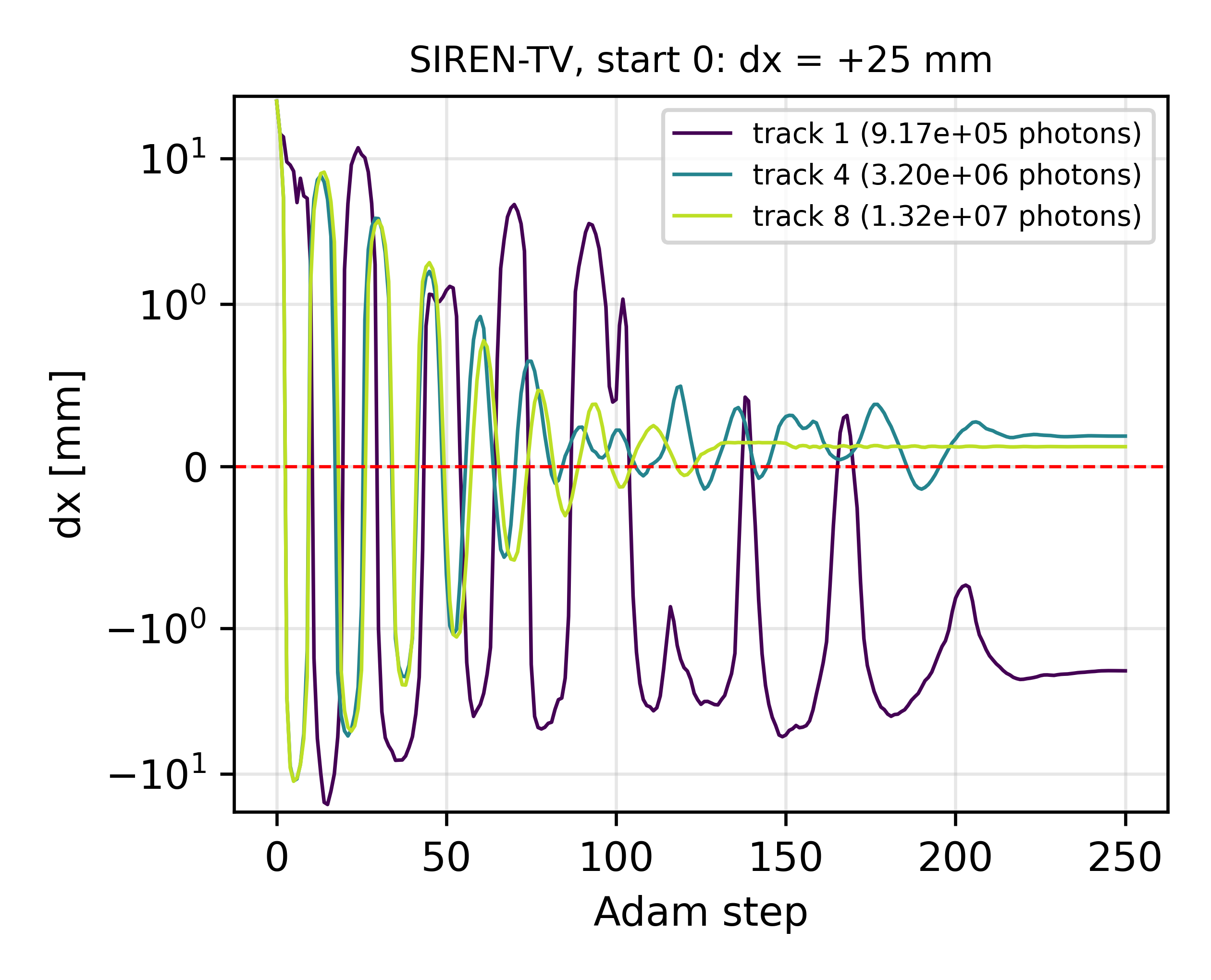}
    \caption{Adam regression with SIREN-TV against the exact target, for three tracks with $9.2\times10^5$, $3.2\times10^6$ and $1.3\times10^7$ emitted photons. The $x$-axis shows the Adam step and the $y$-axis the shift $d_x$ from the true position.}
    \label{fig:track-pos-regress-exact}
\end{figure}

Fig.~\ref{fig:track-pos-regress-exact} shows the regression with the SIREN-TV photon model against the exact target, as a function of Adam steps, for three tracks with $9.2\times10^5$, $3.2\times10^6$ and $1.3\times10^7$ emitted photons. Against the exact target, the raw LUT and PCA-50 converged to the true position to within $0.03$\,mm on average. SIREN-TV converges to a nearby minimum, with a median offset of 0.15$\sim$0.5\,mm depending on $N_\gamma$, which we attribute to the residual error of its quantile prediction $Q_t$. The stochastic target is the realistic case, and there the three photon models perform comparably.

\subsection{Dependence on photon statistics}
\label{sec:diff-nphoton}

\begin{figure*}
    \centering
    \includegraphics[clip, trim=0 0 0 0cm, width=0.9\textwidth]{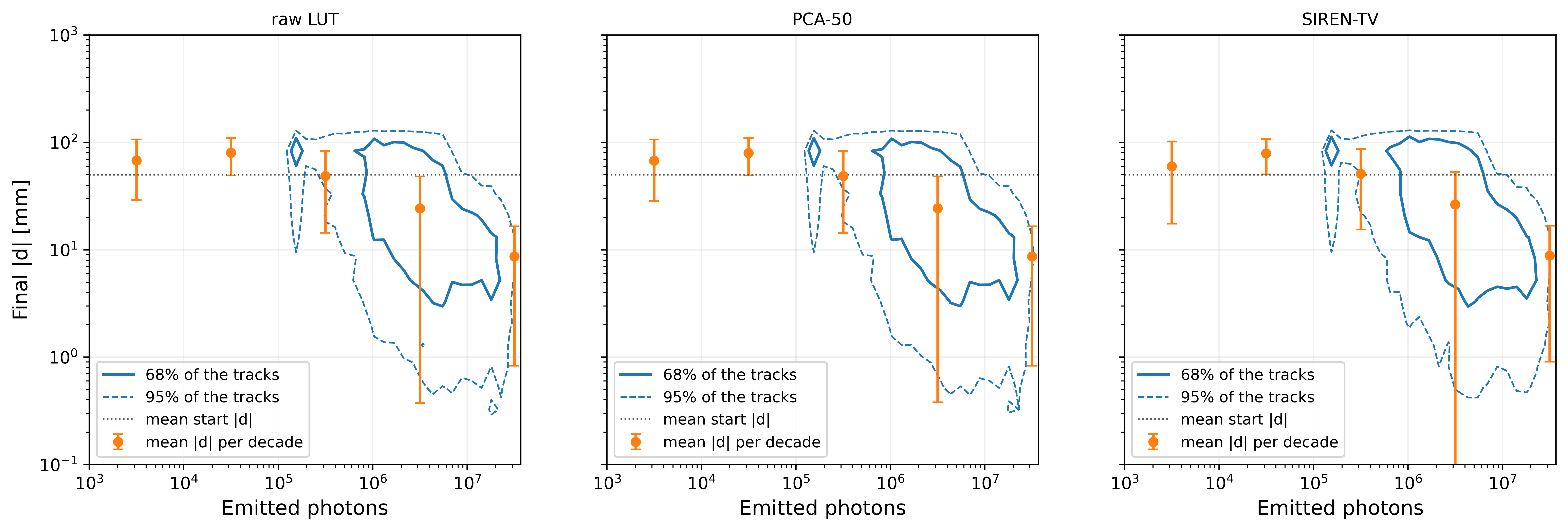}
    \caption{Final distance $|d_x|$ to the true position after 250 \textit{Adam} steps on Eq.~\eqref{eq:diff-loss-log}, against the number of emitted photons per track, for 10000 particle tracks fitted to the stochastic target, with each photon model. Solid and dashed contours enclose 68\% and 95\% of the tracks; points with error bars are the mean and standard deviation per decade of $N_\gamma$. The dotted line is the mean starting distance (49.8\,mm).}
    \label{fig:regress-perf-vs-nphoton}
\end{figure*}

The regression performance depends strongly on the photon statistics. To quantify this, we repeat the regression on all 10000 tracks of Sec.~\ref{sec:diff-tracks}, against both targets and with all three photon models. Fig.~\ref{fig:regress-perf-vs-nphoton} shows the final distance $|d_x|$ against the number of emitted photons $N_\gamma$ for the stochastic target, and Tables~\ref{tab:regress-perf-vs-nphoton} and~\ref{tab:regress-perf-vs-nphoton-exact} list its mean and standard deviation per decade of $N_\gamma$ for the stochastic and exact targets.

Against the stochastic target, tracks with $N_\gamma < 10^5$ are not recovered. Their mean final distance is at or above the mean starting distance, and 25--60\% of them end on the $\pm100$\,mm clamp. In $[10^5, 10^6)$ the mean barely improves on the start (48.6\,mm, median 41\,mm). The recovery becomes clear above $10^6$ photons: the mean final distance is 24\,mm (median 16\,mm) in $[10^6, 10^7)$ and 8.7\,mm (median 6.5\,mm) for the 1703 tracks with $N_\gamma \ge 10^7$, none of which end on the clamp. The three photon models agree to within 3\,mm in every decade of $N_\gamma\geq10^4$. Against the exact target, the raw LUT and PCA-50 recover the truth in every decade except for two of the 32 tracks in $[10^4, 10^5)$, where all three models stop on the clamp. 

\begin{table}
    \centering
    \caption{Final distance $|d_x|$ [mm] to the true position after 250 Adam steps against the \textbf{stochastic} target: mean $\pm$ standard deviation per decade of emitted photons $N_\gamma$, for the 10000 tracks of Fig.~\ref{fig:regress-perf-vs-nphoton}. The mean starting distance is 49.8\,mm.}
    \label{tab:regress-perf-vs-nphoton}
    \begin{tabular}{l r r r r}
        \toprule
        $N_\gamma$ & tracks & raw LUT & PCA-50 & SIREN-TV \\
        \midrule
        $[10^3, 10^4)$ & 4    & $67.8 \pm 38.8$ & $67.6 \pm 39.1$ & $59.7 \pm 42.2$ \\
        $[10^4, 10^5)$ & 32   & $79.8 \pm 30.6$ & $79.8 \pm 30.6$ & $79.0 \pm 28.6$ \\
        $[10^5, 10^6)$ & 1341 & $48.6 \pm 34.2$ & $48.5 \pm 34.2$ & $51.0 \pm 35.5$ \\
        $[10^6, 10^7)$ & 6920 & $24.3 \pm 23.9$ & $24.3 \pm 23.9$ & $26.4 \pm 26.4$ \\
        $[10^7, 10^8)$ & 1703 & $8.7 \pm 7.8$   & $8.7 \pm 7.8$   & $8.8 \pm 7.9$  \\
        \bottomrule
    \end{tabular}
\end{table}

\begin{table}
    \centering
    \caption{Same as Table~\ref{tab:regress-perf-vs-nphoton}, against the \textbf{exact} target.}
    \label{tab:regress-perf-vs-nphoton-exact}
    \begin{tabular}{l r r r r}
        \toprule
        $N_\gamma$ & tracks & raw LUT & PCA-50 & SIREN-TV \\
        \midrule
        $[10^3, 10^4)$ & 4    & $0.000 \pm 0.000$ & $0.013 \pm 0.006$ & $1.09 \pm 1.25$ \\
        $[10^4, 10^5)$ & 32   & $6.25 \pm 24.2$   & $6.26 \pm 24.2$   & $7.77 \pm 23.9$ \\
        $[10^5, 10^6)$ & 1341 & $0.000 \pm 0.001$ & $0.015 \pm 0.014$ & $1.08 \pm 4.82$ \\
        $[10^6, 10^7)$ & 6920 & $0.015 \pm 1.20$  & $0.025 \pm 1.20$  & $0.85 \pm 4.71$ \\
        $[10^7, 10^8)$ & 1703 & $0.000 \pm 0.001$ & $0.003 \pm 0.003$ & $0.19 \pm 0.19$ \\
        \bottomrule
    \end{tabular}
\end{table}

\section{Discussion}
\label{sec:discussion}

\subsection{From single-track regression to flash matching}
The regression in Sec.~\ref{sec:diff-ability} fits \textbf{ONE} isolated particle group with a rigid 1D shift in the drift direction, equivalently the interaction time $T_0$. Another block needed for a realistic application is to associate the individual interactions with their optical responses, or so-called the flash-matching problem. In the DUNE ND, with $\mathcal{O}(50)$ interactions per spill, it becomes a joint fit of $N$ track hypotheses to the summed waveforms, where the assignment of light to interactions is itself unknown. The first version of this work is presented in~\cite{Young:2024aps}. Two features of the present simulator are directly useful here. First, each photon retains the label of its originating step (Sec.~\ref{sec:waveform}), so the predicted waveform decomposes exactly into per-interaction contributions. Second, the gradient of Eq.~(\ref{eq:diff-loss}) with respect to every $T_0$ ($x$ shift) is available, so all hypotheses can be fitted simultaneously rather than by scanning.

\subsection{Further developments}
This SIREN-TV is differentiable with respect to the emission position but not with respect to the optical parameters of the detector \textbf{yet}. Fine-tuning to a detector change, as motivated in Sec.~\ref{sec:intro}, requires either retraining on a regenerated LUT, which the GPU port makes cheaper, or a surrogate conditioned on the optical parameters. This is not the main scope of this work, but we identify it as a critical direction and worth investigating with the current work as a baseline.

We have started the initial efforts to improve \textit{Chroma} for LUT generation, by porting the photon propagation in \textit{Chroma} to \textit{Triton}~\cite{tillet2019triton} for more efficient GPU utilization. We compared the computing performance of the current \textit{Chroma} used for this work and the new \textit{Tri-Chroma} by simulating different $N_\gamma$ emissions at 3 voxels at $x=-2145,-1095,-15$ mm with $y=z=-15$ mm, since the photon propagation is subject to detector geometry, i.e. more reflections around PMT surfaces and the wire mesh plane, Rayleigh scattering over longer paths. The comparisons are also made on different GPUs. Results shown in Table.~\ref{tab:chroma-upgrade} reveal the boost achieved, especially for larger $N_\gamma$, by \textit{Tri-Chroma} in computing for LUT generation, which helps to have more frequent upgrading cycles in real experiments. For $N_\gamma\geq10^7$, \textit{Tri-Chroma} takes $\sim5\times$ less time than the current \textit{Chroma} on an NVIDIA A100 40-GB and $2\sim3\times$ less on an NVIDIA GeForce RTX 2080 Ti~\cite{nvidia_turing}, with much reduced run-by-run variance. 
\begin{table*}[t]
\centering
\begin{tabular}{l|l| ccc ccc}
\toprule
 & & \multicolumn{3}{c}{current \textit{Chroma}} & \multicolumn{3}{c}{\textit{Tri-Chroma}} \\
\cmidrule(lr){3-5} \cmidrule(lr){6-8}
$N_\gamma$ & Unit & (near PMT) & (middle) & (cathode) & (near PMT) & (middle) & (cathode) \\
 & $x$ [mm] & $-2145$ & $-1095$ & $-15$ & $-2145$ & $-1095$ & $-15$ \\
\midrule
\multicolumn{8}{c}{NVIDIA A100 40~GB} \\
\midrule
$10^4$ & $10^{-1}$~s & $5.26 \pm 0.14$ & $5.42 \pm 0.36$ & $4.80 \pm 0.14$ & $4.33 \pm 0.13$ & $4.35 \pm 0.33$ & $3.93 \pm 0.34$ \\
$10^5$ & 1~s & $1.21 \pm 0.02$ & $1.21 \pm 0.03$ & $5.67 \pm 7.92$ & $0.73 \pm 0.03$ & $0.77 \pm 0.04$ & $0.72 \pm 0.12$ \\
$10^6$ & 1~s & $6.38 \pm 0.10$ & $19.10 \pm 14.40$ & $8.60 \pm 5.20$ & $3.35 \pm 0.03$ & $3.21 \pm 0.04$ & $2.52 \pm 0.06$ \\
$10^7$ & 10~s & $11.57 \pm 1.48$ & $11.88 \pm 2.84$ & $13.61 \pm 1.18$ & $2.93 \pm 0.01$ & $2.77 \pm 0.01$ & $2.09 \pm 0.00$ \\
$3\times10^7$ & 10~s & $40.90 \pm 5.35$ & $43.87 \pm 1.34$ & $33.39 \pm 8.02$ & $8.70 \pm 0.01$ & $8.21 \pm 0.00$ & $6.17 \pm 0.01$ \\
$10^8$ & 10~s & $117.07\pm4.25$ & $146.02\pm10.88$ & $104.60\pm2.90$ & $28.86 \pm 0.02$ & $27.25 \pm 0.02$ & $20.43 \pm 0.02$ \\
\midrule
\multicolumn{8}{c}{NVIDIA GeForce RTX 2080 Ti} \\
\midrule
$10^4$ & $10^{-1}$~s & $3.57 \pm 0.21$ & $3.55 \pm 0.11$ & $3.11 \pm 0.12$ & $3.52 \pm 0.29$ & $3.58 \pm 0.26$ & $3.15 \pm 0.18$ \\
$10^5$ & 1~s & $2.29 \pm 0.03$ & $2.34 \pm 0.01$ & $1.91 \pm 0.02$ & $1.33 \pm 0.01$ & $1.34 \pm 0.03$ & $1.02 \pm 0.00$ \\
$10^6$ & 1~s & $26.90 \pm 6.50$ & $40.60 \pm 11.00$ & $30.90 \pm 12.40$ & $12.00 \pm 0.05$ & $11.49 \pm 0.03$ & $8.67 \pm 0.03$ \\
$10^7$ & 10~s & $26.17 \pm 2.46$ & $28.00 \pm 1.47$ & $21.28 \pm 2.90$ & $11.84 \pm 0.00$ & $11.27 \pm 0.00$ & $8.44 \pm 0.00$ \\
$3\times10^7$ & 10~s & $79.14\pm2.78$ & $83.23\pm3.89$ & $61.30\pm5.54$ & $35.46 \pm 0.01$ & $33.75 \pm 0.01$ & $25.27 \pm 0.00$ \\
\bottomrule
\end{tabular}
\caption{Photon simulation time for $N_\gamma$ photons emitted in a single voxel, with the current \textit{Chroma} and \textit{Tri-Chroma} backends on an NVIDIA A100 40~GB and an NVIDIA GeForce RTX 2080 Ti GPU. Each entry is the mean and standard deviation over three repeated runs, in the unit given for its row. Columns are the voxel $x$ coordinate in mm. An uncertainty of $\pm 0.00$ denotes a run-to-run spread below $0.005$ in that unit. The $N_\gamma=10^8$ case does not fit in RTX 2080 Ti due to its lower memory.}
\label{tab:chroma-upgrade}
\end{table*}

The GPU memory usage of the two \textit{Chroma} backends is summarized in Table~\ref{tab:chroma-mem-use}.
\begin{table}[t]
\centering
\begin{tabular}{l cc cc}
\toprule
 & \multicolumn{2}{c}{NVIDIA A100 40~GB} & \multicolumn{2}{c}{RTX 2080 Ti} \\
\cmidrule(lr){2-3} \cmidrule(lr){4-5}
$N_\gamma$ & current & \textit{Tri-} & current & \textit{Tri-} \\
 & \textit{Chroma} & \textit{Chroma} & \textit{Chroma} & \textit{Chroma} \\
\midrule
$10^4$       & 3.0 & 2.5  & 1.7 & 2.1 \\
$10^5$       & 3.0 & 2.5  & 1.7 & 2.2 \\
$10^6$       & 3.1 & 2.7  & 1.8 & 2.4 \\
$10^7$       & 4.1 & 4.5  & 2.8 & 4.2 \\
$3\times10^7$ & 6.2 & 8.7  & 4.9  & 8.4 \\
$10^8$       & 13.8 & 26.3 & --  & --  \\
\bottomrule
\end{tabular}
\caption{Peak GPU memory (GB) for $N_\gamma$ photons emitted in a single voxel, with the current \textit{Chroma} and \textit{Tri-Chroma} backends on an NVIDIA A100 40~GB and an NVIDIA GeForce RTX 2080 Ti. Dashes indicate runs require more memory than available.}
\label{tab:chroma-mem-use}
\end{table}

Above $N_\gamma \sim 10^7$ the device memory of both \textit{Chroma} grows with $N_\gamma$: all of a voxel's photons are propagated in a single batch, and each photon's state stays resident on the GPU until the photon terminates. At $N_\gamma = 3\times10^7$ \textit{Tri-Chroma} peaks at 8.7~GB on the A100, versus 6.2~GB for the current \textit{Chroma}, although it is $\sim5\times$ faster. The $N_\gamma = 10^8$ case, which requires 26~GB with \textit{Tri-Chroma}, was run only on the A100. The memory limit applies to the $N_\gamma$ per batch, not to the total photon count: splitting a voxel's photons into batches that would fit on the RTX 2080 Ti will still work.

On the other hand, we document the end-to-end computing performance of GOOP, with 3 photon sampler modes:
\begin{enumerate}
    \item \textit{Tri-Chroma}: running individual photon propagation simulation on-the-fly;
    \item LUT (PCA): sampling from the generated LUT compressed with PCA;
    \item SIREN-TV: sampling from the SIREN-TV-generated PMT responses
\end{enumerate}
For the LUT and SIREN-TV samplers both \textit{exact} and \textit{stochastic} modes, described in Sec.~\ref{sec:diff-ability}, are tested. For the \textit{Tri-Chroma} sampler, only \textit{stochastic} mode is available by definition. The comparison results are shown in Table.~\ref{tab:goop-e2e-scans}. One-time setup time not included in the table are: LUT 22$\sim$43~s for 25.7~GB table loaded to the GPU, SIREN-TV 6~s, Tri-Chroma 157~s.

\begin{table*}[t]
\centering
\begin{tabular}{llll ccc c}
\toprule
 & & & & \multicolumn{3}{c}{time} & peak memory \\
\cmidrule(lr){5-7}
sampler & stage & mode & Unit & $x=-2145$~mm & $x=-1095$~mm & $x=-15$~mm & [GB] \\
\midrule
LUT (PCA)  & sampler    & stochastic    & 1~ms      & $2.95 \pm 0.16$ & $3.37 \pm 0.77$ & $3.44 \pm 0.92$ & 25.70 \\
           & sampler    & exact & 1~ms      & $2.66 \pm 0.50$ & $2.56 \pm 0.43$ & $2.56 \pm 0.38$ & 25.70 \\
           & end-to-end & stochastic    & $10^2$~ms & $5.08 \pm 2.48$ & $5.76 \pm 2.96$ & $6.51 \pm 2.41$ & 29.61 \\
           & end-to-end & exact & 1~ms      & $7.62 \pm 0.46$ & $7.55 \pm 0.44$ & $7.60 \pm 0.31$ & 29.61 \\
\midrule
SIREN-TV   & sampler    & stochastic    & 1~ms      & $3.85 \pm 0.29$ & $3.93 \pm 0.60$ & $3.90 \pm 0.63$ & 0.57 \\
           & sampler    & exact & 1~ms      & $3.25 \pm 0.38$ & $4.24 \pm 2.04$ & $3.21 \pm 0.33$ & 0.57 \\
           & end-to-end & stochastic    & $10^2$~ms & $5.40 \pm 1.69$ & $4.43 \pm 2.15$ & $4.60 \pm 3.65$ & 4.55 \\
           & end-to-end & exact & 1~ms      & $8.55 \pm 0.67$ & $8.40 \pm 0.43$ & $8.33 \pm 0.43$ & 4.55 \\
\midrule
\textit{Tri-Chroma} & sampler    & stochastic & 1~s & $10.76 \pm 0.01$ & $10.26 \pm 0.01$ & $8.58 \pm 0.03$ & 3.59 \\
                    & end-to-end & stochastic & 1~s & $11.33 \pm 0.43$ & $10.85 \pm 0.09$ & $8.91 \pm 0.27$ & 5.53 \\
\bottomrule
\end{tabular}
\caption{Wall time, detected photoelectrons and peak GPU memory of the GOOP TOF samplers for $N_\gamma = 3\times10^{7}$ photons emitted at the center of voxels, at $x = -2145$, $-1095$, and $-15$~mm, with $y = z = -15$~mm, on an NVIDIA A100 (40~GB). Times are measured by three repeats. Peak memory is the per-process maximum over the three voxels, including the CUDA context and the allocator cache.}
\label{tab:goop-e2e-scans}
\end{table*}

Table~\ref{tab:chroma-mem-use} summarizes the computational cost of the three photon models in GOOP. Sampling the PMT response from the PCA-compressed LUT or from SIREN-TV takes $2\sim4$~ms per voxel, compared with $8\sim11$~s for full photon tracking with \textit{Tri-Chroma}, a reduction of three orders of magnitudes. The two surrogates sample at a similar speed, but SIREN-TV requires 0.57~GB of GPU memory against 25.7~GB for the PCA LUT. This frees GPU memory for the rest of the pipeline and makes SIREN-TV usable on GPUs that cannot hold the LUT. In the exact mode, the full end-to-end pipeline adds only $\sim$5~ms to the sampling time. The stochastic end-to-end mode takes $0.4\sim0.7$~s with a large run-to-run spread, which we attribute to the variable number of sampled photons and the resulting dynamic timing range. It nonetheless remains $10\sim20$ times faster than end-to-end simulation with \textit{Tri-Chroma}.

\section{Conclusion}
\label{sec:conclusion}

We have presented GOOP, a differentiable optical simulator for LArTPC detectors. The simulation runs from Geant4 energy depositions to the final detector-level optical readout waveforms, including delayed scintillation emission, the TPB wavelength shifter, PMT response and timing smearing, and the electronics response (SER), and is differentiable end to end.

We compared three models of the PMT response: a LUT generated with \textit{Chroma}, a PCA-compressed library derived from it, and the SIREN-TV surrogate trained on it. Both compressions reproduce the visibility, the first arrival time, and the rising edge of the timing response within the 1~ns resolution of the readout. SIREN-TV is the most compact of the three, requiring 0.57~GB of GPU memory against 25.7~GB for the PCA library, at a comparable sampling time of $\sim3$~ms. The dominant limitation on accuracy is the finite statistics of the LUT itself, since sampling photons from noisy timing PDFs degrades the position regression. SIREN-TV partially mitigates this: because its output is smooth by construction, it approximates the high-statistics truth better than the LUT it was trained on. With gradients flowing through the full pipeline, displaced particle tracks are recovered to $\sim9$~mm for $N_\gamma \geq 10^7$, with comparable performance across the three photon models.

Overcoming the statistical limit of the LUT requires faster high-statistics generation. To this end, we have ported the photon propagation in \textit{Chroma} to \textit{Triton}. The resulting \textit{Tri-Chroma} is $4\sim7$ times faster than the current \textit{Chroma} on an NVIDIA A100 GPU for $N_\gamma \geq 10^7$, with a run-to-run spread below 1\%. This makes high-statistics LUT generation, and thus more accurate surrogate training, practical.

\begin{acknowledgments}
This work was supported by the Center for Data-Driven Discovery, Kavli IPMU (WPI), JSPS KAKENHI Grant Number JP24K23938, and the U.S.-Japan Science and Technology Cooperation Program under Contract DE-AC02-76SF00515. This research used resources of the National Energy Research Scientific Computing Center (NERSC), a Department of Energy User Facility, using NERSC award HEP-ERCAP0036931, and of the SLAC Shared Science Data Facility (S3DF).
\end{acknowledgments}

\section*{Code availability}
The GOOP simulator and the SIREN-TV surrogate are publicly available at \url{https://github.com/CIDeR-ML/goop} and \url{https://github.com/CIDeR-ML/sirentv}, respectively.

\newpage
\bibliography{apssamp}

@misc{sitzmann2020,
      title={Implicit Neural Representations with Periodic Activation Functions}, 
      author={Vincent Sitzmann and Julien N. P. Martel and Alexander W. Bergman and David B. Lindell and Gordon Wetzstein},
      year={2020},
      eprint={2006.09661},
      archivePrefix={arXiv},
      primaryClass={cs.CV},
      url={https://arxiv.org/abs/2006.09661}, 
}

@misc{lei2022,
      title={Implicit Neural Representation as a Differentiable Surrogate for Photon Propagation in a Monolithic Neutrino Detector}, 
      author={Minjie Lei and Ka Vang Tsang and Sean Gasiorowski and Chuan Li and Youssef Nashed and Gianluca Petrillo and Olivia Piazza and Daniel Ratner and Kazuhiro Terao},
      year={2022},
      eprint={2211.01505},
      archivePrefix={arXiv},
      primaryClass={physics.ins-det},
      url={https://arxiv.org/abs/2211.01505}, 
}

@article{Rubbia_2011,
   title={Underground operation of the ICARUS T600 LAr-TPC: first results},
   volume={6},
   ISSN={1748-0221},
   url={http://dx.doi.org/10.1088/1748-0221/6/07/P07011},
   DOI={10.1088/1748-0221/6/07/p07011},
   number={07},
   journal={Journal of Instrumentation},
   publisher={IOP Publishing},
   author={Rubbia, C. and others},
   collaboration={ICARUS},
   year= 2011,
   month=July,
   pages={P07011}
}

@article{opticks,
	author = {{Blyth, Simon C.}},
	title = {Opticks: GPU Optical Photon Simulation via NVIDIA OptiX},
	DOI= "10.1051/epjconf/202429511014",
	url= "https://doi.org/10.1051/epjconf/202429511014",
	journal = {EPJ Web of Conf.},
	year = 2024,
	volume = 295,
	pages = "11014",
}

@article{KAPTANOGLU201869,
	Author = {Tanner Kaptanoglu},
	Journal = {Nuclear Instruments and Methods in Physics Research Section A: Accelerators, Spectrometers, Detectors and Associated Equipment},
	Pages = {69-77},
	Title = {Characterization of the Hamamatsu 8'' R5912-MOD Photomultiplier tube},
	Volume = {889},
	Year = {2018}
    }

@article{PhysRevD.103.043001,
  title = {Properties of liquid argon scintillation light emission},
  author = {Segreto, Ettore},
  journal = {Phys. Rev. D},
  volume = {103},
  issue = {4},
  pages = {043001},
  numpages = {12},
  year = {2021},
  month = {Feb},
  publisher = {American Physical Society},
  doi = {10.1103/PhysRevD.103.043001},
  url = {https://link.aps.org/doi/10.1103/PhysRevD.103.043001}
}

@article{C.S.Chiu_2012,
doi = {10.1088/1748-0221/7/07/P07007},
url = {https://doi.org/10.1088/1748-0221/7/07/P07007},
year = {2012},
month = {jul},
publisher = {},
volume = {7},
number = {07},
pages = {P07007},
author = {C S Chiu and C Ignarra and L Bugel and H Chen and J M Conrad and B J P Jones and T Katori and I Moult},
title = {Environmental effects on TPB wavelength-shifting coatings},
journal = {Journal of Instrumentation}
}

@manual{NVIDIACUFFT,
  title        = {cuFFT: NVIDIA CUDA Fast Fourier Transform Library},
  organization = {NVIDIA Corporation},
  year         = {2026},
  url          = {https://docs.nvidia.com/cuda/cufft/index.html}
}

@article{SBND_2024,
   title={Scintillation light in SBND: simulation, reconstruction, and expected performance of the photon detection system},
   volume={84},
   ISSN={1434-6052},
   url={http://dx.doi.org/10.1140/epjc/s10052-024-13306-3},
   DOI={10.1140/epjc/s10052-024-13306-3},
   number={10},
   journal={The European Physical Journal C},
   publisher={Springer Science and Business Media LLC},
   author={ Abratenko, P. and others},
   collaboration={SBND},
   year={2024},
   month=Oct }

@misc{sbnd2026-report,
      title={Short-Baseline Near Detector (SBND): Design and Initial Performance}, 
      author={SBND Collaboration and P. Abratenko and others},
      year={2026},
      eprint={2610.11782},
      archivePrefix={arXiv},
      primaryClass={hep-ex},
      url={https://arxiv.org/abs/2610.11782}, 
}

@INPROCEEDINGS{YuceINR,
  author={Yüce, Gizem and Ortiz-Jiménez, Guillermo and Besbinar, Beril and Frossard, Pascal},
  booktitle={2022 IEEE/CVF Conference on Computer Vision and Pattern Recognition (CVPR)}, 
  title={A Structured Dictionary Perspective on Implicit Neural Representations}, 
  year={2022},
  volume={},
  number={},
  pages={19206-19216},
  doi={10.1109/CVPR52688.2022.01863}}

@article{Massey01031951,
	author = {{F.J.Massey Jr.}},
	journal = {Journal of the American Statistical Association},
	number = {253},
	pages = {68--78},
	title = {The Kolmogorov-Smirnov Test for Goodness of Fit},
	volume = {46},
	year = 1951
}

@techreport{DUNE,
    author = "Abi, Babak and others",
    collaboration = "DUNE",
    title = "{Deep Underground Neutrino Experiment (DUNE), Far Detector Technical Design Report, Volume II: DUNE Physics}",
    institution = "Fermilab",
    eprint = "2002.03005",
    archivePrefix = "arXiv",
    primaryClass = "hep-ex",
    reportNumber = "FERMILAB-PUB-20-025-ND, FERMILAB-DESIGN-2020-02",
    doi = "10.2172/1599307",
    month = "2",
    year = "2020"
}

@article{DUNE-ND,
    author = "Abed Abud, A. and others",
    collaboration = "DUNE",
    title = "{Deep Underground Neutrino Experiment (DUNE) Near Detector Conceptual Design Report}",
    eprint = "2103.13910",
    archivePrefix = "arXiv",
    primaryClass = "physics.ins-det",
    reportNumber = "FERMILAB-PUB-21-067-E-LBNF-PPD-SCD-T",
    doi = "10.3390/instruments5040031",
    journal = "Instruments",
    volume = "5",
    number = "4",
    pages = "31",
    year = "2021"
}

@misc{LUCiD,
    author = "Alterkait, Omar and Jes{\'u}s-Valls, C{\'e}sar and Matsumoto, Ryo and de Perio, Patrick and Terao, Kazuhiro",
    title = "{End-to-end Differentiable Calibration and Reconstruction for Optical Particle Detectors}",
    eprint = "2602.24129",
    archivePrefix = "arXiv",
    primaryClass = "hep-ex",
    month = "2",
    year = "2026"
}

@article{LADS,
    author = "Gasiorowski, Sean and Chen, Yifan and Nashed, Youssef and Granger, Pierre and Mironov, Camelia and Tsang, Ka Vang and Ratner, Daniel and Terao, Kazuhiro",
    title = "{Differentiable simulation of a liquid argon time projection chamber}",
    eprint = "2309.04639",
    archivePrefix = "arXiv",
    primaryClass = "physics.ins-det",
    doi = "10.1088/2632-2153/ad2cf0",
    journal = "Mach. Learn. Sci. Tech.",
    volume = "5",
    number = "2",
    pages = "025012",
    year = "2024"
}

@article{LArTPC-calib,
    author = "Adams, C. and others",
    collaboration = "MicroBooNE",
    title = "{Calibration of the charge and energy loss per unit length of the MicroBooNE liquid argon time projection chamber using muons and protons}",
    eprint = "1907.11736",
    archivePrefix = "arXiv",
    primaryClass = "physics.ins-det",
    reportNumber = "FERMILAB-PUB-19-357-ND",
    doi = "10.1088/1748-0221/15/03/P03022",
    journal = "JINST",
    volume = "15",
    number = "03",
    pages = "P03022",
    year = "2020"
}

@article{Walkowiak,
    author = "Walkowiak, W.",
    title = "{Drift velocity of free electrons in liquid argon}",
    doi = "10.1016/S0168-9002(99)01301-7",
    journal = "Nucl. Instrum. Meth. A",
    volume = "449",
    pages = "288--294",
    year = "2000"
}

@article{LAr-yield,
    author = "Doke, Tadayoshi and Hitachi, Akira and Kikuchi, Jun and Masuda, Kimiaki and Okada, Hiroyuki and Shibamura, Eido",
    title = "{Absolute Scintillation Yields in Liquid Argon and Xenon for Various Particles}",
    doi = "10.1143/JJAP.41.1538",
    journal = "Jap. J. Appl. Phys.",
    volume = "41",
    pages = "1538--1545",
    year = "2002"
}

@inproceedings{tillet2019triton,
  title={Triton: an intermediate language and compiler for tiled neural network computations},
  author={Tillet, Philippe and Kung, H. T. and Cox, David},
  booktitle={Proceedings of the 3rd ACM SIGPLAN International Workshop on Machine Learning and Programming Languages},
  pages={10--19},
  year={2019},
  publisher={ACM},
  doi={10.1145/3315508.3329973},
  url={https://dl.acm.org/doi/10.1145/3315508.3329973}
}

@misc{chromamc,
  author       = {LaTorre, Anthony and Seibert, Stanley},
  title        = {Chroma: Ultra-fast Photon Monte Carlo},
  howpublished = {\url{https://www.tlatorre.com/chroma/}},
  year         = {2011},
  note         = {Accessed: 2026-11-05}
}

@article{Agostinelli:2003sc,
    author = {Agostinelli, S. and others},
    collaboration = {GEANT4},
    title = {{GEANT4: A simulation toolkit}},
    journal = {Nucl. Instrum. Meth. A},
    volume = {506},
    year = {2003},
    pages = {250--303},
    doi = {10.1016/S0168-9002(03)01368-8},
    url = {https://doi.org/10.1016/S0168-9002(03)01368-8}
}

@article{Hotelling1933,
  author    = {Harold Hotelling},
  title     = {Analysis of a complex of statistical variables into principal components},
  journal   = {Journal of Educational Psychology},
  volume    = {24},
  number    = {6},
  pages     = {417--441},
  year      = {1933},
  doi       = {10.1037/h0071325}
}

@book{blackmantukey1958,
  author    = {Blackman, Ralph Beebe and Tukey, John Wilder},
  title     = {The Measurement of Power Spectra, From the Point of View of Communications Engineering},
  publisher = {Dover Publications},
  year      = {1958},
  address   = {New York},
  isbn      = {978-0486605074}
}

@inproceedings{loshchilov2017sgdr,
  title     = {SGDR: Stochastic Gradient Descent with Warm Restarts},
  author    = {Ilya Loshchilov and Frank Hutter},
  booktitle = {International Conference on Learning Representations (ICLR)},
  year      = {2017},
  url       = {https://openreview.net/forum?id=Skq89Scxx}
}

@inproceedings{LoshchilovH19,
  author    = {Ilya Loshchilov and Frank Hutter},
  title     = {Decoupled Weight Decay Regularization},
  booktitle = {7th International Conference on Learning Representations, {ICLR} 2019, New Orleans, LA, USA, May 6-9, 2019},
  publisher = {OpenReview.net},
  year      = {2019},
  url       = {https://openreview.net/forum?id=Bkg6RiCqY7}
}

@article{kingma2014adam,
title={Adam: A Method for Stochastic Optimization},
author={Kingma, Diederik P and Ba, Jimmy},
journal={arXiv preprint arXiv:1412.6980},
year={2014}
}

@article{Nyquist1928,
  author  = {Nyquist, H.},
  title   = {Certain Topics in Telegraph Transmission Theory},
  journal = {Transactions of the American Institute of Electrical Engineers},
  volume  = {47},
  number  = {2},
  pages   = {617--644},
  year    = {1928},
  doi     = {10.1109/T-AIEE.1928.5055024}
}

@article{Shannon1949,
  author  = {Shannon, C. E.},
  title   = {Communication in the Presence of Noise},
  journal = {Proceedings of the IRE},
  volume  = {37},
  number  = {1},
  pages   = {10--21},
  year    = {1949},
  doi     = {10.1109/JRPROC.1949.232969}
}

@article{Hitachi:1983zz,
  author        = {Hitachi, Akira and Takahashi, Tan and Funayama, Nobutaka and Masuda, Kimiaki and Kikuchi, Jun and Doke, Tadayoshi},
  title         = {{Effect of ionization density on the time dependence of luminescence from liquid argon and xenon}},
  journal       = {Phys. Rev. B},
  volume        = {27},
  issue         = {9},
  pages         = {5279--5285},
  year          = {1983},
  month         = {May},
  publisher     = {American Physical Society},
  doi           = {10.1103/PhysRevB.27.5279},
  url           = {https://link.aps.org/doi/10.1103/PhysRevB.27.5279}
}

@misc{Young:2024aps,
  author       = {Young, Sam and Smith, Carolyn},
  title        = {Differentiable surrogate for modeling the physics of optical propagation in a {LArTPC}},
  howpublished = {Talk D07.5, APS April Meeting 2024, Sacramento, CA},
  year         = {2024},
  month        = apr,
  url          = {https://meetings-archive.aps.org/apr/2024/d07/5/},
  note         = {Accessed: 2026-11-19}
}

@techreport{nvidia_a100,
  author      = {{NVIDIA Corporation}},
  title       = {{NVIDIA A100} Tensor Core {GPU} Architecture},
  institution = {NVIDIA Corporation},
  type        = {Whitepaper},
  year        = {2020},
  note        = {A100 40~GB variant used in this work},
  url         = {https://images.nvidia.com/aem-dam/en-zz/Solutions/data-center/nvidia-ampere-architecture-whitepaper.pdf}
}

@techreport{nvidia_turing,
  author      = {{NVIDIA Corporation}},
  title       = {{NVIDIA} {Turing} {GPU} Architecture},
  institution = {NVIDIA Corporation},
  type        = {Whitepaper},
  number      = {WP-09183-001\_v01},
  year        = {2018},
  url         = {https://images.nvidia.com/aem-dam/en-zz/Solutions/design-visualization/technologies/turing-architecture/NVIDIA-Turing-Architecture-Whitepaper.pdf}
}

@article{Seidel:2002,
  author  = {Seidel, G. M. and Lanou, R. E. and Yao, W.},
  title   = {Rayleigh scattering in rare-gas liquids},
  journal = {Nucl. Instrum. Meth. A},
  volume  = {489},
  pages   = {189--194},
  year    = {2002},
  doi     = {10.1016/S0168-9002(02)00890-2},
  eprint  = {hep-ex/0111054}
}

@article{Segreto:2014aia,
  author        = {Segreto, E.},
  title         = {{Evidence of delayed light emission of tetraphenyl-butadiene excited by liquid-argon scintillation light}},
  journal       = {Phys. Rev. C},
  volume        = {91},
  number        = {3},
  pages         = {035503},
  year          = {2015},
  doi           = {10.1103/PhysRevC.91.035503},
  eprint        = {1411.4524},
  archivePrefix = {arXiv},
  primaryClass  = {physics.ins-det}
}

@misc{JAXTPC,
  author       = {Alterkait, Omar},
  title        = {{JAXTPC}: {GPU}-accelerated, differentiable liquid-argon {TPC} detector simulation in {JAX}},
  howpublished = {\url{https://github.com/DeepLearnPhysics/JAXTPC}},
  year         = {2026},
  note         = {Version 0.9.0}
}

@article{LArIAT-recomb,
  author        = {Foreman, W. and others},
  collaboration = {LArIAT},
  title         = {Calorimetry for low-energy electrons using charge and light in liquid argon},
  journal       = {Phys. Rev. D},
  volume        = {101},
  pages         = {012010},
  year          = {2020},
  doi           = {10.1103/PhysRevD.101.012010},
  eprint        = {1909.07920},
  archivePrefix = {arXiv},
  primaryClass  = {physics.ins-det}
}

@article{ICARUS-EMB,
  author        = {Abratenko, P. and others},
  collaboration = {ICARUS},
  title         = {Angular dependent measurement of electron-ion recombination in liquid argon for ionization calorimetry in the {ICARUS} liquid argon time projection chamber},
  journal       = {JINST},
  volume        = {20},
  number        = {01},
  pages         = {P01033},
  year          = {2025},
  doi           = {10.1088/1748-0221/20/01/P01033},
  eprint        = {2407.12969},
  archivePrefix = {arXiv},
  primaryClass  = {physics.ins-det}
}

\clearpage
\appendix
\section{\textit{Chroma} parameters}
\label{app:chroma-configs}

Photons are generated uniformly within each 30~mm voxel with isotropic directions and random polarization, and are propagated with the LAr optical properties at the 128~nm scintillation wavelength. Wavelength shifting is not tracked in \textit{Chroma}: every photon that reaches a photocathode is recorded, and the combined efficiency is applied after the PMT collection. Table~\ref{tab:chroma-params} lists the parameters.

\begin{table*}
  \centering
  \caption{Geometry and optical parameters of the \textit{Chroma} simulation used to build the photon LUT.}
  \label{tab:chroma-params}
  \begin{tabular}{l l}
    \toprule
    Active volume & $|x|, |y|, |z| \le 2160$\,mm, two drift volumes of 2160\,mm \\
    Cathode & 6\,mm steel slab at $x = 0$ \\
    Wire planes (per anode) & 3 planes of 0.15\,mm-diameter steel wires, 3\,mm pitch, 3\,mm apart; \\
                            & collection plane nearest the PMTs, induction planes at $\pm 60^\circ$ to it \\
    PMTs (per anode) & 81, staggered $9 \times 9$ grid at $|x| = 2170$\,mm, 471\,mm column spacing; \\
                     & Hamamatsu R5912-shaped envelope scaled to 5~cm radius \\
    Photocathode & detects 100\% of incident photons \\
    LAr refractive index & 1.378 \\
    LAr Rayleigh scattering length & 95\,cm \\
    LAr absorption length & not simulated ($\infty$) \\
    PMT glass & $n = 1.525$, absorption length 1.5\,m \\
    Walls, cathode, wires & polished steel: 80\% specular reflection, 20\% absorption \\
    PMT back surface & 50\% diffuse, 50\% specular reflection \\
    \midrule
    LUT voxels & 30\,mm pitch, $77 \times 144 \times 144$ for $x < 0$ \\
    Photons per voxel & $3 \times 10^7$ \\
    Stored per voxel and PMT & visibility, first-hit time, 512 hit-time quantiles in $u \in [10^{-4}, 1 - 10^{-4}]$ \\
    \bottomrule
  \end{tabular}
\end{table*}

The charge readout (wire-plane biases, electronics response) follows JAXTPC~\cite{JAXTPC}. It enters the optical simulation only through the wire geometry of Table~\ref{tab:chroma-params}.

\subsection{Scintillation photon yield}
\label{app:yield}

For each GEANT4 step of energy deposit $\Delta E$ and length $\Delta x$, JAXTPC~\cite{JAXTPC} computes the number of ionization electrons $N_e$ and scintillation photons $N_\gamma$ as in~\cite{LArIAT-recomb}
\begin{align*}
  N_i &= \frac{\Delta E}{W_\mathrm{ion}}, \\
  N_e &= \mathcal R\, N_i, \\
  N_\gamma &= N_i (1 + N_\mathrm{ex}/N_i) - N_e = \frac{\Delta E}{W_\mathrm{ph}} - N_e,
\end{align*}
with $W_\mathrm{ion} = 23.6$\,eV, excitation ratio $N_\mathrm{ex}/N_i = 0.21$, and therefore $W_\mathrm{ph} = W_\mathrm{ion}/1.21 = 19.5$\,eV. The recombination survival fraction $\mathcal R$ follows the ellipsoid modified box model~\cite{ICARUS-EMB},
\begin{align*}
  \mathcal R &= \frac{\ln(\alpha + \xi)}{\xi}, \\
  \xi &= \frac{\beta(\phi)}{\rho\, \mathcal E} \frac{\Delta E}{\Delta x}, \\
  \beta(\phi) &= \frac{\beta_{90}}{\sqrt{\sin^2\phi + \cos^2\phi / R_\beta^2}},
\end{align*}

where $\phi$ is the angle between the step and the drift field, $\alpha = 0.904$, $\beta_{90} = 0.204$\,(kV/cm)(g/cm$^2$)/MeV, $R_\beta = 1.25$, the LAr density $\rho = 1.396$\,g/cm$^3$, and the drift field $\mathcal E = 500$\,V/cm is uniform (no space-charge distortion). Electrons that recombine produce scintillation photons, so $N_e + N_\gamma = N_i + N_\mathrm{ex}$; no additional quenching of the light is applied. GOOP rounds $N_\gamma$ up to an integer per step.
\setcounter{totalnumber}{10}
\setcounter{topnumber}{5}
\setcounter{bottomnumber}{5}
\setcounter{dbltopnumber}{2}
\renewcommand{\floatpagefraction}{0.05}
\renewcommand{\dbltopfraction}{1.0}
\renewcommand{\dblfloatpagefraction}{0.05}

\section{Features in the LUT}
\label{app:target-truth}

This appendix collects the 2D slices of the ground truth LUT listed in Table.~\ref{tab:truth-check-points}, for the two PMTs and all three targets: visibility $v$ in Figs.~\ref{fig:2d_slices_v_pmt40} and~\ref{fig:2d_slices_v_pmt0}, $t_0$ in Figs.~\ref{fig:2d_slices_t0_pmt40} and~\ref{fig:2d_slices_t0_pmt0}, and the 25\% quantile level of $Q_t$ in Figs.~\ref{fig:2d_slices_qt25_pmt40} and~\ref{fig:2d_slices_qt25_pmt0}. Each slice is drawn in the three planes $yz$, $xy$ and $xz$ through the fixed point given in its caption. Of the 77 voxel layers along $\hat{x}$, the 5 at $x<-2160$ mm lie outside the active volume are excluded. Two features of the LUT stand out in these slices and in the power spectra of Fig.~\ref{fig:pmt_40_target_power_spectra}.

\paragraph{High-frequency features near the volume edge.}
Most of the fine structure in the LUT is confined to the few voxel layers next to the PMT wall, where the field changes on the scale of a single 30 mm voxel. Two effects contribute.
\begin{itemize}
    \item \textbf{The near-field peak.} In the $x=-2145$ mm slice, one voxel 25 mm from the face of PMT \#40, $v$ reaches $\sim$0.1 in the voxel facing the PMT and falls by two orders of magnitude within a few hundred mm (Fig.~\ref{fig:slice-v-pmt40-1}).
    \item \textbf{PMT shadowing.} Next to the wire plane, PMTs partly shadow their neighbors. This produces a comb along $\hat{y}$ and $\hat{z}$ at the PMT pitch, visible in Figs.~\ref{fig:2d_slices_v_pmt40} and~\ref{fig:2d_slices_v_pmt0}. It is also visible by the star streak feature in Fig.~\ref{fig:slice-qt25-pmt40-1} and~\ref{fig:slice-qt25-pmt0-1}.
\end{itemize}
\newcommand{\sliceimg}[1]{\includegraphics[width=\textwidth,height=0.27\textheight,keepaspectratio]{\detokenize{#1}}}

\begin{figure*}[p]
    \centering
    \begin{subfigure}[b]{\textwidth}\centering
        \sliceimg{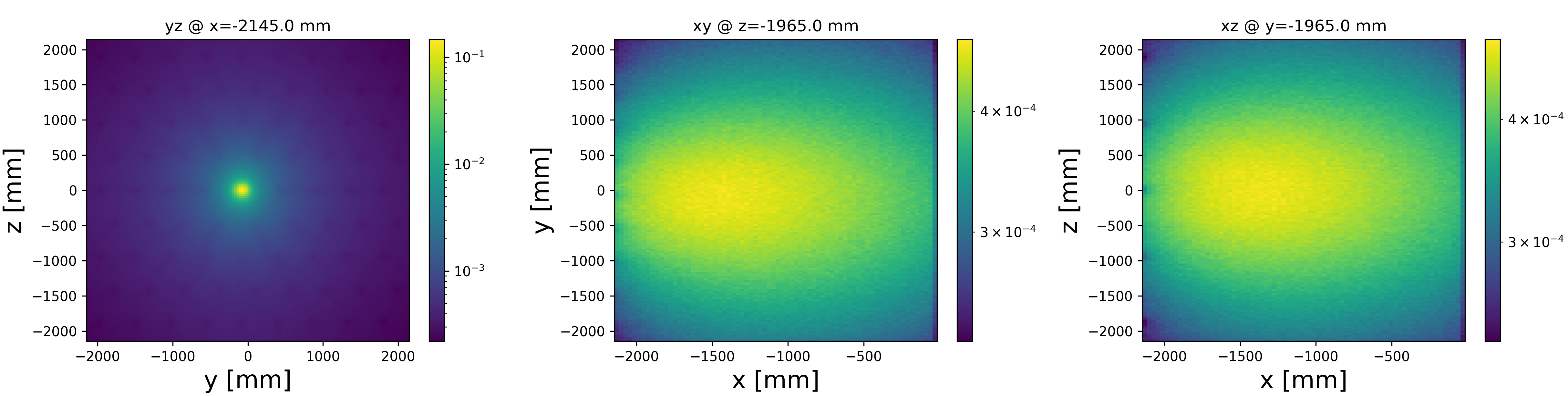}
        \caption{Through $(x,y,z)=(-2145,-1965,-1965)$~mm}
        \label{fig:slice-v-pmt40-1}
    \end{subfigure}
    \\[1ex]
    \begin{subfigure}[b]{\textwidth}\centering
        \sliceimg{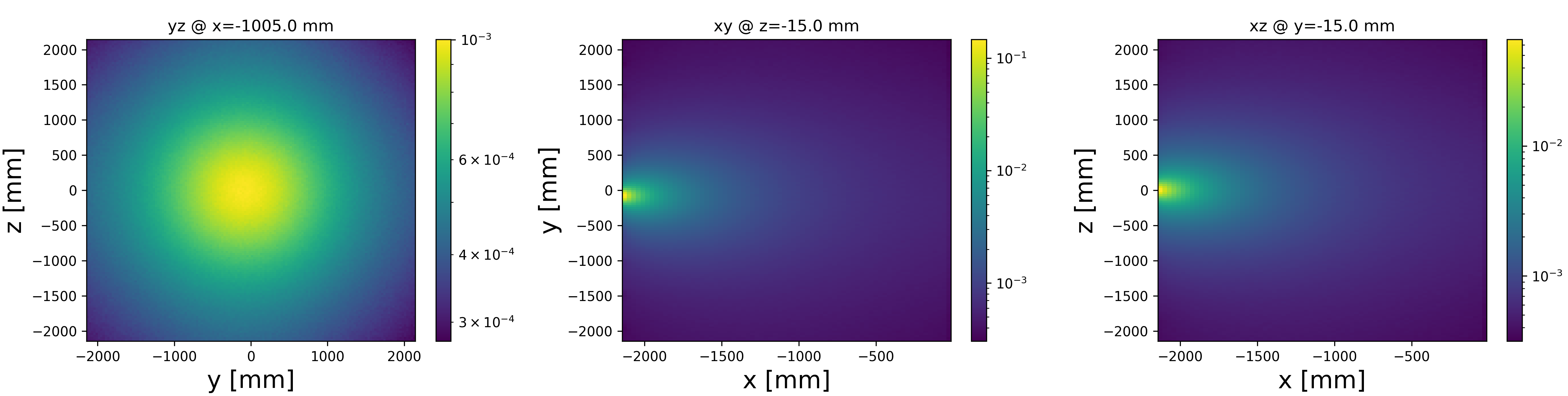}
        \caption{Through $(x,y,z)=(-1005,-15,-15)$~mm}
        \label{fig:slice-v-pmt40-2}
    \end{subfigure}
    \\[1ex]
    \begin{subfigure}[b]{\textwidth}\centering
        \sliceimg{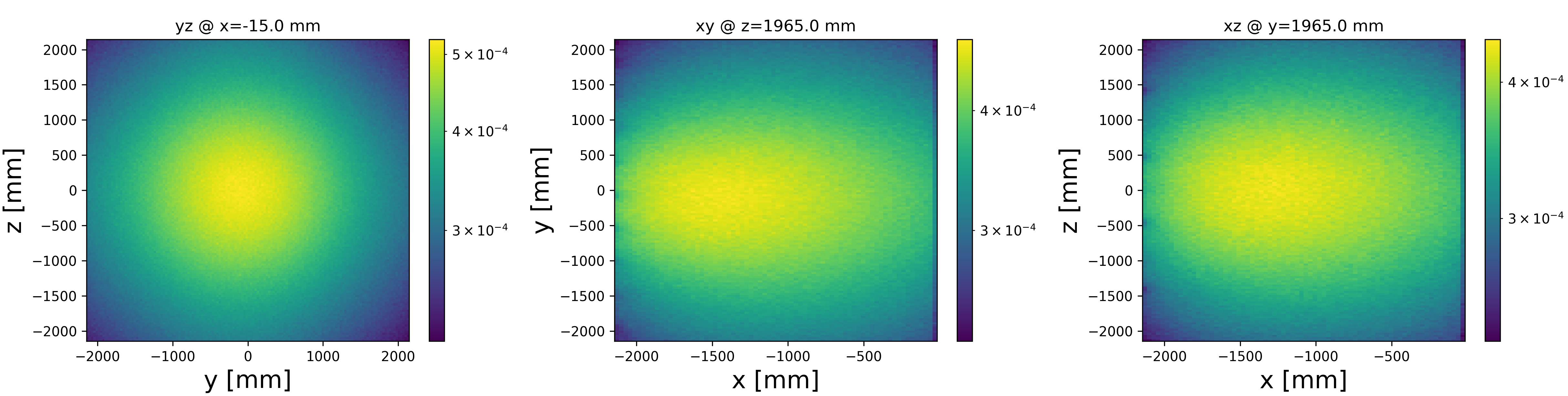}
        \caption{Through $(x,y,z)=(-15,1965,1965)$~mm}
        \label{fig:slice-v-pmt40-3}
    \end{subfigure}
    \caption{2D slices of the ground truth visibility $v$ for PMT \#40, in the $yz$, $xy$ and $xz$ planes (left to right) through the point given in each caption.}
    \label{fig:2d_slices_v_pmt40}
\end{figure*}

\begin{figure*}[p]
    \centering
    \begin{subfigure}[b]{\textwidth}\centering
        \sliceimg{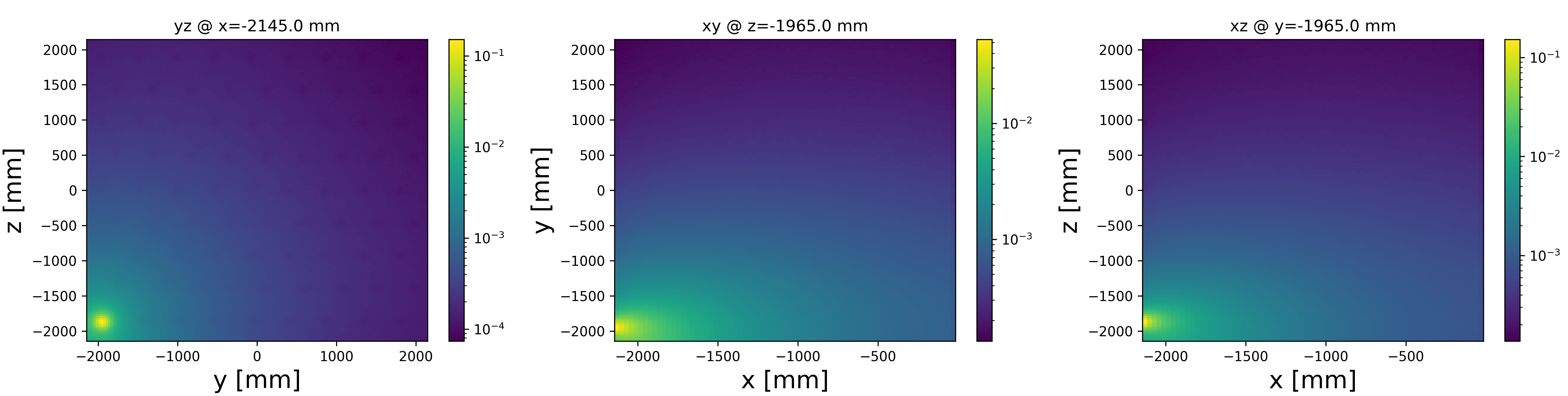}
        \caption{Through $(x,y,z)=(-2145,-1965,-1965)$~mm}
        \label{fig:slice-v-pmt0-1}
    \end{subfigure}
    \\[1ex]
    \begin{subfigure}[b]{\textwidth}\centering
        \sliceimg{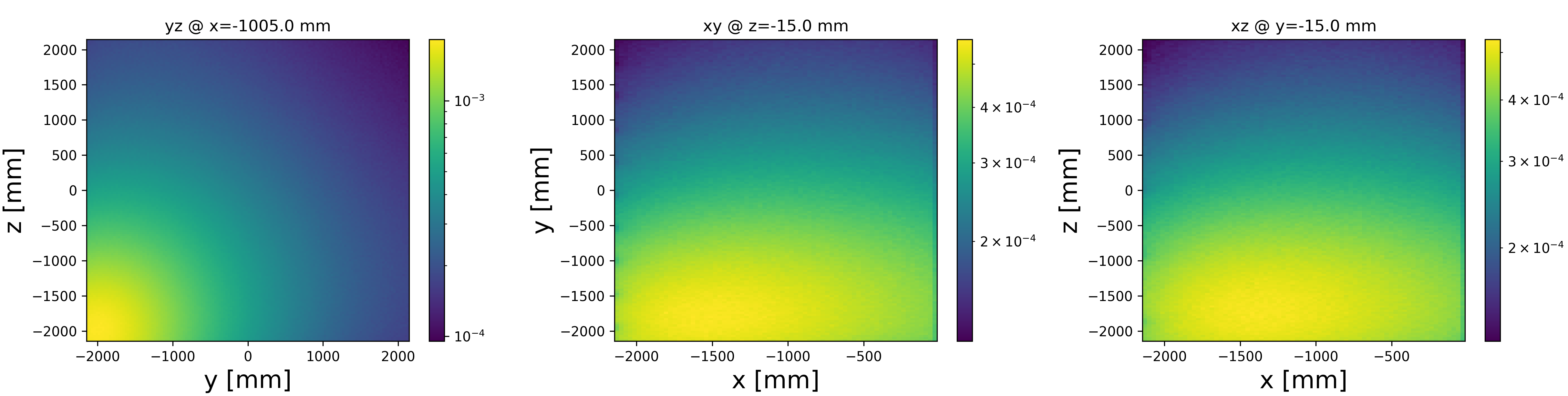}
        \caption{Through $(x,y,z)=(-1005,-15,-15)$~mm}
        \label{fig:slice-v-pmt0-2}
    \end{subfigure}
    \\[1ex]
    \begin{subfigure}[b]{\textwidth}\centering
        \sliceimg{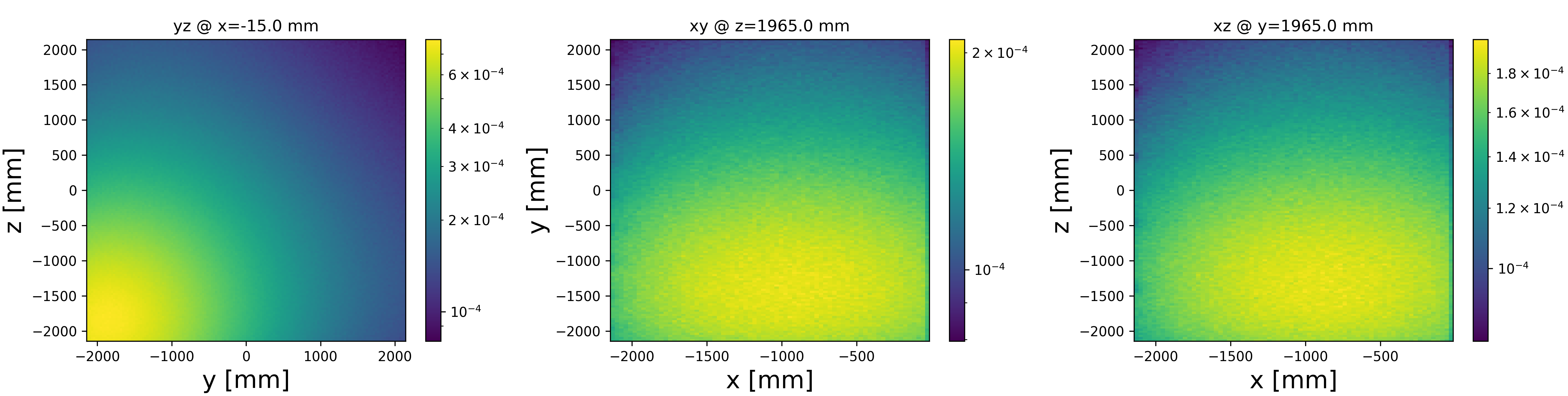}
        \caption{Through $(x,y,z)=(-15,1965,1965)$~mm}
        \label{fig:slice-v-pmt0-3}
    \end{subfigure}
    \caption{Same as Fig.~\ref{fig:2d_slices_v_pmt40}, for PMT \#0.}
    \label{fig:2d_slices_v_pmt0}
\end{figure*}

\begin{figure*}[p]
    \centering
    \begin{subfigure}[b]{\textwidth}\centering
        \sliceimg{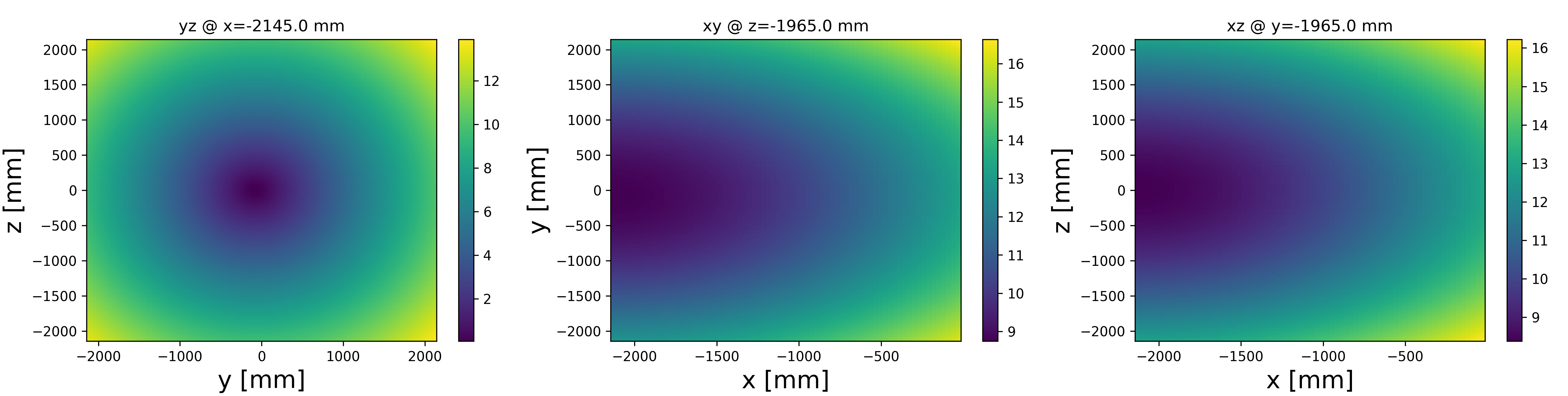}
        \caption{Through $(x,y,z)=(-2145,-1965,-1965)$~mm}
        \label{fig:slice-t0-pmt40-1}
    \end{subfigure}
    \\[1ex]
    \begin{subfigure}[b]{\textwidth}\centering
        \sliceimg{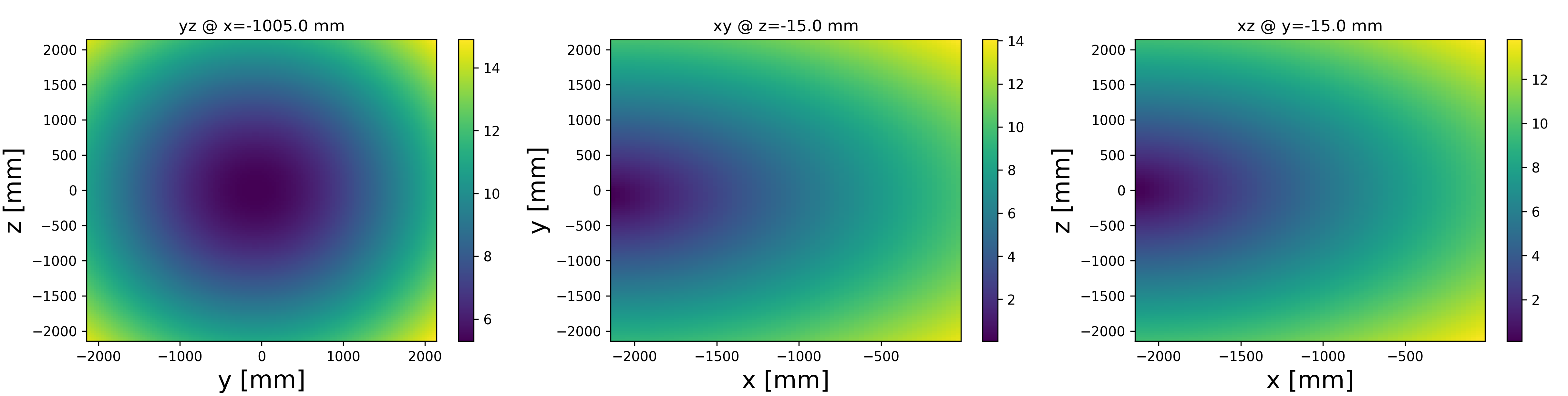}
        \caption{Through $(x,y,z)=(-1005,-15,-15)$~mm}
        \label{fig:slice-t0-pmt40-2}
    \end{subfigure}
    \\[1ex]
    \begin{subfigure}[b]{\textwidth}\centering
        \sliceimg{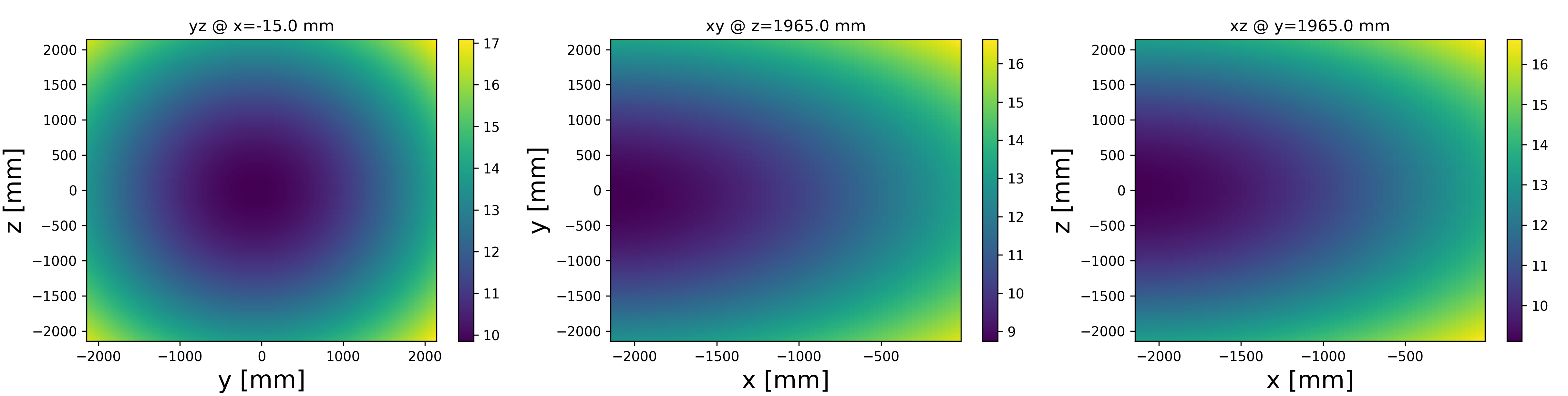}
        \caption{Through $(x,y,z)=(-15,1965,1965)$~mm}
        \label{fig:slice-t0-pmt40-3}
    \end{subfigure}
    \caption{2D slices of the ground truth (analytical) $t_0$ in ns for PMT \#40, in the $yz$, $xy$ and $xz$ planes (left to right) through the point given in each caption.}
    \label{fig:2d_slices_t0_pmt40}
\end{figure*}

\begin{figure*}[p]
    \centering
    \begin{subfigure}[b]{\textwidth}\centering
        \sliceimg{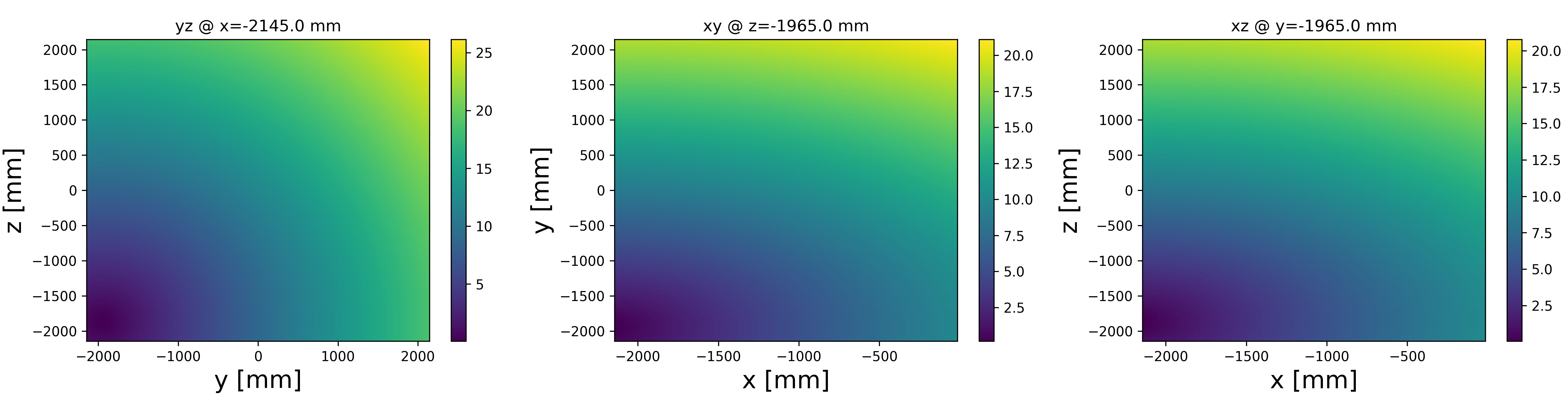}
        \caption{Through $(x,y,z)=(-2145,-1965,-1965)$~mm}
        \label{fig:slice-t0-pmt0-1}
    \end{subfigure}
    \\[1ex]
    \begin{subfigure}[b]{\textwidth}\centering
        \sliceimg{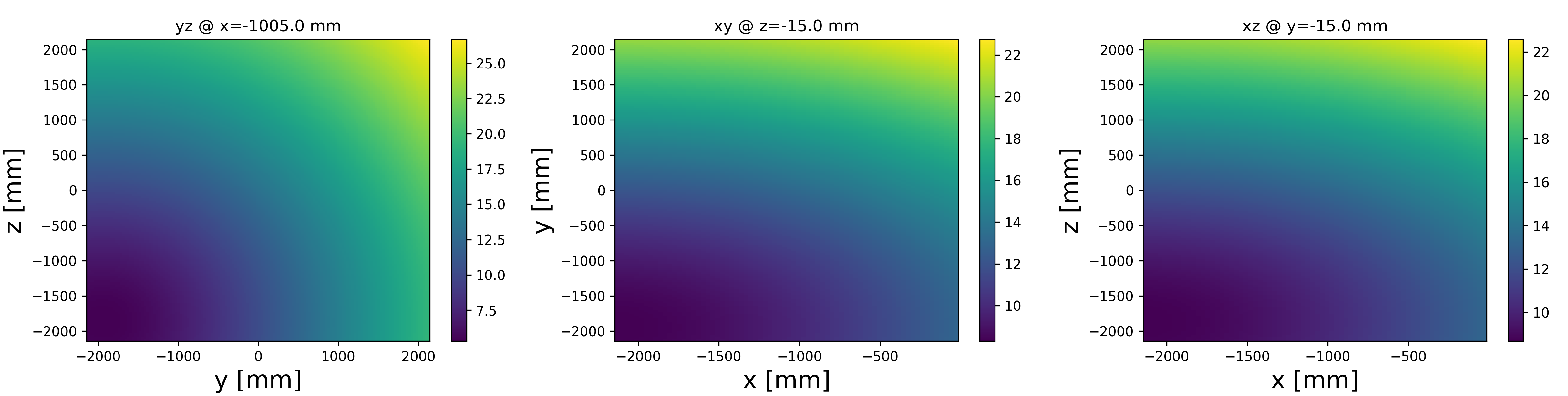}
        \caption{Through $(x,y,z)=(-1005,-15,-15)$~mm}
        \label{fig:slice-t0-pmt0-2}
    \end{subfigure}
    \\[1ex]
    \begin{subfigure}[b]{\textwidth}\centering
        \sliceimg{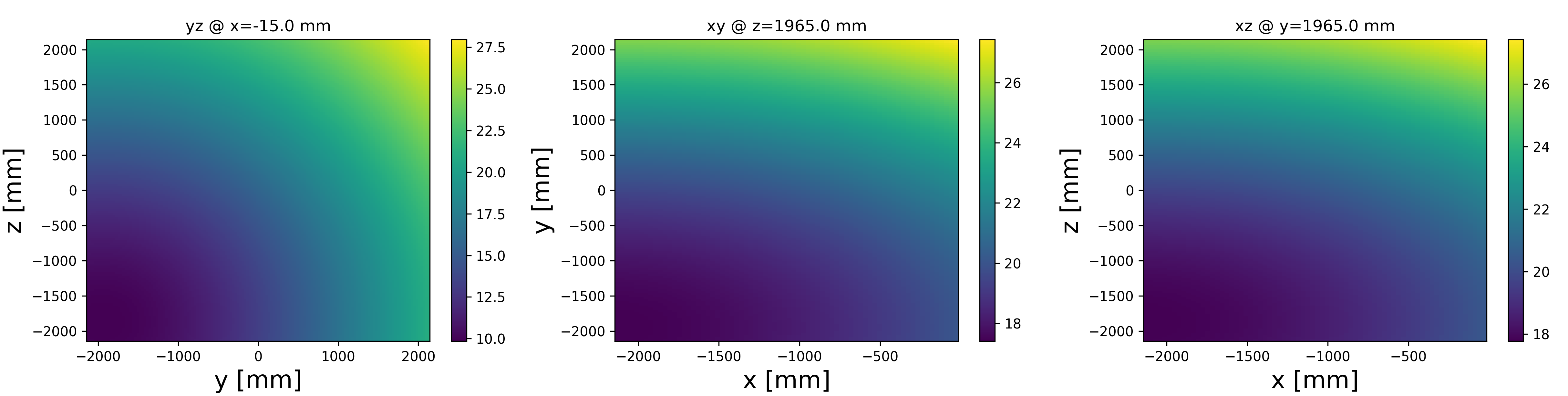}
        \caption{Through $(x,y,z)=(-15,1965,1965)$~mm}
        \label{fig:slice-t0-pmt0-3}
    \end{subfigure}
    \caption{Same as Fig.~\ref{fig:2d_slices_t0_pmt40}, for PMT \#0.}
    \label{fig:2d_slices_t0_pmt0}
\end{figure*}

\begin{figure*}[p]
    \centering
    \begin{subfigure}[b]{\textwidth}\centering
        \sliceimg{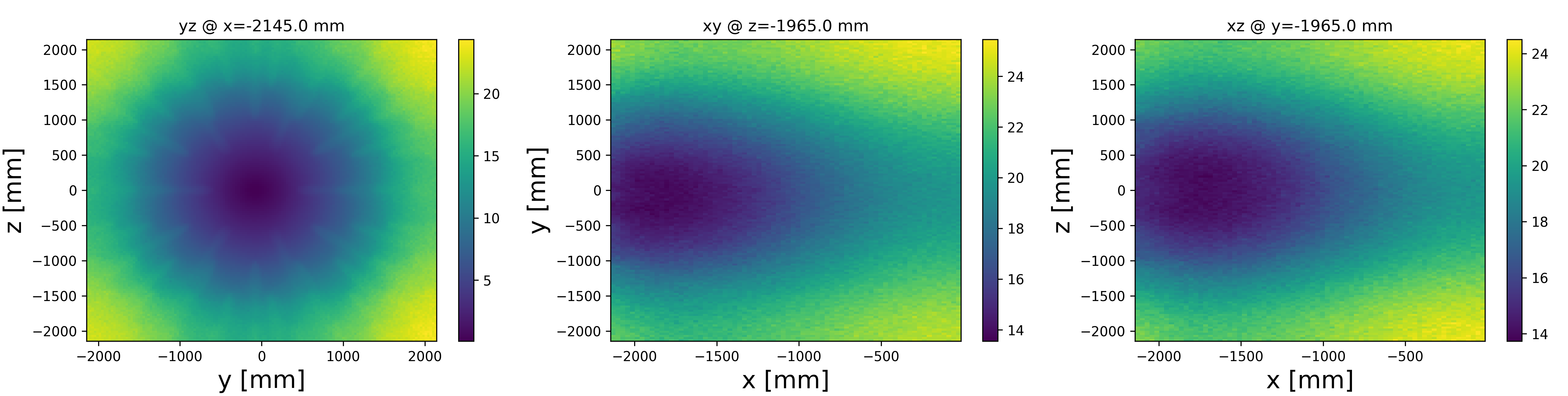}
        \caption{Through $(x,y,z)=(-2145,-1965,-1965)$~mm}
        \label{fig:slice-qt25-pmt40-1}
    \end{subfigure}
    \\[1ex]
    \begin{subfigure}[b]{\textwidth}\centering
        \sliceimg{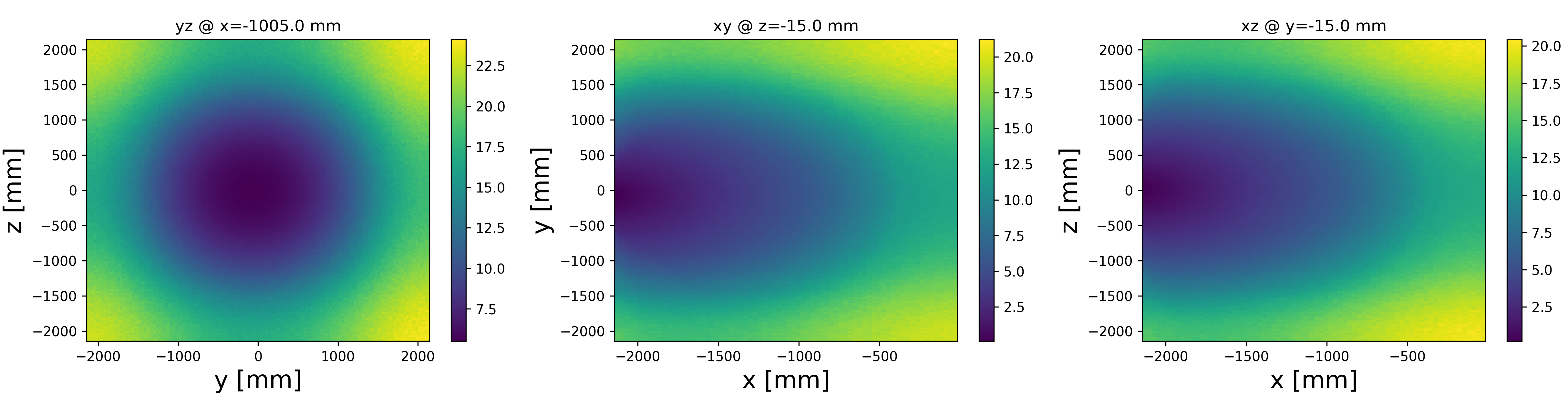}
        \caption{Through $(x,y,z)=(-1005,-15,-15)$~mm}
        \label{fig:slice-qt25-pmt40-2}
    \end{subfigure}
    \\[1ex]
    \begin{subfigure}[b]{\textwidth}\centering
        \sliceimg{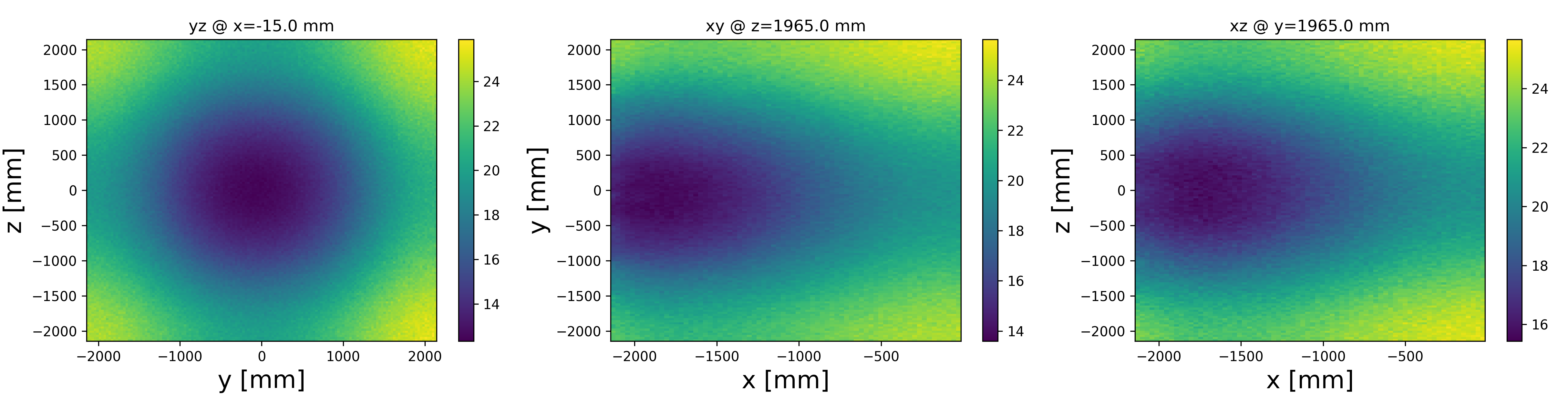}
        \caption{Through $(x,y,z)=(-15,1965,1965)$~mm}
        \label{fig:slice-qt25-pmt40-3}
    \end{subfigure}
    \caption{2D slices of the ground truth 25\% quantile level of $Q_t$ in ns for PMT \#40, in the $yz$, $xy$ and $xz$ planes (left to right) through the point given in each caption.}
    \label{fig:2d_slices_qt25_pmt40}
\end{figure*}

\begin{figure*}[p]
    \centering
    \begin{subfigure}[b]{\textwidth}\centering
        \sliceimg{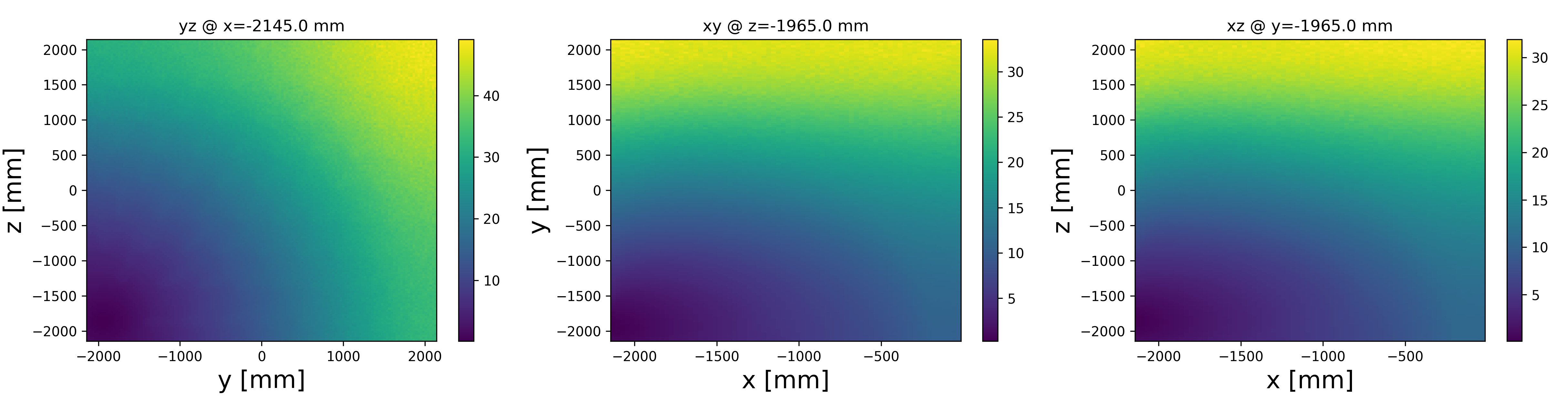}
        \caption{Through $(x,y,z)=(-2145,-1965,-1965)$~mm}
        \label{fig:slice-qt25-pmt0-1}
    \end{subfigure}
    \\[1ex]
    \begin{subfigure}[b]{\textwidth}\centering
        \sliceimg{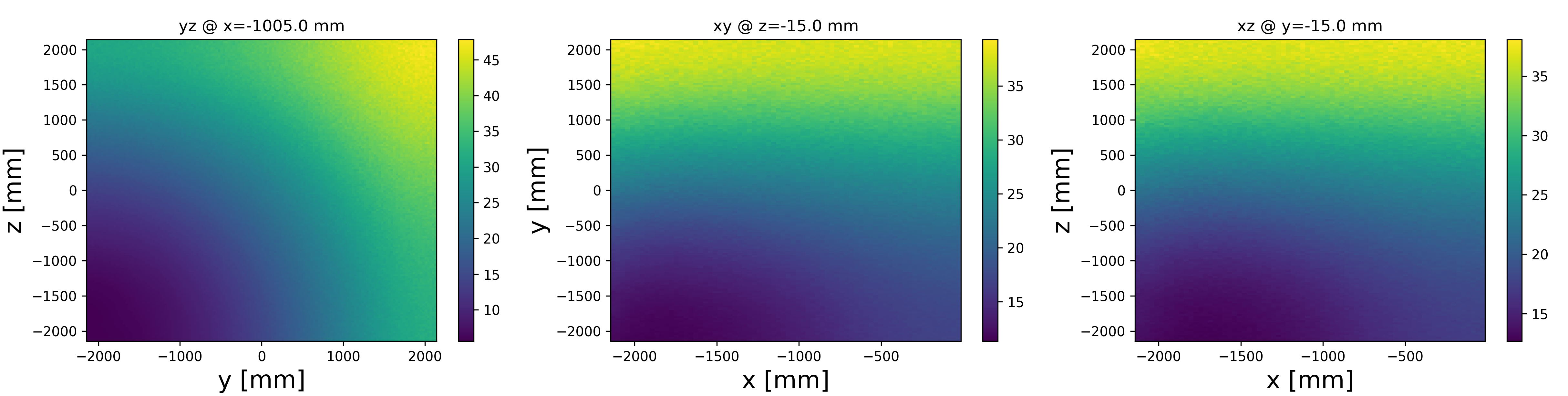}
        \caption{Through $(x,y,z)=(-1005,-15,-15)$~mm}
        \label{fig:slice-qt25-pmt0-2}
    \end{subfigure}
    \\[1ex]
    \begin{subfigure}[b]{\textwidth}\centering
        \sliceimg{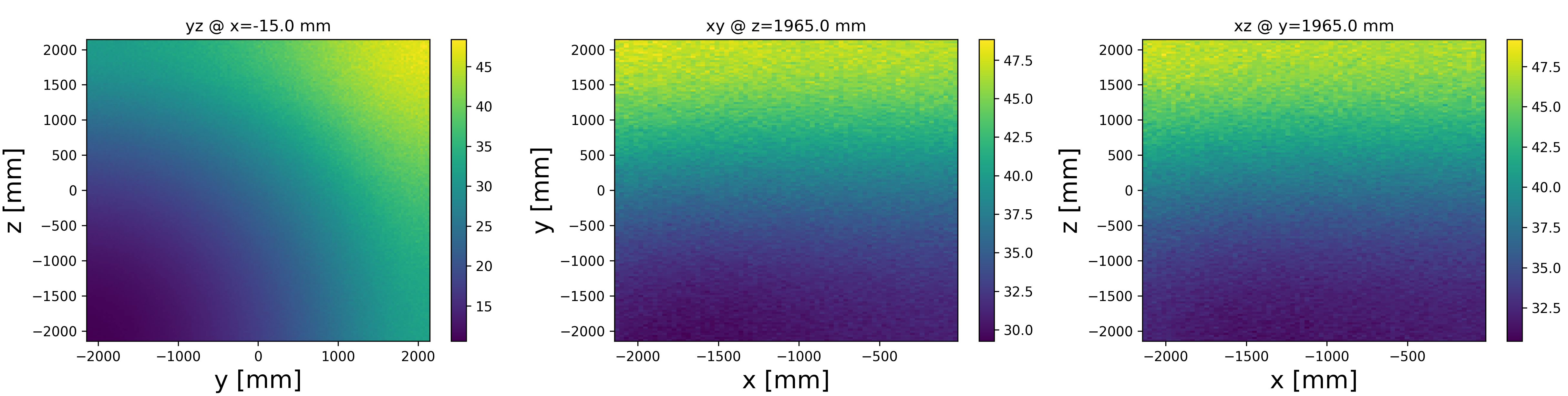}
        \caption{Through $(x,y,z)=(-15,1965,1965)$~mm}
        \label{fig:slice-qt25-pmt0-3}
    \end{subfigure}
    \caption{Same as Fig.~\ref{fig:2d_slices_qt25_pmt40}, for PMT \#0.}
    \label{fig:2d_slices_qt25_pmt0}
\end{figure*}

\paragraph{Fast oscillation in the $t_0$ spectrum.}
The LUT stores two versions of $t_0$ per PMT-voxel pair. The simulated $t_0$ is the earliest detection time among the $3\times10^{7}$ photons generated in the voxel. The analytical $t_0$ is the time of flight over the minimum distance between the voxel and the PMT. The analytical value is the one used throughout this work.

\begin{figure*}[t]
    \centering
    \includegraphics[width=\textwidth]{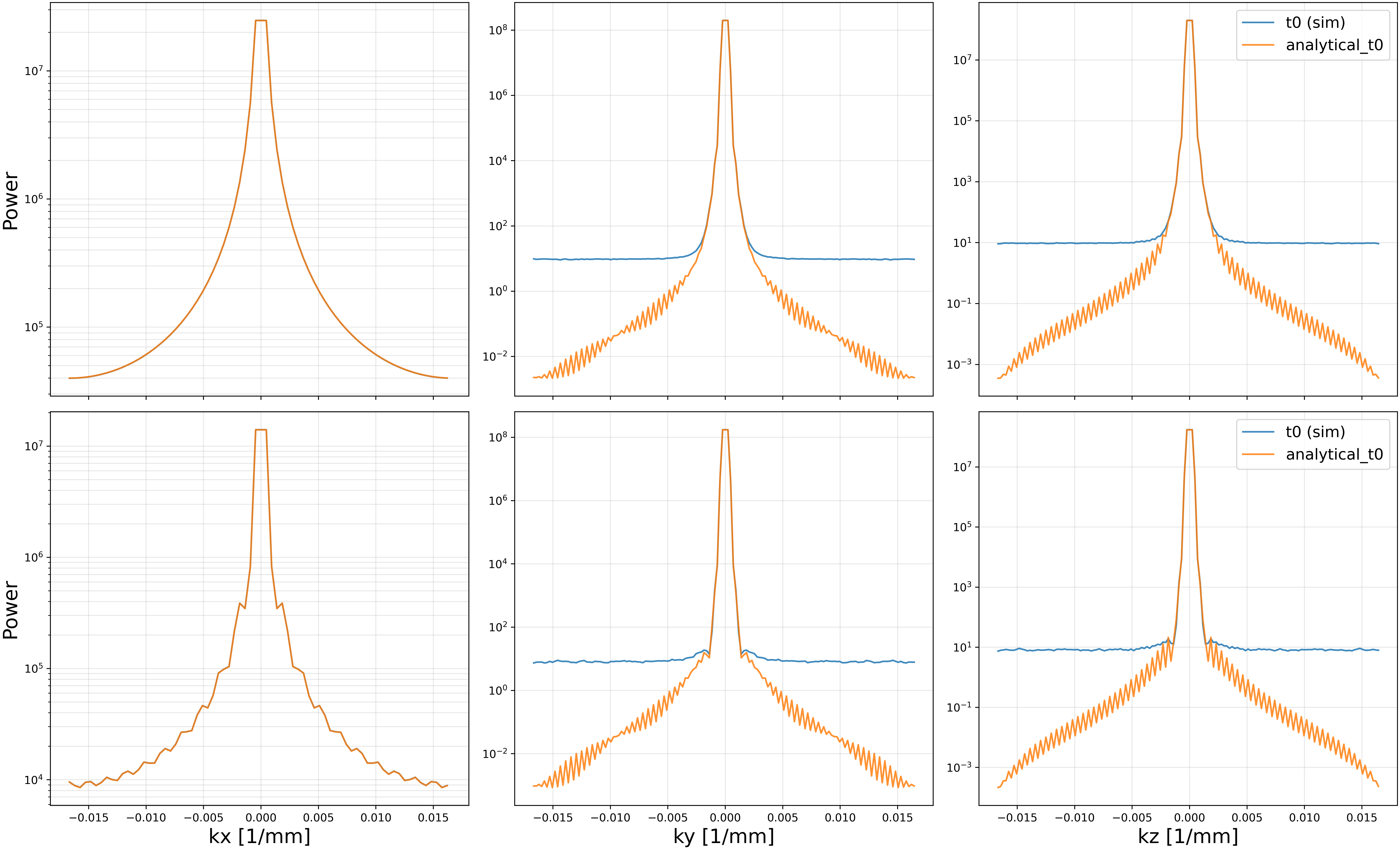}
    \caption{Power spectra of $t_0$ for PMT \#40 along $\hat{x}$, $\hat{y}$ and $\hat{z}$ (left to right), for the full active volume (top) and with the 20 voxels next to either $x$ boundary excluded (bottom). The blue curve is the simulated $t_0$, the earliest detection time among the $3\times10^{7}$ photons generated per voxel. The orange curve is the analytical $t_0$, computed from the minimum distance between every PMT-voxel pair, which is the one used in our simulation.}
    \label{fig:t0-aliasing}
\end{figure*}

The difference between the two shows up clearly in the frequency domain of Fig.~\ref{fig:t0-aliasing}. Along $\hat{y}$ and $\hat{z}$, the spectrum of the simulated $t_0$ flattens out to statistical noise, four orders of magnitude below its peak in the full volume. The analytical $t_0$ is free of this noise, and its spectrum falls by about ten orders of magnitude. It instead carries a fast oscillation in $k$ that alternates roughly every frequency bin. The oscillation is an aliasing artifact of evaluating a deterministic time of flight once per voxel on the fixed 30~mm grid. The simulated $t_0$, computed from the photons themselves, shows no such oscillation. The ripple also survives the exclusion of the 600 mm next to the PMT wall (bottom row of Fig.~\ref{fig:t0-aliasing}), so it is a property of the whole grid rather than of the near-wall region alone. Since it sits more than five orders of magnitude below the peak of the spectrum, it is irrelevant to the downstream simulation at the 1 ns resolution. It is, however, the reason the $t_0$ spectrum in Fig.~\ref{fig:power-spectra-t0} looks rippled despite $t_0$ being the smoothest of the three targets, which is why it is given the smallest $\omega_0$ in Table.~\ref{tab:sirentv-hyperparam}.

\setcounter{totalnumber}{10}
\setcounter{topnumber}{5}
\setcounter{bottomnumber}{5}
\setcounter{dbltopnumber}{2}
\renewcommand{\floatpagefraction}{0.05}
\renewcommand{\dbltopfraction}{1.0}
\renewcommand{\dblfloatpagefraction}{0.05}

\section{Ablations for SIREN-TV Hyper-parameters}
\label{app:sirentv-ablation}

To gauge whether the differences among hyper-parameter candidates are meaningful, we repeated the visibility $v$ sweep with three random seeds at each $\omega_0$; the results are given in Table.~\ref{tab:v-omega-depth-ablation}. The initial loss depends systematically on $\omega_0$, which is expected since the hidden-layer weights are initialized inversely proportional to $\omega_0$ as shown by Eq.~\eqref{eq:weight_init}. Hence a larger $\omega_0$ begins with a smaller output dynamic range and further from the spread of the target. That dependence does not survive training. At the 1000th epoch, the seed-to-seed variation within a single $\omega_0$ is comparable to the variation between different $\omega_0$ values, so the $\omega_0$ ablation for $v$ is buried in the run-to-run spread of the optimizer. We therefore do not claim a measured optimum for $v$ and instead fix $\omega_0=30$, following the SIREN photon-library model trained on ICARUS~\cite{lei2022}. The single-seed comparisons in Table.~\ref{tab:t0-omega-depth-ablation} and~\ref{tab:qt-omega-depth-ablation} should be read with the same caution. We therefore fix $\omega_0$ per branch based on the relative difference of high frequency feature fraction in each target mapping, i.e. $t_0$ has the lowest high frequency feature fraction while $Q_t$ has the highest, while treat $D$ as the parameter to spend capacity on.

In all 3 tables the loss is averaged over the samples logged within the stated epoch, and quoted as mean $\pm$ standard deviation across the documented 38 batches per epoch. That standard deviation measures the batch-to-batch fluctuation of the loss within one epoch, not the uncertainty on the quoted mean, and thus in the first epoch has large standard deviation because the loss falls by orders of magnitude over that epoch. The run-to-run spread is probed by repeating an arm with a different random seed.

\begin{table}[h!]
    \centering
    \caption{$\omega_0$ and depth $D$ ablation for the $v$ branch. The $\omega_0$ scan is the $D=6$ block; the depth scan has $\omega_0=30$. The loss is the weighted Poisson NLLR as described in Sec.~\ref{sec:loss_func}. The initial loss is comparable only across $D$ at fixed $\omega_0$, since the initialized output scale falls as $1/\omega_0$.}
    \label{tab:v-omega-depth-ablation}
    \begin{tabular}{l|l|l|l|l}
    \toprule
    $\omega_0$ & $D$ & Seed & Initial loss & Final loss ($\times10^{-3}$) \\
    \midrule
    30 & 3 & 0 & 0.25 $\pm$ 0.29 & 1.22 $\pm$ 1.23 \\
    30 & 3 & 1 & 0.26 $\pm$ 0.29 & 2.17 $\pm$ 2.14 \\
    30 & 6 & 0 & 0.22 $\pm$ 0.24 & 0.63 $\pm$ 0.47 \\
    30 & 6 & 1 & 0.25 $\pm$ 0.28 & 1.67 $\pm$ 1.36 \\
    30 & 6 & 2 & 0.26 $\pm$ 0.29 & 1.93 $\pm$ 1.69 \\
    30 & 9 & 0 & 0.24 $\pm$ 0.25 & 0.59 $\pm$ 0.39 \\
    30 & 9 & 1 & 0.29 $\pm$ 0.27 & 0.93 $\pm$ 0.64 \\
    \hline
    60 & 6 & 0 & 0.52 $\pm$ 0.41 & 2.22 $\pm$ 1.72 \\
    60 & 6 & 1 & 0.53 $\pm$ 0.36 & 1.13 $\pm$ 0.69 \\
    60 & 6 & 2 & 0.48 $\pm$ 0.38 & 2.62 $\pm$ 1.93 \\
    \hline
    90 & 6 & 0 & 0.70 $\pm$ 0.47 & 1.32 $\pm$ 0.85 \\
    90 & 6 & 1 & 0.70 $\pm$ 0.44 & 1.02 $\pm$ 0.64 \\
    90 & 6 & 2 & 0.75 $\pm$ 0.44 & 1.17 $\pm$ 0.80 \\
    \bottomrule
    \end{tabular}
\end{table}

\begin{table}[h!]
    \centering
    \caption{$\omega_0$ and depth $D$ ablation for the $t_0$ branch. The $\omega_0$ scan is the $D=6$ block; the depth scan has $\omega_0=15$. The loss is the Huber loss described in Sec.~\ref{sec:loss_func}. The initial loss is comparable only across $D$ at fixed $\omega_0$, since the initialized output scale falls as $1/\omega_0$.}
    \label{tab:t0-omega-depth-ablation}
    \begin{tabular}{l|l|l|l|l}
    \toprule
    $\omega_0$ & $D$ & Seed & Initial loss & Final loss ($\times10^{-6}$) \\
    \midrule
    2  & 6 & 0 & 0.07 $\pm$ 0.21 & 6.73 $\pm$ 8.63 \\
    \hline
    5  & 6 & 0 & 0.07 $\pm$ 0.24 & 3.37 $\pm$ 3.81 \\
    \hline
    15 & 3 & 0 & 0.46 $\pm$ 0.41 & 5.54 $\pm$ 7.16 \\
    15 & 3 & 1 & 0.42 $\pm$ 0.41 & 4.65 $\pm$ 6.71 \\
    15 & 6 & 0 & 0.44 $\pm$ 0.35 & 2.22 $\pm$ 3.41 \\
    15 & 6 & 1 & 0.38 $\pm$ 0.34 & 1.08 $\pm$ 0.92 \\
    15 & 9 & 0 & 0.39 $\pm$ 0.29 & 0.39 $\pm$ 0.37 \\
    15 & 9 & 1 & 0.35 $\pm$ 0.28 & 0.32 $\pm$ 0.20 \\
    \bottomrule
    \end{tabular}
\end{table}

\begin{table}[h!]
    \centering
    \caption{$\omega_0$ and depth $D$ ablation for the $Q_t$ branch. The $\omega_0$ scan is the $D=6$ block; the depth scan has $\omega_0=120$. The loss is the L2 loss on the log-quantile function described in Sec.~\ref{sec:loss_func}. The initial loss is comparable only across $D$ at fixed $\omega_0$, since the initialized output scale falls as $1/\omega_0$.}
    \label{tab:qt-omega-depth-ablation}
    \begin{tabular}{l|l|l|l|l}
    \toprule
    $\omega_0$ & $D$ & Seed & Initial loss & Final loss ($\times10^{-5}$) \\
    \midrule
    70  & 6 & 0 & 0.884 $\pm$ 0.72 & 3.13 $\pm$ 1.60 \\
    \hline
    120 & 3 & 0 & 0.95 $\pm$ 0.69 & 3.05 $\pm$ 0.60 \\
    120 & 3 & 1 & 0.96 $\pm$ 0.68 & 2.38 $\pm$ 0.32 \\
    120 & 6 & 0 & 1.13 $\pm$ 0.59 & 2.75 $\pm$ 0.85 \\
    120 & 6 & 1 & 1.13 $\pm$ 0.59 & 2.59 $\pm$ 0.52 \\
    120 & 9 & 0 & 1.00 $\pm$ 0.65 & 2.79 $\pm$ 0.65 \\
    120 & 9 & 1 & 1.00 $\pm$ 0.66 & 2.80 $\pm$ 0.59 \\
    \hline
    150 & 6 & 0 & 1.24 $\pm$ 0.53 & 2.96 $\pm$ 1.07 \\
    \bottomrule
    \end{tabular}
\end{table}

Unlike the $\omega_0$ sweeps, Table.~\ref{tab:v-omega-depth-ablation} and~\ref{tab:t0-omega-depth-ablation} show that depth is the stronger and the more reliable of the two architectural knobs for $v$ and $t_0$ branches: it changes the final loss by more than either $\omega_0$ or the random seed does. This is what the authors of~\cite{YuceINR} predicts, in which the number of layers enters the set of representable frequencies as an exponent while $\omega_0$ only rescales the base frequency grid. The $Q_t$ branch is the exception: its final loss is flat in $D$ within the seed spread over the range scanned, so we do not claim a depth preference for it and retain $D=6$. Since $Q_t$ carries a $\mathcal{O}(100)$-dimensional output against a scalar for $v$ and $t_0$, and its loss is masked to visible voxels, we would not expect the three branches to saturate in $D$ at the same point.

We complement the loss check with a frequency-domain check. As shown in Fig.~\ref{fig:pmt_40_target_pred_power_spectra}, for PMT \#40 we plot the power spectrum of $v$, $t_0$, and $Q_t$ at 25\% and 75\%. Both $v$ and $t_0$ show that prediction with $D=9$ model converges the best with target truth at the 1000th epoch. It also noted that SIREN-TV does not pick up the aliasing effect in $t_0$ but successfully represent the high frequency modes there with a smooth curve. In the case for $Q_t$, $D=6$ model converges the best especially in earlier bins, while the convergence on the later time bins does not differ among different model depths.    

\begin{figure*}[p]
    \centering
    \begin{subfigure}[b]{\textwidth}\centering
        \includegraphics[width=\linewidth,height=0.4\textheight,keepaspectratio]{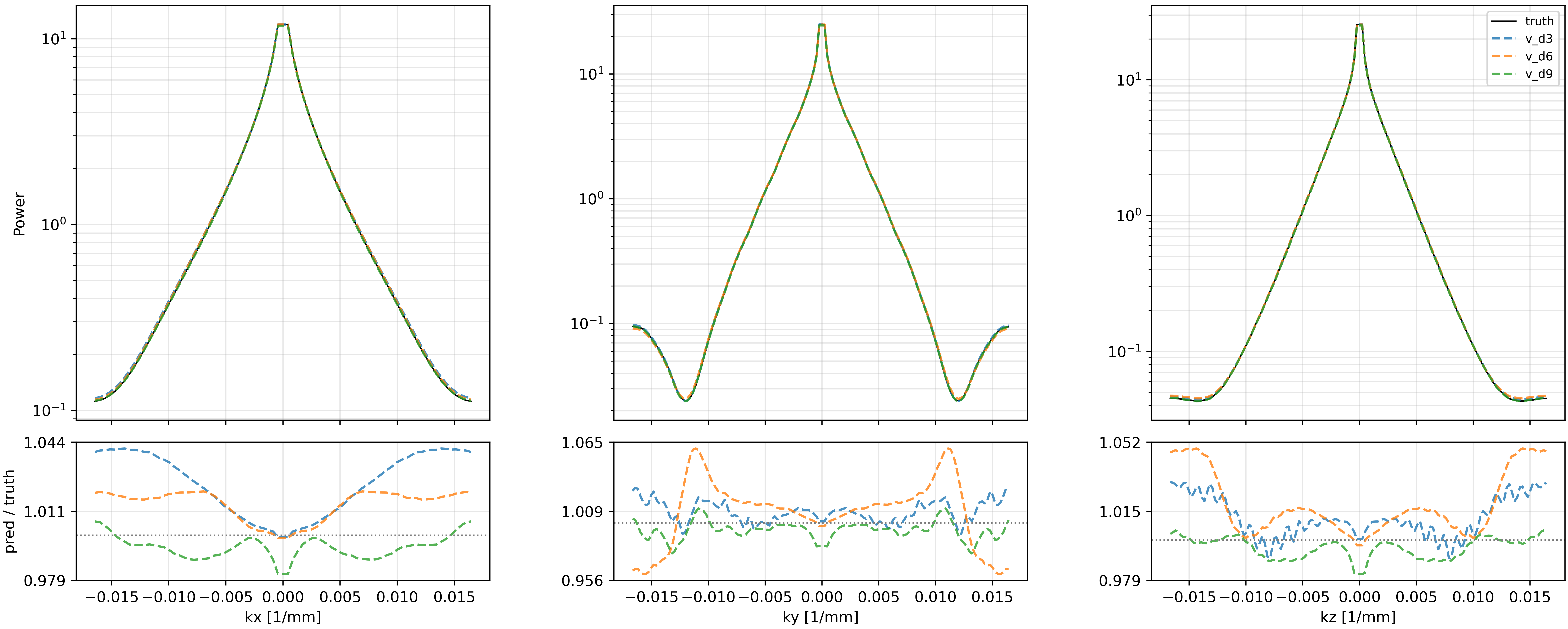}
        \caption{PMT \#40 $v$}
        \label{fig:power-spectra-v-dabla}
    \end{subfigure}

    \vspace{1ex}
    \begin{subfigure}[b]{\textwidth}\centering
        \includegraphics[width=\linewidth,height=0.4\textheight,keepaspectratio]{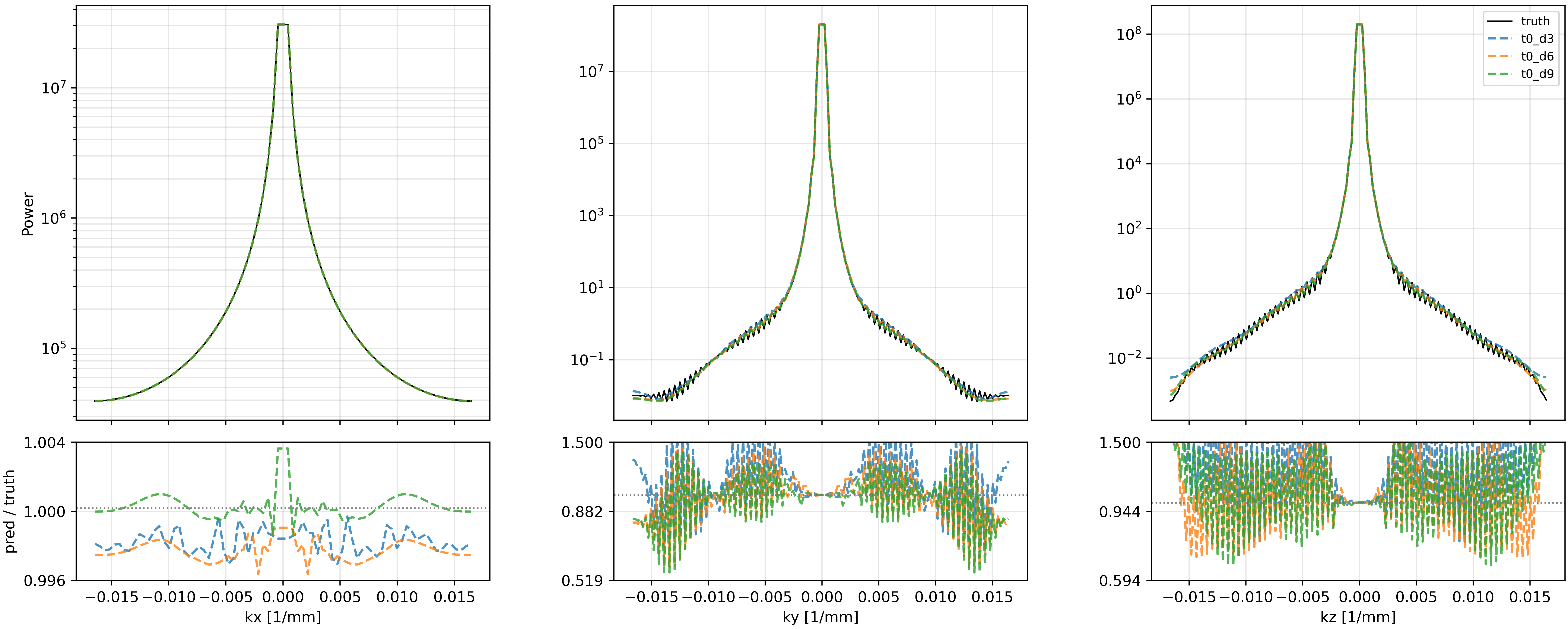}
        \caption{PMT \#40 $t_0$}
        \label{fig:power-spectra-t0-dabla}
    \end{subfigure}

    \vspace{1ex}
    \begin{subfigure}[b]{\textwidth}\centering
        \includegraphics[width=\linewidth,height=0.4\textheight,keepaspectratio]{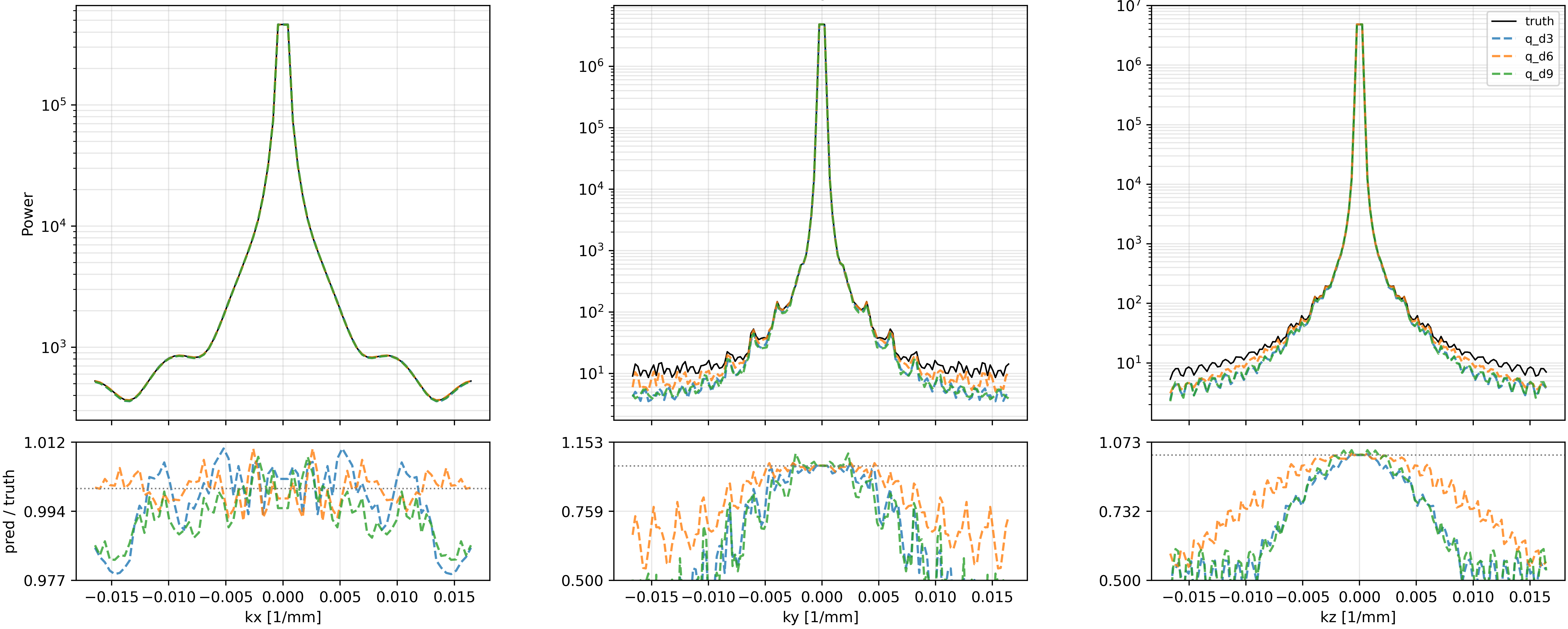}
        \caption{PMT \#40 25\% $Q_t$}
        \label{fig:power-spectra-qt25-dabla}
    \end{subfigure}
    \phantomcaption
\end{figure*}

\begin{figure*}[p]
    \ContinuedFloat
    \centering
    \begin{subfigure}[b]{\textwidth}\centering
        \includegraphics[width=\linewidth,height=0.4\textheight,keepaspectratio]{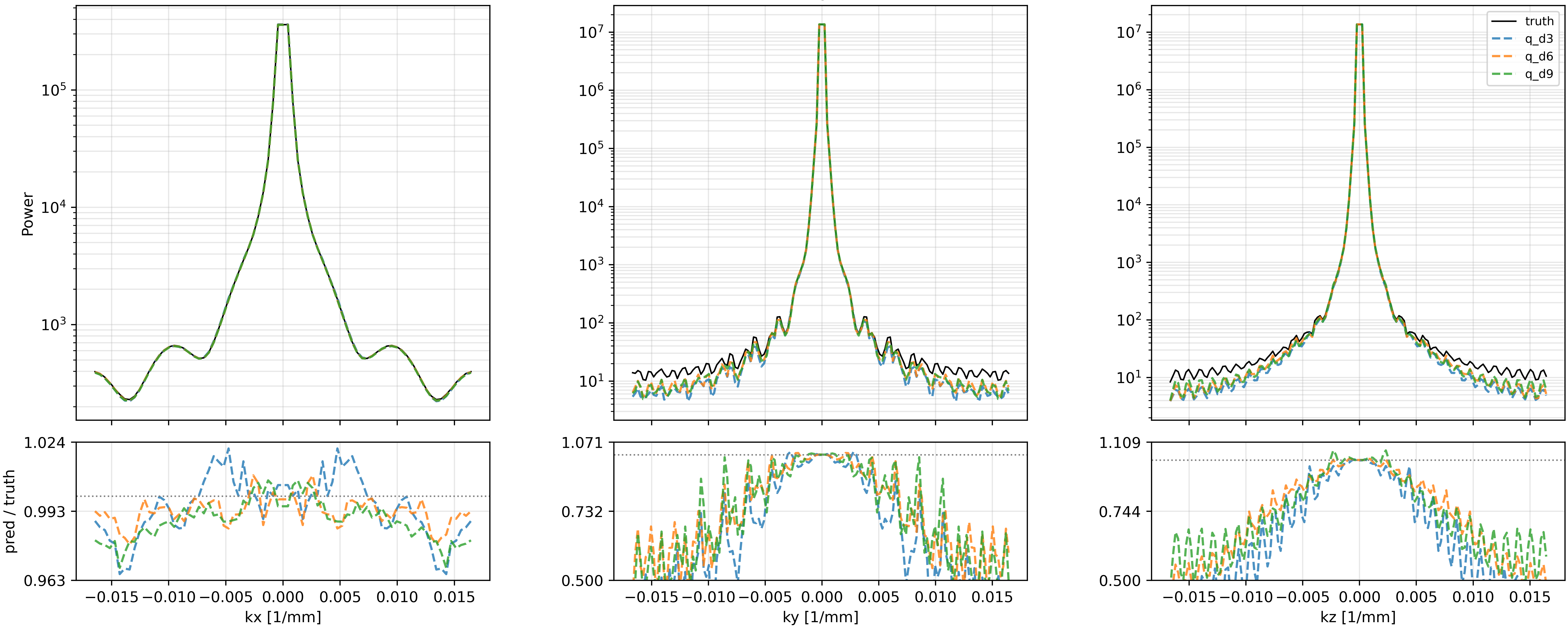}
        \caption{PMT \#40 75\% $Q_t$}
        \label{fig:power-spectra-qt75-dabla}
    \end{subfigure}
    \caption{Power spectra of the predicted and target fields along the three Cartesian axes of the voxel grid at a representative PMT, for network depths $D=3$, 6 and 9 at fixed $\omega_0$. Columns are the $k_x$, $k_y$ and $k_z$ directions; the target spectrum is repeated in each panel as the reference. Depth controls how far out in $k$ the prediction tracks the target: the shallowest network follows the target only at small $k$ and falls below it in the high-$k$ tail, while the deepest network tracks the tail closest, except for $Q_t$. The plots include regions for $|x|\leq 2170$ mm, larger than the active volume.}
    \label{fig:pmt_40_target_pred_power_spectra}
\end{figure*}

\section{Closure Test}
\label{app:close-test}

Before regressing on the particle $x$-position with the full GOOP pipeline end-to-end (Sec.~\ref{sec:diff-ability}), we check whether the choice of photon model shifts the minimum of the loss in Eq.~\eqref{eq:diff-loss}. We take 10 particle tracks from the candidates of Sec.~\ref{sec:diff-tracks}, picked at evenly spaced ranks of $N_\gamma$ count, so they span $2.4\times10^3\sim3.3\times10^7$ photons and 1$\sim$516 voxels. Each track is shifted rigidly along $\hat{x}$, and the loss is scanned in two passes:
\begin{itemize}
    \item a coarse scan of 21 points over $\pm100$ mm, i.e. in 10 mm steps
    \item a fine scan in 1 mm steps over $\pm30$ mm around the coarse minimum, with the window kept inside $\pm100$ mm.
\end{itemize}
The bias in $\hat{x}$ is the shift with the lowest loss on the fine grid, so its resolution is 1 mm. At every scan point the model waveform is computed once and compared with every target of the track. Two kinds of target are used, as in Sec.~\ref{sec:diff-loss}:
\begin{itemize}
    \item \textit{exact}: the noise-free waveform. The raw LUT reproduces it exactly at
          $\hat{x} = 0$, so any nonzero $\hat{x}$ of another model is that model's own bias;
    \item \textit{stochastic}: 10 independent random draws following the baseline waveform per track. The track's loss scan is the mean over the 10 draws.
\end{itemize}

To isolate the difference just from the choice of PMT response models, e.g. LUT or SIREN-TV, and the choice of \textit{exact} or \textit{stochastic} sampling method, the closure test runs with the photon arrival times include no scintillation, TPB, or TTS delays. The SER kernel is still included but it is consistent across the three photon model and two sampling legs. 
 
\textbf{Exact target}. The raw LUT and PCA-50 recover the true position on every track with zero bias, while SIREN-TV shows a bias of $0.1\pm0.5$~mm (Table.~\ref{tab:exact-close-xscan}). Restricting the loss to the first half of the light, $u\leq0.5$, reduces the SIREN-TV bias to $0\pm0.5$~mm. This is achieved by summing each PMT's arrival-time PDFs of all voxels in the track at the true position, weighed by its expected detected light, and take the time $T_{0.5}$ at which this summed distribution reaches half of its total. The loss then uses only the waveform bins that end before that PMT's $T_{0.5}$. Since the SER kernel only extends to later times, these bins contain only light from photons that arrived before $T_{0.5}$.

\textbf{Stochastic target}. The scanned loss minimum is affected by photon statistics. The loss minimum of raw LUT has a bias of $0.8\pm4.9$ mm over the 10 tracks and 10 random draws each. Biases from the other two approaches are reported in Table.~\ref{tab:exact-close-xscan} along with the raw LUT reference. Both PCA-50 and SIREN-TV show comparable resolution with the raw LUT loss scan.

\begin{table}[h!]
\centering
\begin{tabular}{lccc}
    \toprule
    Model & \textit{exact} bias [mm] & \textit{stochastic} bias [mm] \\
    \midrule
    raw LUT  & $0.0\pm0.0$ & $0.8\pm4.9$ \\
    PCA-50   & $0.0\pm0.0$ & $0.6\pm4.7$ \\
    SIREN-TV & $0.1\pm0.5$ & $0.9\pm5.7$ \\
    \bottomrule
\end{tabular}
\caption{Loss-scan bias in $\hat{x}$ over the 10 particle tracks on a 1 mm grid.}
\label{tab:exact-close-xscan}
\end{table}

\textbf{Component swap}. To locate the source of SIREN-TV's bias on the exact target, we split the photon model into its two components: the visibility $v$, which normalizes the waveform, and the timing profile, which shapes it. We then replace one component at a time by SIREN-TV's prediction and repeat the scan on the same ten tracks. Two hybrids are scanned:
\begin{itemize}
    \item SIREN-TV $v$ with the LUT $Q_t$;
    \item the LUT $v$ with SIREN-TV $Q_t$;
\end{itemize}

\begin{figure}[h!]
    \centering
    \includegraphics[width=0.9\linewidth]{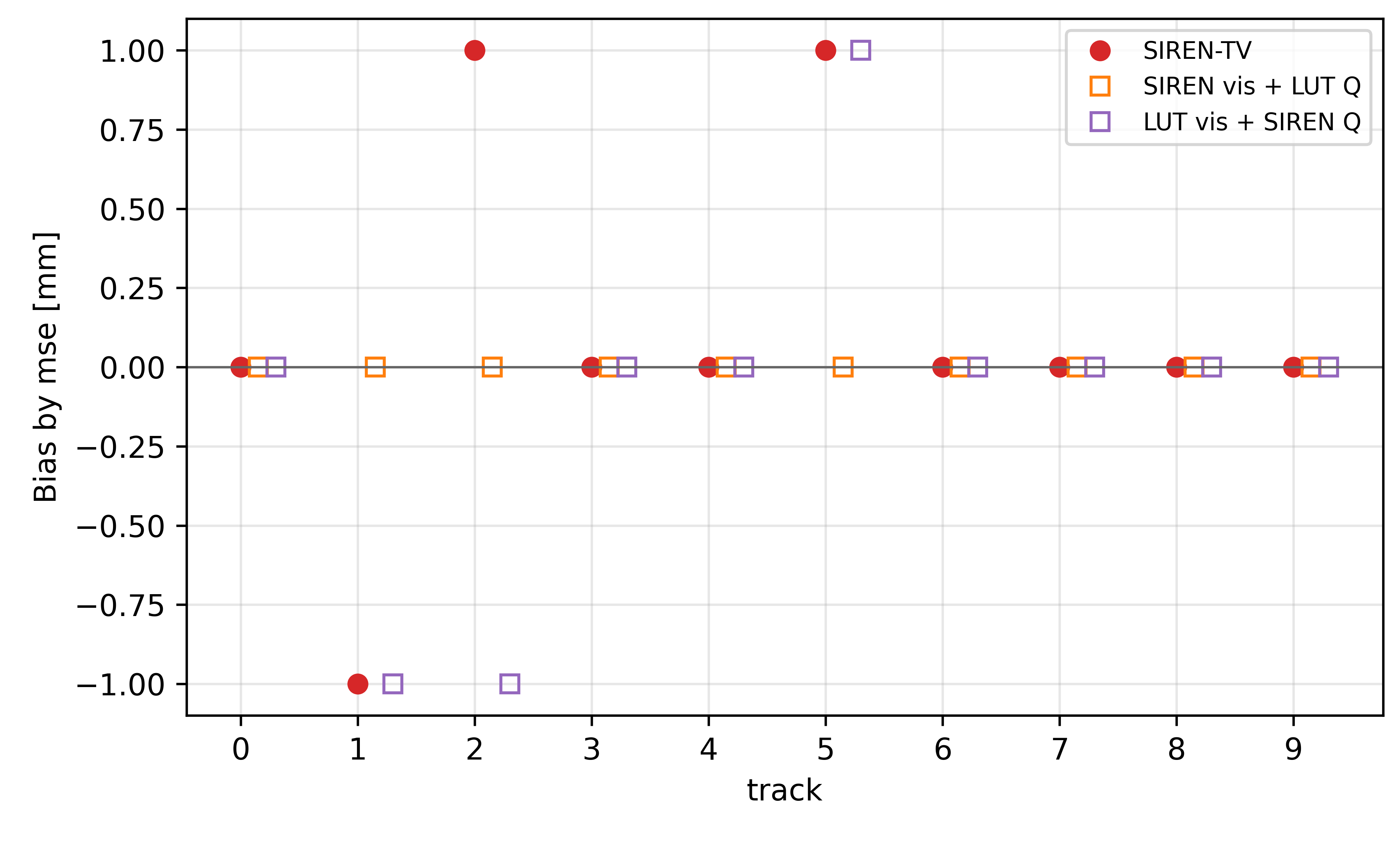}
    \caption{Bias of the scanned minimum relative to the raw LUT on the exact target, per track, for SIREN-TV (red), SIREN-TV $v$ with LUT $Q_t$ (orange), LUT $v$ with SIREN-TV $Q_t$ (purple).}
    \label{fig:lut-siren-mix}
\end{figure}

The results are shown in Fig.~\ref{fig:lut-siren-mix}:
\begin{itemize}
    \item SIREN-TV's visibility causes no bias ($0.0\pm0.0$ mm);
    \item the LUT $v$ with SIREN-TV $Q_t$ reproduces SIREN-TV's bias ($0.1\pm0.5$ mm);
\end{itemize}

The bias therefore comes from the $Q_t$ component for the 10 measured tracks. Over the 10000-track sample, fits to the exact target give a SIREN-TV median offset of $0.2\sim1.1$ mm per $N_\gamma$ decade with 90th percentile $p_{90} \leq 5.2$ mm, orders of magnitude below the stochastic resolution in Table~\ref{tab:regress-perf-vs-nphoton} at the same $N_\gamma$ count. It is therefore not the dominant uncertainty source for positional regression on particle tracks.

\clearpage

\end{document}